\documentclass[11pt]{article}
\usepackage[a4paper,margin=2.6cm]{geometry}
\usepackage{amsmath,mathtools,amssymb,amsthm,mathrsfs,graphicx,enumitem}
\IfFileExists{newtxtext.sty}{\usepackage{newtxtext}}{}
\usepackage{cite}
\usepackage{tocloft}

\usepackage[hidelinks]{hyperref}
\usepackage[capitalise,nameinlink]{cleveref}

\numberwithin{equation}{section}
\allowdisplaybreaks[1]
\theoremstyle{plain}
\newtheorem{theorem}{Theorem}[section]
\newtheorem{proposition}[theorem]{Proposition}
\newtheorem{lemma}[theorem]{Lemma}
\newtheorem{corollary}[theorem]{Corollary}
\newtheorem{rhp}[theorem]{RH Problem}
\theoremstyle{definition}

\newtheorem{remark}[theorem]{Remark}

\crefname{rhp}{RH Problem}{RH Problems}
\Crefname{rhp}{RH Problem}{RH Problems}
\crefname{enumi}{}{}
\crefname{figure}{Fig.}{Figs.}

\newlist{conds}{itemize}{1}
\setlist[conds]{leftmargin=3.6em,labelsep=0.6em,itemsep=2pt,topsep=3pt}
\newcommand{\cond}[2]{\item[\textbf{\textit{(#1)}}]\textbf{\textit{#2}}}

\newcommand{\R}{\mathbb R}
\newcommand{\C}{\mathbb C}
\newcommand{\ri}{\mathrm i}
\newcommand{\re}{\mathrm e}
\newcommand{\rd}{\mathrm d}
\newcommand{\Omw}{\overline\Omega_w}
\newcommand{\cL}{\mathcal L}
\newcommand{\cF}{\mathcal F}
\newcommand{\zs}{z_*}
\newcommand{\zp}{z_{\mathrm p}}
\newcommand{\us}{u_*}
\DeclareMathOperator{\tr}{tr}

\DeclareMathOperator{\sgn}{sgn}

\begin{document}

\begin{center}
{\Large\bfseries Exact asymptotics of a generalised sine kernel with a saddle point:\\applications to the impenetrable electron and Bose gases}\\[14pt]
{\large Wenhao Liu$^a$, Yufeng Zhang$^a$\footnote{\footnotesize
 Corresponding author. {\sl Email address}: zyfusf@163.com}, Zhenbo Wang$^a$, Zhijun Qiao$^b$\footnote{\footnotesize
 Corresponding author. {\sl Email address}: zhijun.qiao@utrgv.edu}}\\[6pt]
{\small $^a$ School of Mathematics, China University of Mining and Technology, 1 Daxue Road,}\\
{\small Xuzhou, Jiangsu 221116, PR China}\\
{\small $^b$ School of Mathematical and Statistical Sciences, University of Texas Rio Grande Valley,}\\
{\small Edinburg, TX 78539, USA}
\end{center}

\vspace{6pt}
\begin{abstract}
We prove a large-distance asymptotic formula for a Fredholm determinant on the real line with a single nondegenerate saddle. The multiplicative constant and the order of the relative error were given by G\"ohmann, Kozlowski and Minin. Starting from a fixed phase, we translate the saddle without changing its curvature. A static determinant estimate for a phase monotone on a half-line then identifies the constant in a growing window of the large parameter. Gaussian approximation allows algebraically decaying weights. For the impenetrable Bose gas we prove that the Fredholm series for the dynamical field correlation converges absolutely if and only if the filling has a finite first absolute moment. For such fillings that are bounded and holomorphic on a strip and below one half on the real axis, we obtain the explicit complex amplitude and an $O(t^{-1}\ln^2 t)$ relative error, uniformly on compact sets of rays. For the impenetrable electron gas we determine the finite-temperature particle propagator throughout the open region $\lambda_0^2>2\beta$. We obtain a uniform transition formula, including the complex amplitude at coalescence, and compare a low-temperature amplitude factor with its zero-temperature counterpart. We test the uniform approximation numerically at the critical field for positive chemical potential.


\end{abstract}

\tableofcontents

% ====================================================================
\section{Introduction}\label{sec:intro}
% ====================================================================

\subsection{Background}
The sine kernel
\begin{equation*}
S(\lambda,\mu)=\frac{\sin\frac x2(\lambda-\mu)}{\pi(\lambda-\mu)}
\end{equation*}
is one of the central objects of mathematical physics. In random matrix theory, the Fredholm determinant of $I-S$ on a fixed bounded interval gives the gap probability for an interval of length proportional to $x$ in the bulk scaling limit of the GUE \cite{Gau61}. In the theory of quantum integrable systems, the determinant of $I+\gamma S$ describes the ground state correlation functions of the impenetrable Bose gas \cite{Len64,JMMS80}. More generally, Fredholm determinants of integrable integral operators \cite{IIKS90,KBI93} represent the correlation functions of all quantum integrable models that are equivalent to free fermions. Examples are the time and temperature dependent correlation functions of the impenetrable Bose gas \cite{KS90,IIK90,IIKV92}.

In 1981, Its \cite{Its81} connected the long-time behavior of the nonlinear Schr\"{o}dinger equation to an isomonodromy problem. In 1993, Deift and Zhou \cite{DZ93} developed this idea into a systematic, rigorous framework known as the nonlinear steepest descent method for oscillatory Riemann–Hilbert (RH) problems. Deift, Its and Zhou \cite{DIZ97} used it to study the asymptotics of the sine-kernel determinant on a union of intervals. This situation is typical. The RH approach controls logarithmic derivatives of a determinant with respect to some parameter, and the constant of
integration needs an argument of its own. The generalised sine kernel on an interval is defined as
\begin{equation}\label{eq:GSK-intro}
V(\lambda,\mu)=\frac{\sqrt{F(\lambda)F(\mu)}}{2\pi\ri(\lambda-\mu)}
\bigl(e_+(\lambda)e_-(\mu)-e_-(\lambda)e_+(\mu)\bigr),\quad
e_\pm(\lambda)=\re^{\pm[\ri xp(\lambda)+h(\lambda)]/2},
\end{equation}
where $p$ is a monotone phase and $F$, $h$ are holomorphic near the interval of integration. Kitanine, Kozlowski, Maillet, Slavnov, and Terras \cite{KKMST09} analyzed \eqref{eq:GSK-intro} on an interval using the RH method. They derived the determinant asymptotics, including the constant term, via integration with respect to the coupling constant multiplying $F$. The kernel \eqref{eq:GSK-intro} on the whole real axis was considered by Slavnov \cite{Sla10}, and its time-dependent version by Kozlowski
\cite{Koz11}. These results gave the large-distance and long-time asymptotics of one-dimensional Bose-gas correlation functions \cite{KMS11,Koz15}. For $p(\lambda)=\lambda$ and $h=0$ the determinant on $\R$ is a truncated Wiener-Hopf determinant, and its constant is given by the Akhiezer-Kac formula \cite{Kac54,Achiezer64}.

In the present paper we consider a further generalisation, introduced by G\"ohmann, Kozlowski and Minin \cite{GKM26} in the study of the dynamical correlation functions of the Lieb-Liniger gas. We use its Fredholm series, employing a weighted operator realisation where necessary. The kernel is
\begin{equation}\label{eq:GKM-kernel}
V(\lambda,\mu)=\frac{E_L(\lambda)^{\mathsf T}E_R(\mu)}{\lambda-\mu},
\end{equation}
where
\begin{equation}\label{eq:GKM-e}
\begin{aligned}
&E_L=\sin(\pi\nu)\begin{pmatrix}-e\\ E\end{pmatrix},\quad
E_R=\frac{4\vartheta\sin(\pi\nu)}{2\pi\ri}\begin{pmatrix}E\\ e\end{pmatrix}, \quad e=\re^{-\ri xu/2-g/2},\\
&E=-e\,C_-+\frac{e^{-1}}{\re^{-2\pi\ri\nu}-1},\quad
C_-(\lambda)=\lim_{\epsilon\downarrow0}\int_\R\frac{e^{-2}(\mu)}{\mu-\lambda+\ri\epsilon}\,\frac{\rd\mu}{2\pi\ri}.
 \end{aligned}
\end{equation}
At integer values of $\nu$, the factors in the two vectors are defined by
\begin{equation*}
\sin(\pi\nu)E=-e\sin(\pi\nu)C_-+\tfrac{\ri}{2}\re^{\ri\pi\nu}e^{-1}.
\end{equation*}
The main difference with \eqref{eq:GSK-intro} is that the phase $u$ is no longer monotone. It has a saddle point $\lambda_0$, which in the physical applications corresponds to the ratio of distance and time. We treat the electron propagator in \cref{sec:gas} and the field correlation of the impenetrable Bose gas in \cref{sec:bose}. The latter extends the no-Fermi-point asymptotics of \cite{GKMW26} to fillings with slower decay.

The kernel \eqref{eq:GKM-kernel} is integrable in the sense of \cite{IIKS90}. The asymptotic analysis of the determinant thus becomes the asymptotic analysis of a RH problem \cite{Its03,FIKN06}, and it is carried
out by the nonlinear steepest descent method \cite{Dei99,DZ93,DKMVZ99,DIZ97}. G\"ohmann, Kozlowski and Minin obtained in this way \cite{GKM26}
\begin{equation}\label{eq:GKM-thm}
\begin{aligned}
\det(I+V)=&A(\lambda_0)\,x^{-\tau_0^2/2}
\exp\Bigl\{-\int_\R L(\lambda|\lambda_0)\bigl(\ri xu'(\lambda)+g'(\lambda)\bigr)\rd\lambda\Bigr\}\\
&\times\Bigl(1+O\Bigl(\frac{\ln^2x}{x}\Bigr)\Bigr), \quad x\to\infty.
 \end{aligned}
\end{equation}

Both $A(\lambda_0)$ and the order of the error in \eqref{eq:GKM-thm} appear in \cite[Theorem~1]{GKM26}. Convergence of the determinant at fixed $x$ does not by itself yield a uniform asymptotic estimate as the saddle recedes. The additional feature needed here is an explicit tail bound for a nonlinear phase that is monotone only on part of the line.

For $u_s(\lambda)=u(\lambda-s)$, the saddle moves to $\lambda_0+s$ while $u_s''(\lambda_0+s)=u''(\lambda_0)$, so the curvature is unchanged and the amplitude \eqref{eq:A} retains its form for every $s$. At each fixed and sufficiently large $x$, the translated problem eventually falls within the range of the static estimate, whose constant does not depend on the phase.

For the electron gas, \cite{GIKP98} already describes the low-temperature saddle and the leading critical field $k_0^2/4$ in the gas regime $\mu+T\ln(2\cosh(B/T))<0$. We treat the full open region in \eqref{eq:gap}, including the case of positive chemical potential. The coalescing pole probes the amplitude directly (\cref{thm:gas,prop:gas-lowT}).

\subsection{Notation and assumptions}\label{subsec:notation}
Let $\Omega_v=\{\lambda\in\mathbb C:|\operatorname{Im}\lambda|<v\}$ denote the open strip with width parameter $v>0$. We work on the fixed closed substrip $\Omw=\{|\operatorname{Im}\lambda|\le w\}$, where $0<w<w_0$, which lies inside the strip of holomorphy $\Omega_{w_0}$, and $w\le1$. Before fixing the bounds in \eqref{eq:data-norms}, we may decrease $w$ and $\delta_0$. All infima over strips and the regularisation below refer to this closed substrip. Set
\begin{equation}\label{eq:phi}
\varphi_\ell=1+\vartheta\bigl(\re^{2\pi\ri\nu}-1\bigr),\quad
\varphi_r=1+\vartheta\bigl(\re^{-2\pi\ri\nu}-1\bigr),\quad
\varphi_\ell\varphi_r=1-4\vartheta(1-\vartheta)\sin^2(\pi\nu).
\end{equation}
For some $\delta_0\in(0,w]$, we assume 
\begin{enumerate}[label=\textup{(A\arabic*)},leftmargin=2.8em]
\item\label{A1} Let $u$ be holomorphic in a neighborhood of $\Omw$ and real on $\mathbb R$. Suppose that
\begin{equation*}
|u'(\lambda)|\le C_u(1+|\lambda-\lambda_0|)^k
\end{equation*}
holds on $\Omw$ for some $C_u>0$ and $k\ge 0$. The point $\lambda_0\in\mathbb R$ is the unique zero of $u'$ in $\Omw$, and $u''(\lambda_0)<0$. We further assume that there exist constants $c_u,\eta>0$ with the following property. For all $0<y\le w$ and all real $\lambda$ satisfying $|\lambda-\lambda_0|\ge y$, the stated sign convention gives
\begin{equation}\label{eq:A1}
\operatorname{Im}u(\lambda\pm\ri y)\ge c_u\,y\,\min\{1,|\lambda-\lambda_0|\}\,(1+|\lambda-\lambda_0|)^{\eta},\quad \pm(\lambda_0-\lambda)\ge0.
\end{equation}
The constants $c_u$, $\eta$ do not depend on $y$ and $\lambda$. Without loss of generality $w\le1$. 
\item\label{A2} $\nu$ and $g$ are holomorphic in a neighbourhood of $\Omw$. The quantities $\nu^{(j)}$ and $g^{(j)}$, with $j=0,1,2$, are bounded on $\Omw$.
\item\label{A3} $\vartheta$ is holomorphic in a neighbourhood of $\Omw$. It satisfies $\vartheta \ge 0$ on $\mathbb R$, and $\vartheta(\lambda) \to 0$ as $|\operatorname{Re}\lambda| \to \infty$, uniformly on $\Omw$.
Moreover,
\begin{equation}\label{eq:A3}
\sup_{|y|\le w}\int_\R|\vartheta(\lambda+\ri y)|\ln(2+|\lambda|)\,\rd\lambda<\infty,\quad
\int_\R\vartheta(\lambda)\sup_{\substack{|\xi-\lambda|\le\sigma_0\\\xi\in\mathbb R}}|u'(\xi)|\,\rd\lambda<\infty, \quad \sigma_0\in(0,1].
\end{equation}

\item\label{A4} $\varphi_\ell$ has no zeros in $\Omw$. Furthermore, either $\varphi_\ell(\Omw)\cap(-\infty,0]=\emptyset$, or $|\operatorname{Im}\ln\varphi_\ell|<2\pi$ on $\Omw$. The functions $\varphi_r$ and $1-\vartheta$ are nonvanishing in $\Omw\cap\{\operatorname{Re}\lambda\ge\lambda_0-\delta_0\}$, and satisfy $|\operatorname{Im}\ln\varphi_r|<2\pi$. Besides,
\begin{equation*}
\begin{aligned}
\ln\varphi_\ell\to0, \quad \operatorname{Re}\lambda\to-\infty,\\
\ln\varphi_r\to0, \quad \operatorname{Re}\lambda\to+\infty.
 \end{aligned}
\end{equation*}
\item\label{A5} With
\begin{equation}\label{eq:Llr}
L_\ell=-\frac1{2\pi\ri}\ln\varphi_\ell,\quad L_r=\frac1{2\pi\ri}\ln\varphi_r,\quad\tau=L_\ell-L_r,
\end{equation}
we have
$|\operatorname{Re}\tau(\lambda)|<\frac12$ for all $\lambda\ge\lambda_0$.
\end{enumerate}
Conditions \ref{A4} and \ref{A5} together fix the branch of $\ln\varphi_\ell$ at both ends. On $\R$, it can be seen that
\begin{equation*}
\ln\varphi_\ell\to2\pi\ri m, \quad m\in\mathbb Z, \quad \lambda\to+\infty.
\end{equation*}
Then, \ref{A5} gives $m=0$ by
\begin{equation*}
\operatorname{Re}\tau=-\frac1{2\pi}\bigl(\operatorname{Im}\ln\varphi_\ell+\operatorname{Im}\ln\varphi_r\bigr)\longrightarrow-m.
\end{equation*}
The uniform convergence $\varphi_\ell\to 1$ as $|\operatorname{Re}\lambda|\to\infty$ within $\Omw$ implies that $\ln\varphi_\ell\to 0$ at both ends of the strip. Similarly, $\ln\varphi_r\to 0$ at $+\infty$. It follows from continuity that there exists $\varkappa_0\in(0,\pi]$ satisfying
\begin{equation*}
\begin{aligned}
&|\operatorname{Im}\ln\varphi_\ell|\le 2\pi-\varkappa_0, \quad  \lambda\in\Omw,\\
&|\operatorname{Im}\ln\varphi_r|\le 2\pi-\varkappa_0, \quad  \lambda\in\Omw\cap\{\operatorname{Re}\lambda\ge\lambda_0-\delta_0\}.
\end{aligned}
\end{equation*}
Define
\begin{multline}\label{eq:A}
A(\lambda_0)=\frac{G(1+\tau_0)}{(2\pi)^{\tau_0/2}}\bigl(\ri u''(\lambda_0)\bigr)^{-\tau_0^2/2}\kappa(\lambda_0)^{\tau_0}
\exp\Bigl\{\int_\R L(\lambda|\lambda_0)\,\partial_\lambda\ln\bigl(\vartheta\sin^2(\pi\nu)\bigr)\rd\lambda\Bigr\}\\
\times\exp\Bigl\{\frac12\iint_{\R^2}\frac{L'(\lambda|\lambda_0)L(\mu|\lambda_0)-L(\lambda|\lambda_0)L'(\mu|\lambda_0)}{\lambda-\mu}\,\rd\lambda\,\rd\mu\Bigr\},
\end{multline}
where $\tau_0=\tau(\lambda_0)$ and
\begin{equation*}
\begin{aligned}
L(\lambda|\lambda_0)=L_\ell(\lambda), \quad \lambda<\lambda_0,\\
L(\lambda|\lambda_0)=L_r(\lambda), \quad \lambda>\lambda_0,
 \end{aligned}
\end{equation*}
\begin{equation}\label{eq:kappa}
\kappa(\lambda_0)=\exp\Bigl\{-\int_\R L'(\lambda|\lambda_0)\ln|\lambda-\lambda_0|\,\rd\lambda\Bigr\},
\end{equation}
\begin{equation*}
\ln(\ri u''(\lambda_0))=\ln|u''(\lambda_0)|-\frac{\ri\pi}{2}, \quad L'=\partial_\lambda L, \quad \lambda\in\R\setminus\{\lambda_0\}.
\end{equation*}
Here $G$ is the Barnes function \cite{DLMF}. This is the constant of \cite{GKM26}. In all complex powers, $\ln\kappa$ denotes the exponent in \eqref{eq:kappa}, with the convention
\begin{equation*}
\kappa^\xi=\exp(\xi\ln\kappa).
\end{equation*}
We use the same convention for $\kappa(z)$ in \eqref{eq:gas-K}. If $\vartheta\sin^2(\pi\nu)$ has isolated zeros, then the full integrand $L\,\partial_\lambda\ln(\vartheta\sin^2(\pi\nu))$ in \eqref{eq:A} is extended continuously on each half-line. If $\vartheta\sin^2(\pi\nu)$ vanishes identically, we take $A=1$.

\subsection{Main results}
Set
\begin{equation}\label{eq:ab}
a_1b_1+a_2b_2=0,\quad F=a_1b_1,\quad Fh'=a_1'b_1+a_2'b_2,
\end{equation}
and
\begin{equation}\label{eq:Vstatic}
V(\lambda,\mu)=\frac{a_1(\lambda)b_1(\mu)\,\re^{\ri x(q(\lambda)-q(\mu))/2}+a_2(\lambda)b_2(\mu)\,\re^{-\ri x(q(\lambda)-q(\mu))/2}}{2\pi\ri(\lambda-\mu)},
\end{equation}
where $q$, $a_1$, $a_2$, $b_1$, $b_2$ are all holomorphic in a neighbourhood of $\Omw$. The equation \eqref{eq:Vstatic} is reduced to the generalised sine kernel \eqref{eq:GSK-intro} by selecting
\begin{equation*}
a_1=\sqrt F\re^{h/2}, \quad a_2=b_1=\sqrt F\re^{-h/2}, \quad b_2=-\sqrt F\re^{h/2}.
\end{equation*}
Set
\begin{equation*}
\tilde{f}=\max_{i,j}|a_ib_j|+|a_1'b_1+a_2'b_2|,\quad
\ell=-\ln(1+F)/(2\pi\ri),
\end{equation*}
where the logarithm is chosen to be continuous on $\Omw$ and to vanish as $\operatorname{Re}\lambda\to-\infty$. The first result concerns integrable kernels on $\mathbb R$ in the absence of a saddle point.

\begin{theorem}\label{thm:static}
For $b\in(-\infty,+\infty]$, we suppose
\begin{enumerate}[label=\textup{(\roman*)},leftmargin=2em]
\item $q$ is real on $\R$. Moreover,
\begin{equation*}
\begin{aligned}
&\operatorname{Im}q(\lambda+\ri y)\ge c_0y, \quad \lambda\le b, \quad 0\le y\le w,\\
&|q'(\lambda)|\le Q(\operatorname{Re}\lambda), \quad \lambda\in\Omw,
 \end{aligned}
\end{equation*}
where $Q\ge1$ and $|Q'|\le C_QQ$.
\item $N=\sup_{\Omw}(1+|\lambda|)^2\tilde{f}<\infty$ and $\int_\R\tilde{f}Q<\infty$,
\item On $\Omw$, $|1+F|\ge\varkappa$. And either
\begin{equation*}
|\operatorname{Im}\ln(1+F)|\le2\pi-\varkappa,
\end{equation*}
or
\begin{equation*}
|1+\theta F|\ge\varkappa, \quad \theta\in[0,1].
\end{equation*}

\item For every $x>0$, we have
\begin{equation*}
\rho a_i\re^{\pm\ri xq/2}\in H^2\cap W^{2,\infty}(\R), \quad \frac{(1+|\lambda|)^a b_j\re^{\mp\ri xq/2}}{\rho}\in H^1(\R), \quad a>\frac12, \quad \rho>0.
\end{equation*}
\end{enumerate}
Let
\begin{equation*}
T_b=\sup\{(1+|\lambda|)^2Q(\operatorname{Re}\lambda)^3\tilde{f}(\lambda):\lambda\in\Omw,\ \operatorname{Re}\lambda\ge b-1\}, \quad T_\infty=0. 
\end{equation*}
There exist positive constants $x_0,\epsilon_0,c,C$, depending only on $w$, $c_0$, $C_Q$, $N$ and $\varkappa$. For $x\ge x_0$ satisfying $(1+x)T_b\le\epsilon_0$, the determinant $\det(I+V)$ is nonvanishing. Additionally,
\begin{equation}\label{eq:static}
\ln\det(I+V)=-\int_\R\ell\,\bigl(\ri xq'+h'\bigr)\rd\lambda
+\frac12\iint_{\R^2}\frac{\ell'(\lambda)\ell(\mu)-\ell(\lambda)\ell'(\mu)}{\lambda-\mu}\,\rd\lambda\,\rd\mu
+O\bigl(e^{-cx}+(1+x)T_b\bigr).
\end{equation}

\end{theorem}
The logarithm in \eqref{eq:static} is continued from zero along the homotopy in \cref{subsec:static-homotopy}. The product
$\ell h'=(\ell/F)\,Fh'$ extends holomorphically across the zeros of $F$. For $b=\infty$, this yields an asymptotic formula as $x\to\infty$, whereas for $b<\infty$, $T_b>0$ unless $F\equiv0$. \eqref{eq:static} is an estimate on the window $x_0\le x\le\epsilon_0/T_b-1$ that grows as the tail of the data becomes small. The constant term does not depend on $q$, and for $q(\lambda)=\lambda$, $h=0$, $b=\infty$, it is the Akhiezer-Kac constant. With
\begin{equation}\label{eq:dict-S}
a_1=\re^{\ri\pi\nu+g/2},\quad b_1=2\ri\vartheta\sin(\pi\nu)\,\re^{-g/2},\quad
a_2=-2\ri\sin(\pi\nu)\,\re^{-g/2},\quad b_2=\vartheta\,\re^{\ri\pi\nu+g/2},
\end{equation}
we have
\begin{equation*}
F=\varphi_\ell-1, \quad \ell=L_\ell, \quad h'=g'-\partial\ln(\re^{-2\pi\ri\nu}-1).
\end{equation*}
Then, \eqref{eq:Vstatic} is the part of the kernel \eqref{eq:GKM-kernel} that does not contain $C_-$, with $u$ in place of $q$.

\begin{theorem}\label{thm:main}
Under \ref{A1}\ref{A5}, the Fredholm series for $\det(I+V)$ converges absolutely and the expansion \eqref{eq:GKM-thm} holds as $x\to+\infty$ with $A(\lambda_0)$ given by \eqref{eq:A}.
\end{theorem}

\begin{remark}\label{rem:compare}
A comparison between \cref{thm:main} and Theorem~1 from \cite{GKM26} consists of five main parts.
\begin{enumerate}[label=\textup{(\alph*)},leftmargin=2em]
\item The family $u(\cdot|\lambda_0)$ is not required, so one avoids the consistency conditions on the phase $p$ and on $\lambda_0$ imposed in \cite{GKM26}.
\item Both \cite{GKM26} and \ref{A5} impose $|\operatorname{Re}\tau|<\tfrac12$. In \cite{GKM26} the bound holds on the part of the prescribed contour to the right of the saddle. Here we use it on $[\lambda_0,\infty)$ in the local construction.
\item If $\nu$ is real on $\mathbb R$ and $0\le\vartheta<1/2$ there, then $\operatorname{Re}\varphi_\ell,\operatorname{Re}\varphi_r\ge 1-2\vartheta>0$ and the two symbols are conjugate on $\mathbb R$. By continuity and uniform decay, \ref{A4} holds on a narrower strip and $\operatorname{Re}\tau=0$ on the real axis. Half-integer values of $\nu$ are allowed.
\item Condition \ref{A3} replaces the integrability of $\vartheta^{1/4}$ on $\mathbb R$ in \cite{GKM26} with logarithmic weighted integrability on horizontal lines and integrability of $\vartheta$ against the local maxima of $|u'|$, and it imposes no prescribed decay rate.
\item The identity $\int_\mathbb R L_\ell\,\partial\ln\big(\vartheta(\mathrm e^{2\pi\ri\nu}-1)\big)\,\rd\lambda=0$ from \cite{GKM26} follows from \ref{A3}\ref{A5}. Condition \ref{A5} implies that $\ln\varphi_\ell$ decays to $0$ at $+\infty$, and \cref{lem:identity} shows that no smallness assumption on $F$ is required.
\end{enumerate}
For example, take
\begin{equation*}
u(\lambda)=-\lambda^2, \quad g=0, \quad \nu=1/3, \quad \vartheta(\lambda)=1/[4(1+\lambda^2)^2].
\end{equation*}
In this case, the strip can be chosen strictly inside $|\operatorname{Im}\lambda|<1$. The two tails in \eqref{eq:A3} are controlled by multiples of $|\lambda|^{-4}\ln|\lambda|$ and $|\lambda|^{-3}$, respectively, and part~(c) gives \ref{A4} and \ref{A5}. However, $\int_\mathbb R\vartheta^{1/4}=\infty$, so condition (4) of \cite{GKM26} does not apply. The zero-free strip in \ref{A4} precludes a general inclusion claim.
\end{remark}

\subsection{Application to the impenetrable electron gas}
In this paper, $\mu$, $B$, and $T$ denote the chemical potential, the magnetic field, and the temperature of the impenetrable spin-$1/2$ Fermi gas, respectively \cite{Yang67,Gaudin67,GBL13}. Let $G^+$ denote the particle propagator, and define
\begin{equation}\label{eq:gas-par}
\beta=\frac\mu T+\ln\Bigl(2\cosh\frac BT\Bigr),\quad h=\frac BT,\quad
k_0=\frac{x}{2t},\quad\lambda_0=\frac{k_0}{\sqrt T}.
\end{equation}
The propagator is expressed as an integral over the spin parameter $z$ of a Fredholm minor associated with \eqref{eq:GKM-kernel} \cite{IP98,GIKP98,GIK98}. We define the following notation for our result
\begin{equation*}
\hat t=\frac{Tt}2,\quad \gamma=1+\re^{2h},\quad
\vartheta(\lambda)=\frac1{1+\re^{\lambda^2-\beta}},\quad
\varphi_\pm(\lambda;z)=1+\vartheta(\lambda)\bigl(z^{\pm1}-1\bigr).
\end{equation*}
Let
\begin{equation*}
\Omega_z=\C\setminus\Bigl(\bigl(-\infty,-\re^{-\beta}\bigr]\cup\bigl[-\re^{\beta-\lambda_0^2},0\bigr]\Bigr).
\end{equation*}
The function $\varphi_+(\cdot\,;z)$ has no zeros on $(-\infty,\lambda_0]$ and $\varphi_-(\cdot\,;z)$ none on $[\lambda_0,\infty)$ for $z\in\Omega_z$. Working with principal logarithms, we introduce
\begin{equation*}
\begin{aligned}
&L(\lambda;z)=-\frac1{2\pi\ri}\ln\varphi_+(\lambda;z), \quad \lambda<\lambda_0,\\
&L(\lambda;z)=\frac1{2\pi\ri}\ln\varphi_-(\lambda;z), \quad  \lambda>\lambda_0,
\end{aligned}
\end{equation*}
\begin{equation*}
\tau_0(z)=L(\lambda_0-0;z)-L(\lambda_0+0;z),\quad p(z)=-\frac{(1-\tau_0(z))^2}2,
\end{equation*}
\begin{equation}\label{eq:gas-S-intro}
S(z)=\frac2\pi\Bigl[\int_{-\infty}^{\lambda_0}(\lambda_0-\lambda)\ln\varphi_+(\lambda;z)\,\rd\lambda+\int_{\lambda_0}^\infty(\lambda-\lambda_0)\ln\varphi_-(\lambda;z)\,\rd\lambda\Bigr].
\end{equation}
For $L'=\partial_\lambda L$ on $\R\setminus\{\lambda_0\}$, we further define
\begin{equation*}
\begin{aligned}
&\kappa(z)=\exp\Bigl\{-\int_\R L'(\lambda;z)\ln|\lambda-\lambda_0|\,\rd\lambda\Bigr\},\quad
E_1(z)=\int_\R L(\lambda;z)\,\partial_\lambda\ln\vartheta(\lambda)\,\rd\lambda,\\
&E_2(z)=\frac12\iint_{\R^2}\frac{L'(\lambda;z)L(\mu;z)-L(\lambda;z)L'(\mu;z)}{\lambda-\mu}\,\rd\lambda\,\rd\mu,
 \end{aligned}
\end{equation*}
and
\begin{equation}\label{eq:gas-K}
\mathcal K(z)=-\sqrt{2\pi}\,\re^{\ri\pi/4}\,\frac{z\,G(\tau_0)}{\vartheta(\lambda_0)(z-1)^2}\,
\re^{-\ri\pi\tau_0/2+\ri\pi\tau_0^2/4}\,(2\pi)^{-\tau_0/2}\,\kappa^{\tau_0-2}\,\re^{E_1+E_2},
\end{equation}
where $G$ is the Barnes function. $\mathcal K$ has a removable singularity at $z=1$ and no zeros in $\Omega_z$. For each $\beta$, the function $\widetilde S(u)=S(e^{u})$ is strictly convex on $\mathbb R$ and possesses a unique critical point $u_*\in\mathbb R$. Put
\begin{equation*}
\zs=\re^{\us}\in(0,1),\quad S_*=S(\zs),\quad \zp=\frac1\gamma,\quad h_c=\frac12\ln\Bigl(\frac1\zs-1\Bigr).
\end{equation*}
Then, the pole $\zp$ of
\begin{equation*}
f_\gamma(z)=1+\frac z{\gamma-z}+\frac1{\gamma z-1}
\end{equation*}
satisfies $\zp>\zs$ if and only if $h<h_c$. Finally, let $W(\zeta)=\re^{-\zeta^2}\operatorname{erfc}(-\ri\zeta)$
be the Faddeeva function \cite{DLMF}, and
\begin{equation*}
\Theta=(\mu-B)t+\frac{x^2}{4t},\quad
\zeta=-\ri\,\sgn(\zp-\zs)\sqrt{\hat t\bigl(S(\zp)-S_*\bigr)}.
\end{equation*}

\begin{theorem}\label{thm:gas}
Assume that $\lambda_0>0$, $\beta\in\R$ and
\begin{equation}\label{eq:gap}
\Delta=\lambda_0^2-2\beta>0.
\end{equation}
Let $t\to\infty$ with $T>0$, $k_0=x/(2t)$, and $\beta$ fixed. Throughout this theorem, variations in $h$ are taken with $\beta,\lambda_0$ held fixed, so that
\begin{equation*}
\mu/T=\beta-\ln(2\cosh h).
\end{equation*}
Then the following statements hold.
\begin{enumerate}[label=\textup{(\roman*)},leftmargin=2em]
\item If $h>h_c$, then
\begin{equation}\label{eq:gas-saddle}
G^+(x,t)=\sqrt T\,\re^{\ri\Theta+\hat tS_*}\,\frac{f_\gamma(\zs)\,\mathcal K(\zs)}{\sqrt{2\pi\hat t\,\widetilde S''(\us)}}\,(4\hat t)^{p(\zs)}\Bigl(1+\mathcal O\Bigl(\frac{\ln^2\hat t}{\hat t}\Bigr)\Bigr).
\end{equation}
\item If $h<h_c$, then $S(\zp)>S_*$, and
\begin{equation}\label{eq:gas-pole}
G^+(x,t)=\sqrt T\,\re^{\ri\Theta+\hat tS(\zp)}\,\mathcal K(\zp)\,(4\hat t)^{p(\zp)}\Bigl(1+\mathcal O\Bigl(\frac{\ln^2\hat t}{\hat t}\Bigr)\Bigr).
\end{equation}
\item There is $\delta>0$ such that, uniformly for $|\zp-\zs|\le\delta$,
\begin{multline}\label{eq:gas-unif}
G^+(x,t)=\sqrt T\,\re^{\ri\Theta+\hat tS_*}\Bigl\{(4\hat t)^{p(\zp)}\mathcal K(\zp)\Bigl[\frac{W(\zeta)}2-\frac\ri{2\sqrt\pi\,\zeta}\Bigr]
+\frac{f_\gamma(\zs)\,\mathcal K(\zs)}{\sqrt{2\pi\hat t\,\widetilde S''(\us)}}\,(4\hat t)^{p(\zs)}\Bigr\}\\
+\mathcal O\Bigl(\sqrt T\,\hat t^{-1}\ln^3\hat t\;\re^{\hat tS_*}\bigl(\hat t^{\operatorname{Re}p(\zp)}|W(\zeta)|+\hat t^{\operatorname{Re}p(\zs)-1/2}\bigr)\Bigr),
\end{multline}
where the singularities of the two terms in braces at $\zp=\zs$ cancel.
\item At $h=h_c$,
\begin{equation*}
G^+(x,t)=\frac{\sqrt T}2\,\re^{\ri\Theta+\hat tS_*}\,\mathcal K(\zs)\,(4\hat t)^{p(\zs)}\Bigl(1+\mathcal O\Bigl(\frac{\ln\hat t}{\sqrt{\hat t}}\Bigr)\Bigr),
\end{equation*}
the transition between \eqref{eq:gas-saddle} and \eqref{eq:gas-pole} occurs in the layer $|h-h_c|=\mathcal O(\hat t^{-1/2})$. The decay rate
\begin{equation*}
-\lim_{\hat t\to\infty}\frac1{\hat t}\ln|G^+(x,t)|=\begin{cases}-S_*,&h\ge h_c,\\-S(\zp),&h<h_c,\end{cases}
\end{equation*}
is $C^1$ with respect to $h$, and its second derivative has a jump discontinuity at $h=h_c$.
\end{enumerate}
The bounds in \textup{(i)} and \textup{(ii)} are uniform for $h$ in compact subsets of $(h_c,\infty)$ and $(-\infty,h_c)$, respectively. In particular, take
\begin{equation*}
A_*=(4\hat t)^{p(\zs)}\mathcal K(\zs),
\end{equation*}
and
\begin{equation*}
b=2(1-\zs)\sqrt{\widetilde S''(\us)/2}.
\end{equation*}
If
\begin{equation*}
h=h_c+\xi/\sqrt{\hat t},
\end{equation*}
then, uniformly for all bounded real $\xi$,
\begin{equation}\label{eq:gas-profile}
 \frac{G^+(x,t)}{\sqrt T\,\re^{\ri\Theta+\hat t S_*} A_*}
 =\tfrac12 W(\ri b\xi)+O\bigl(\hat t^{-1/2}\ln\hat t\bigr).
\end{equation}

\end{theorem}

Notice that
\begin{equation*}
\begin{aligned}
&W(\zeta)\sim \mathrm i/(\sqrt{\pi}\,\zeta), \quad \operatorname{Im}\zeta\to+\infty,\\
&W(\zeta)-2e^{-\zeta^2}\sim \mathrm i/(\sqrt{\pi}\,\zeta), \quad \operatorname{Im}\zeta\to-\infty,
\end{aligned}
\end{equation*}
Thus the uniform expansion \eqref{eq:gas-unif} agrees with \eqref{eq:gas-saddle} and \eqref{eq:gas-pole}. For the general mechanism of pole-saddle coalescence, see \cite{vdW52,Ble66}. For every real $\beta$, the minor in \cref{prop:gas-minor} is treated on compact subsets of $\Omega_z$. Only the spin integration requires the open gap. This condition is automatic when $\beta\le0$ and takes exactly the form
\begin{equation}\label{eq:gap-phys}
k_0^2>2\mu+2T\ln\Bigl(2\cosh\frac BT\Bigr).
\end{equation}
We make no assertion of uniformity as $\Delta\downarrow0$.
\begin{proposition}\label{prop:gas-lowT}
Define $\Phi_T(\epsilon)=\int_\R\ln(1+\re^{(\epsilon-k^2)/T})\,\rd k$.
\begin{enumerate}[label=\textup{(\roman*)},leftmargin=2em]
\item For fixed $k_0>0$, as $T\to0^+$, uniformly for $(\mu,B)$ in compact subsets of
$\{2\mu+2|B|<k_0^2\}$,
\begin{equation}\label{eq:Bc}
Th_c=\frac{k_0^2}{4}+\frac T2\ln\bigl(2\pi^{1/4}k_0^{3/2}T^{-3/4}\bigr)+O(T^2).
\end{equation}
\item Assume the hypotheses of \cref{thm:gas}. Let
\begin{equation*}
h<h_c, \quad \lambda_0\ge1, \quad \epsilon_\Delta=(1+\lambda_0)^{3/2}\re^{-\Delta/2}\le\frac1{32}.
\end{equation*}
Then,
\begin{equation}\label{eq:rate-gas}
\lim_{t\to\infty}\frac1x\ln|G^+(x,t)|=-\frac1{2\pi}\Bigl[\Phi_T\Bigl(\mu+T\ln\bigl(2\cosh\tfrac BT\bigr)\Bigr)-\Phi_T(\mu-B)\Bigr]+\varepsilon_T,\quad
|\varepsilon_T|\le\frac{T^2}{k_0^3}\,\epsilon_\Delta.
\end{equation}
\end{enumerate}
\end{proposition}

Let $\hat{r}_T$ denote the decay rate, namely the negative of the left-hand side of \eqref{eq:rate-gas}. For $\mu>0$, $k_0>\sqrt{2\mu}$ and fixed $h$, as $T\to0^+$,
\begin{equation*}
\hat{r}_T\to n\ln(1+e^{2h}),\quad n=\frac{\sqrt{\mu}}{\pi},
\end{equation*}
which gives the spin-incoherent law $|G^+|\approx(1+e^{2h})^{-nx}$ \cite{CZ04,FB04,Fie07}. For each sufficiently small fixed $T>0$, as $t\to\infty$,
\begin{equation}\label{eq:G-lowT}
G^+=\re^{\ri(\mu-B)t}G_0(x,t)\,\re^{-x\hat{r}_T}\,(2Tt)^{\tau_T-\tau_T^2/2}\,\mathcal Q_T\Bigl(1+\mathcal O\Bigl(\frac{\ln^2t}t\Bigr)\Bigr),\quad
\gamma=1+\re^{2h},
\end{equation}
where $G_0$ is the free propagator, $\tau_T\in\ri\R$ satisfies $|\tau_T|\le\re^{-c/T}$, and
\begin{equation*}
\mathcal Q_T=\Bigl(\frac{k_0-\sqrt\mu}{k_0+\sqrt\mu}\Bigr)^{\ri\ln\gamma/\pi}
\Bigl(\frac{4\mu}{T}\Bigr)^{(\ln\gamma)^2/2\pi^2}\re^{-(\ln\gamma)^2\hat{E}_\gamma/2\pi^2}\bigl(1+\mathcal O(T)\bigr),
\end{equation*}
with an explicit constant $\hat{E}_\gamma$. \Cref{cor:gas-lowT} states this precisely.

\subsection{Application to the impenetrable Bose gas}\label{subsec:bose-intro}
Let $g_\vartheta(x,t)$ denote the field correlation function
\[
\langle\Psi(x,t)\Psi^\dagger(0,0)\rangle_\vartheta
\]
in the impenetrable limit, where the one-particle energy is $q^2$ and the momentum is $q$. We use the Fredholm representation
\cite[Eqs.~(15)-(18)]{GKMW26}, recalled in \eqref{eq:bo-kernel}-\eqref{eq:bo-rep}. A finite-volume realisation with an explicit time regularisation is given in \cref{prop:bo-volume}.

The results in \cite[Secs.~2.4 and 3.1]{GKMW26} for fillings without Fermi points require decay at least as fast as $|q|^{-8}$. The authors ask whether decay faster than $|q|^{-2}$ already suffices to ensure convergence. We use the weighted mass
\begin{equation}\label{eq:bo-moment}
 M_1(\vartheta)=\int_\mathbb R(1+|q|)\vartheta(q)\,\rd q.
\end{equation}
For $0\le\vartheta<1/2$, set
\begin{equation*}
s=x/(2t),
\end{equation*}
and define
\begin{equation}\label{eq:bo-data}
 \omega_\vartheta(q)=-\pi^{-1}\ln(1-2\vartheta(q)),\quad
 \alpha_\vartheta(s)=\int_\mathbb R |s-q|\omega_\vartheta(q)\,\rd q,\quad
 \tau_s=-\ri\omega_\vartheta(s),\quad
 \gamma_s=-\tfrac12(1-\tau_s)^2.
\end{equation}

\begin{theorem}\label{thm:bose}
\leavevmode
\begin{enumerate}[label=\textup{(\roman*)},leftmargin=2.4em]
\item For any measurable $0\le\vartheta\le1$, any $x\in\mathbb R$, and any $t>0$, the Fredholm series for $g_\vartheta(x,t)$ converges absolutely if and only if
$M_1(\vartheta)<\infty$. At any fixed $b\in\mathbb C$, the determinant
$D_\vartheta(b)$ in \eqref{eq:bo-rep} satisfies the same equivalence.
\item Assume that $M_1(\vartheta)<\infty$, that $0\le\vartheta(q)<1/2$ for $q\in\mathbb R$,
and that $\vartheta$ is bounded and holomorphic in some strip $|\operatorname{Im}q|<w_*$ with $w_*>0$. Then, as $t\to+\infty$,
\begin{equation}\label{eq:bo-main}
 g_\vartheta(2st,t)=
 \re^{\ri ts^2-t\alpha_\vartheta(s)}(2t)^{\gamma_s}
 \mathcal K_\vartheta(s)
 \Bigl(1+\mathcal O\Bigl(\frac{\ln^2 t}{t}\Bigr)\Bigr)
\end{equation}
uniformly for $s$ in compact subsets of $\mathbb R$. The nonzero amplitude $\mathcal K_\vartheta(s)$ is given by \eqref{eq:bo-K}. This also covers the cases $s=0$ and $\vartheta(s)=0$.
\end{enumerate}
\end{theorem}

For example, take $\vartheta(q)=a(1+q^2/Q^2)^{-p/2}$ with $0<a<1/2$ and $Q>0$. Then part~(ii) holds if and only if $p>2$. For this filling, when $2<p<8$, the quadratic phase fails to satisfy the weighted bound \cite[Eq.~(2.14)]{GKM26}. When $p=4$, the energy density is finite.

\subsection{Numerical results}\label{sec:numerics}
\begin{figure}[htbp]
\centering
\includegraphics[width=0.7\textwidth]{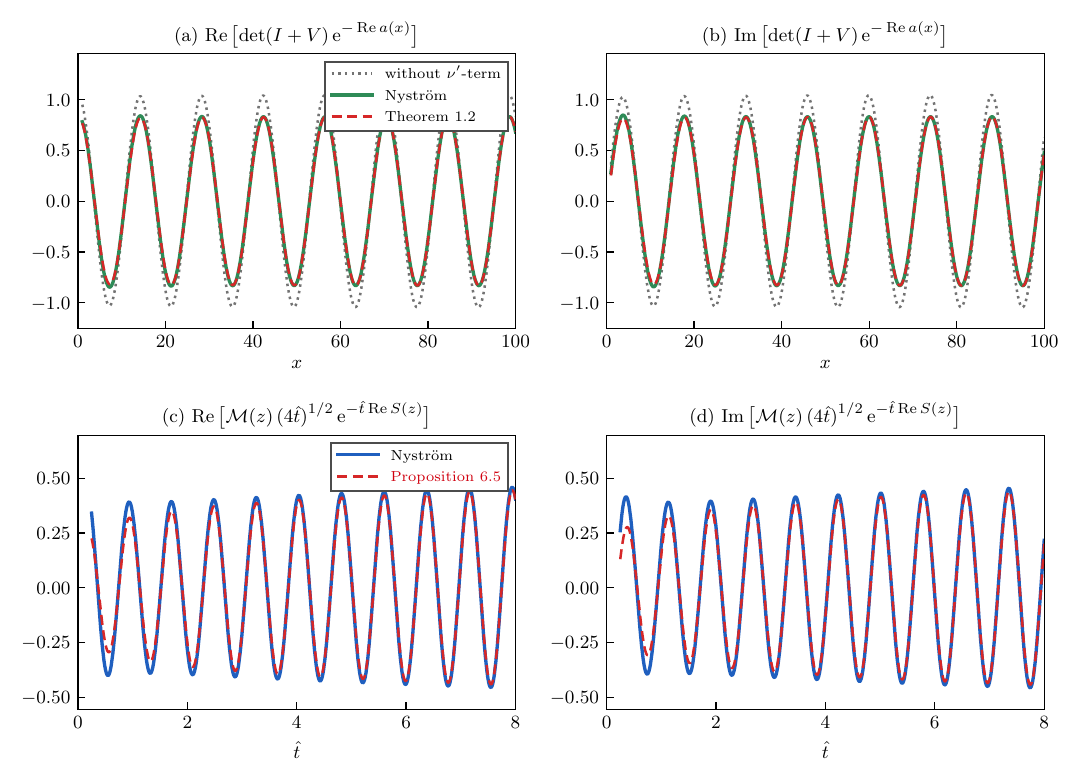}
\caption{Comparison of the asymptotic formulas with the numerical Fredholm determinants. (a), (b): the data \eqref{eq:num-data}.  (c), (d): the minor of the electron gas for $\beta=1$, $\lambda_0=2$, $z=0.00585+0.01506\,\ri$.}\label{fig:num1}
\end{figure}

\begin{figure}[htbp]
\centering
\includegraphics[width=0.7\textwidth]{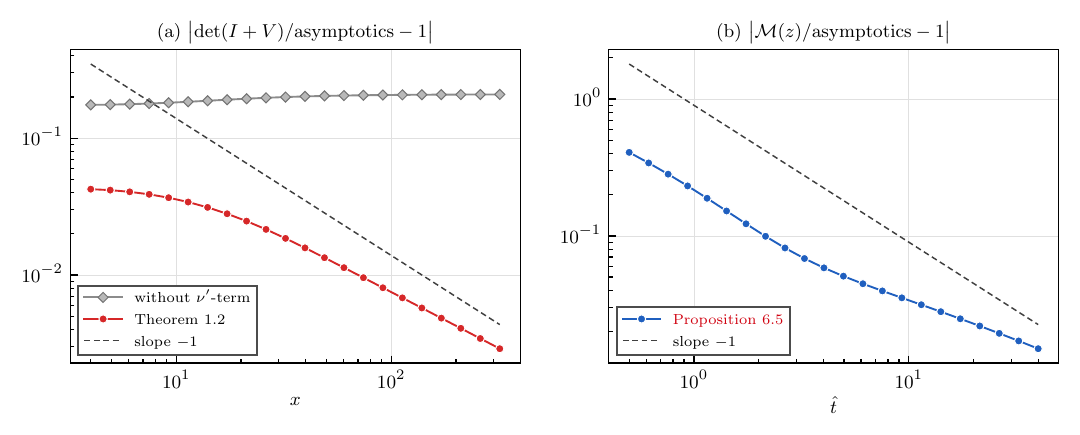}
\caption{Logarithmic plots of the relative errors of the asymptotic formulas in \cref{fig:num1}. (a) The data \eqref{eq:num-data}, with and without the $\nu'$-term. (b) The electron gas.}\label{fig:num2}
\end{figure}

We test \cref{thm:main,thm:gas,thm:bose} using the Nystr\"om method \cite{Bor10}. The first test isolates the $\nu'$ contribution to the amplitude \eqref{eq:A}. We take
\begin{equation}\label{eq:num-data}
\begin{aligned}
&u(\lambda)=\lambda-\frac{\lambda^2}4+\frac{(\lambda-2)^3}{10\,(1+(\lambda-2)^2)},\quad
g(\lambda)=0.3\,(1+\tfrac\ri2)\,\re^{-(\lambda-2)^2/4},\\
&\nu(\lambda)=0.25+0.12\tanh\lambda+0.06\,\ri,\quad
\vartheta(\lambda)=\frac{0.7}{1+\re^{\lambda^2-3}}.
\end{aligned}
\end{equation}
The part of $\ln A$ that comes from the variation of $\nu$ is
\begin{equation*}
\int_\R L(\lambda|\lambda_0)\,2\pi\nu'(\lambda)\cot(\pi\nu(\lambda))\,\rd\lambda=-0.2290-0.0435\,\ri.
\end{equation*}
\cref{fig:num1}(a), (b) compare \eqref{eq:GKM-thm} with the numerical determinant for $1\le x\le100$, where
\begin{equation*}
a(x)=-\int_\R L(\lambda|\lambda_0)\bigl(\ri xu'(\lambda)+g'(\lambda)\bigr)\rd\lambda.
\end{equation*}
Without the $\nu'$-term, the amplitude error settles at the value
\begin{equation*}
\Bigl|\exp\Bigl\{\int_\mathbb{R} L\,2\pi\nu'\cot(\pi\nu)\,\mathrm{d}\lambda\Bigr\}-1\Bigr|=0.208,
\end{equation*}
in agreement with \eqref{eq:A}. \Cref{fig:num2} shows the relative errors for both tests in \cref{fig:num1}.

\begin{figure}[htpb]
\centering
\includegraphics[width=0.7\textwidth]{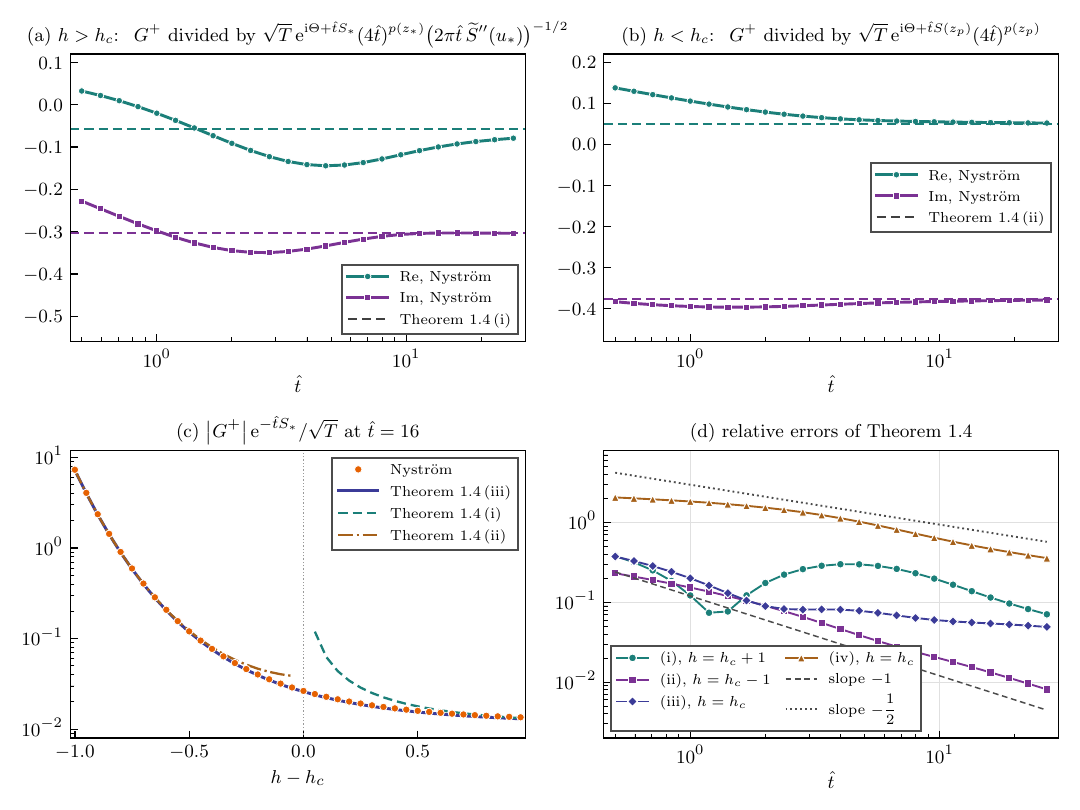}
\caption{The propagator of the electron gas for $\beta=1$ and $\lambda_0=2$, obtained by integrating the Nyström minor over the spin parameter. (a) $h=h_c+1$, (b) $h=h_c-1$. (c) $|G^+|\re^{-\hat tS_*}/\sqrt T$ at $\hat t=16$ across the transition. (d) Relative errors of \cref{thm:gas}(i)–(iv).}\label{fig:num3}
\end{figure}

\begin{figure}[!htbp]
\centering
\includegraphics[width=0.7\textwidth]{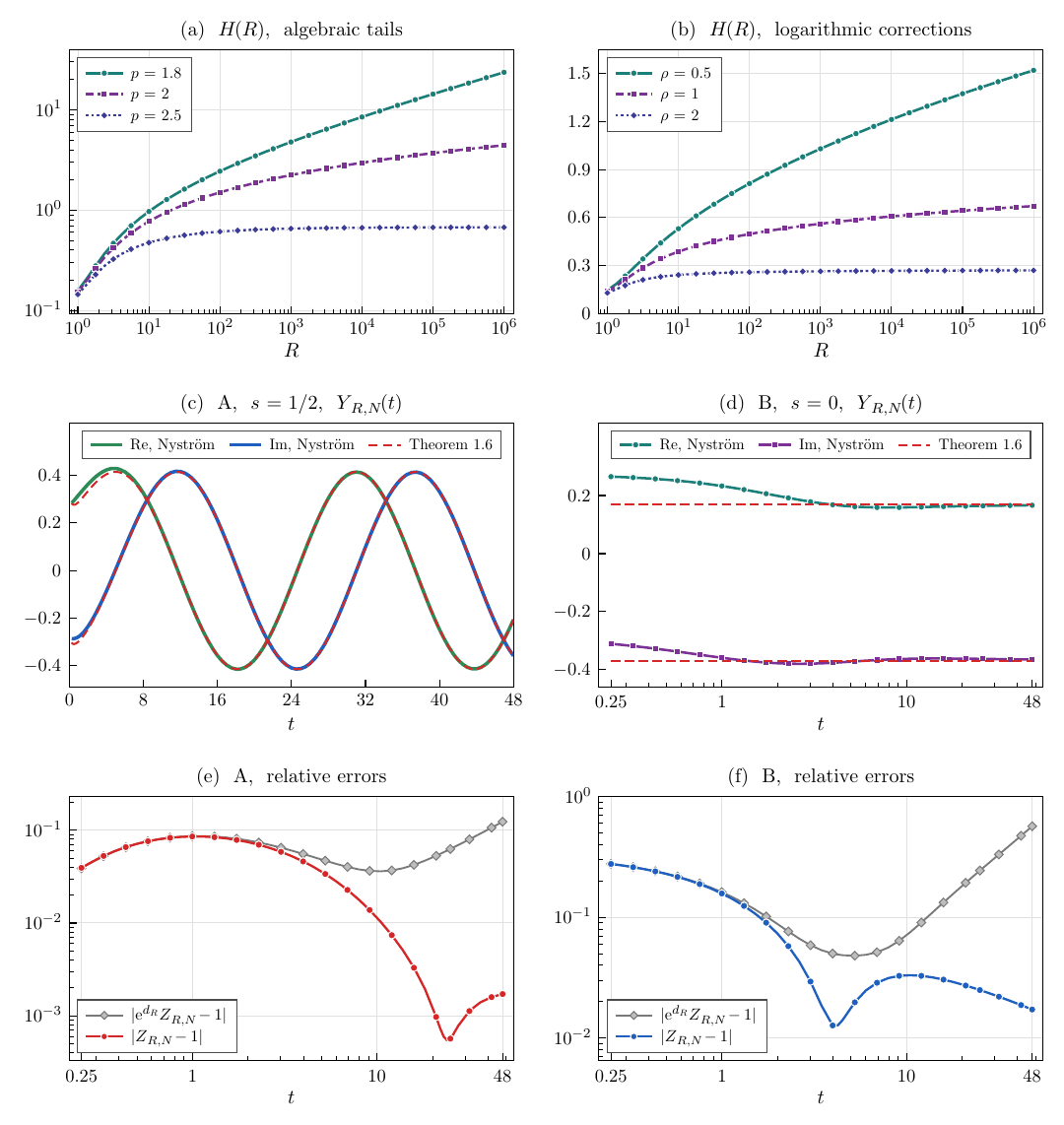}
\caption{Numerical tests of \cref{thm:bose}.
(a),(b) $H(R)$ for \eqref{eq:bo-example} and \eqref{eq:bo-border}, respectively, with $a=1/4$ in both panels and $Q=1$ in (a).
(c),(d) Real and imaginary parts of $Y_{R,N}(t)=\re^{t\alpha_R}(2t)^{-\operatorname{Re}\gamma_s}g_{R,N}$ for \eqref{eq:bo-tests} with $R=8$. The dashed curves give $\mathcal K_\vartheta(s)\re^{\ri ts^2+\ri\operatorname{Im}(\gamma_s)\ln(2t)}$. (e),(f) Relative errors.}\label{fig:bo-tests}
\end{figure}

Second, panels (c) and (d) of Figure \ref{fig:num1} concern the electron gas with $\beta=1$ and $\lambda_0=2$. We compare the Fredholm minor $\mathcal M(z)$ of \cref{sec:gas} with its asymptotics in \cref{prop:gas-minor}. The two curves differ visibly for $\hat t<2$ and approach each other as $\hat t$ increases.

Third, Figure \ref{fig:num3} shows the spin integral for the same parameters. At $h=h_c+1$, the saddle approximation converges slowly, whereas at $h=h_c-1$, the pole approximation is already sufficiently accurate on moderate time scales. These fields correspond to negative chemical potentials.

For $(\lambda_0,\beta)=(4,7)$ and $h=h_c$ ($\mu/T\simeq1.19$), the relative error $|G^+_{\rm asymp}/G^+_{\rm num}-1|$ at $\hat t=32$ is $0.68\%$ for the uniform approximation \eqref{eq:gas-unif} and $33.61\%$ for the leading term in \cref{thm:gas}(iv).

We test the complex coefficient in \eqref{eq:bo-main} using the two fillings
\begin{equation}\label{eq:bo-tests}
 \mathrm{A}:\quad \vartheta(q)=\frac1{4(1+q^2)^2},\quad s=\tfrac12,
 \quad
 \mathrm{B}:\quad \vartheta(q)=\frac{q^2}{(1+q^2)^3},\quad s=0.
\end{equation}
In Figure \ref{fig:bo-tests}(a),(b),
\begin{equation*}
H(R)=\int_{-R}^R |V(q,q)|\,\rd q
\end{equation*}
at $(x,t)=(0,1)$ is bounded if and only if $M_1(\vartheta)<\infty$. In (c)-(f), $g_{R,N}$ is the $N$-point Nystr\"om approximation on $[-R,R]$ with $G_0$ unchanged, and $\alpha_R$ is the integral in \eqref{eq:bo-data} over this interval. In (e),(f), $Z_{R,N}$ is the ratio of $Y_{R,N}$ to the complex leading term in the caption, and $d_R=t(\alpha_\vartheta(s)-\alpha_R)$ accounts for the omitted tail.

\subsection{Organisation}
The remainder of the paper is organized as follows. \Cref{sec:static} proves \cref{thm:static}. In \cref{sec:dynamic} we carry out the steepest descent analysis at fixed $\lambda_0$, with all constants depending explicitly on the data. \Cref{sec:constant} determines the integration constant along the translation family. \Cref{sec:decay} removes the decay assumption and thereby completes the proof of \cref{thm:main}. \Cref{sec:gas} proves \cref{thm:gas,prop:gas-lowT}. \Cref{sec:bose} proves \cref{thm:bose}, compares the two amplitude normalisations and discusses algebraically decaying fillings. In \cref{sec:conclusion}, we discuss open problems, including the case of zeros on the real axis. \Cref{app:model} solves the model RH problem at the saddle point.

% ====================================================================
\section{The static determinant on the real line}\label{sec:static}
% ====================================================================

This section proves \cref {thm:static}. Hypotheses (i)–(iv) of the theorem are assumed to hold for all subsequent arguments.

\subsection{The integrable kernel and its RH problem}
Set
\begin{equation}\label{eq:ELER}
E_L=\begin{pmatrix}a_1\re^{\ri xq/2}\\ a_2\re^{-\ri xq/2}\end{pmatrix},\quad
E_R=\frac1{2\pi\ri}\begin{pmatrix}b_1\re^{-\ri xq/2}\\ b_2\re^{\ri xq/2}\end{pmatrix},
\end{equation}
so that
\begin{equation*}
V(\lambda,\mu)=\frac{E_L(\lambda)^{\mathsf T}E_R(\mu)}{\lambda-\mu}.
\end{equation*}

\begin{lemma}\label{lem:trace}
The operator $\widehat V=\rho V\rho^{-1}$ is trace class on $L^2(\R)$. Its Fredholm determinant and the diagonal of its resolvent kernel coincide with those obtained from the Fredholm series of $V$. If $m$ is a bounded smooth function and $V_m$ is given by
\begin{equation}\label{eq:Vstaticm}
V_m(\lambda,\mu)=\frac{ma_1(\lambda)b_1(\mu)\,\re^{\ri x(q(\lambda)-q(\mu))/2}+ma_2(\lambda)b_2(\mu)\,\re^{-\ri x(q(\lambda)-q(\mu))/2}}{2\pi\ri(\lambda-\mu)}.
\end{equation}
Then,
\begin{equation*}
\rho V_m\rho^{-1}=M_m\widehat V, \quad (M_mf)(\lambda)=m(\lambda)f(\lambda).
\end{equation*}
\end{lemma}

\begin{proof}
Let
\begin{equation*}
A_1=a_1\re^{\ri xq/2}, \quad A_2=a_2\re^{-\ri xq/2}, \quad B_1=b_1\re^{-\ri xq/2}, \quad B_2=b_2\re^{\ri xq/2}.
\end{equation*}
In terms of $\sum_iA_i(\mu)B_i(\mu)=0$, we have
\begin{equation*}
\widehat V(\lambda,\mu)=\frac1{2\pi\ri}\sum_{i=1}^2\frac{(\rho A_i)(\lambda)-(\rho A_i)(\mu)}{\lambda-\mu}\,\frac{B_i(\mu)}{\rho(\mu)}.
\end{equation*}
For $f\in H^2\cap W^{2,\infty}$, the difference quotient and its $\mu$-derivative are bounded in $L^2$ with respect to $\lambda$. 
The following criterion can be obtained by expressing $K$ as a product of two Hilbert–Schmidt operators via $(1-\partial_\mu^2)^{-1/2}(1+\mu^2)^{-a/2}$
\begin{equation*}
\|K\|_{1}\le C_a\bigl(\|(1+\mu^2)^{a/2}k\|_{L^2(\mathbb R^2)}+\|(1+\mu^2)^{a/2}\partial_\mu k\|_{L^2(\mathbb R^2)}\bigr),\quad a>\tfrac12,
\end{equation*}
and it implies the trace-class property. Indeed, condition (iv) guarantees that $\rho A_i$ and $(1+|\mu|)^aB_i/\rho$ possess the required regularity. Conjugation by $\rho$ leaves each determinant in the Fredholm series unchanged.
\end{proof}

Define
\begin{equation}\label{eq:G}
G=I+2\pi\ri\,E_LE_R^{\mathsf T}=\begin{pmatrix}1+F& a_1b_2\,\re^{\ri xq}\\ a_2b_1\,\re^{-\ri xq}&1-F\end{pmatrix},\quad \det G=1.
\end{equation}

\begin{figure}[htpb]
\centering
\includegraphics[width=0.85\textwidth]{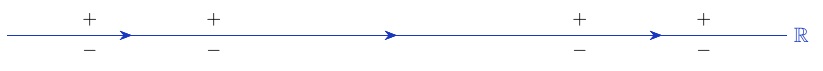}
\caption{The jump contour of \cref{rhp:chi}.}\label{fig:chi}
\end{figure}

\begin{rhp}\label{rhp:chi}
Find $\chi(\lambda)\in\C^{2\times2}$ such that
\begin{conds}
\cond{1}{Analyticity and class:} $\chi$ is analytic in $\C\setminus\R$, and
\begin{equation*}
\chi(\lambda)=I+\frac1{2\pi\ri}\int_\R\frac{h(\mu)}{\mu-\lambda}\,\rd\mu,\quad h\in L^2(\R),
\end{equation*}
with $\R$ oriented from left to right (see Figure \ref{fig:chi}). In particular $\chi_\pm$ exist and $\chi_\pm-I\in L^2(\R)$.
\cond{2}{Jump condition:} $\chi_+(\lambda)=\chi_-(\lambda)G(\lambda)$, $\lambda\in\R$.
\cond{3}{Normalization:} $\chi(\lambda)\to I$ as $\lambda\to\infty$ with $|\operatorname{Im}\lambda|\ge1$.
\end{conds}
\end{rhp}

Within the class (1), solutions are unique provided that $\det G=1$ \cite{Zhou89}. In what follows, invertibility and transposition refer to the weighted realisation in \cref{lem:trace}. In particular,
\begin{equation*}
\rho F_L=(I+\widehat V)^{-1}(\rho E_L),
\quad
\rho^{-1}F_R=(I+\widehat V^{\mathsf T})^{-1}(\rho^{-1}E_R),
\end{equation*}
where the transpose is taken with respect to the bilinear pairing.

\begin{lemma}\label{lem:IIKS}
Let $\det(I+V)\neq0$ and
\begin{equation*}
F_L=(I+V)^{-1}E_L, \quad F_R=(I+V^{\mathsf T})^{-1}E_R.
\end{equation*}
Then
\begin{equation}\label{eq:chi-static}
\chi(\lambda)=I+\int_\R\frac{F_L(\mu)E_R(\mu)^{\mathsf T}}{\mu-\lambda}\,\rd\mu
\end{equation}
is the unique solution of \cref{rhp:chi}. Here $\det\chi\equiv1$. On $\R$,
\begin{equation}\label{eq:FLFR-static}
F_L=\chi_\pm E_L,\quad F_R=\chi_\pm^{-\mathsf T}E_R.
\end{equation}
Conversely, if \cref{rhp:chi} is solvable, then $I+V$ is invertible. The resolvent $R=V(I+V)^{-1}$ has the kernel
\begin{equation*}
R(\lambda,\mu)=F_L(\lambda)^{\mathsf T}F_R(\mu)/(\lambda-\mu),
\end{equation*}
and
\begin{equation}\label{eq:Rdiag}
R(\lambda,\lambda)=\frac{F(\lambda)}{2\pi\ri}\bigl(\ri xq'(\lambda)+h'(\lambda)\bigr)+E_R(\lambda)^{\mathsf T}\chi_+(\lambda)^{-1}\chi_+'(\lambda)E_L(\lambda).
\end{equation}
\end{lemma}

\begin{proof}
Let $f=\rho E_L$, $g=\rho^{-1}E_R$, $K=\widehat V$, and $J=I+2\pi\ri f g^{\mathsf T}$. By (iv), $f,g\in L^2\cap L^\infty$. First assume that $I+K$ is invertible, and set
\begin{equation*}
 U=(I+K)^{-1}f,\quad H=(I+K^{\mathsf T})^{-1}g.
\end{equation*}
The density $Ug^{\mathsf T}$ in \eqref{eq:chi-static} belongs to $L^1\cap L^2$. Since $g^{\mathsf T}f=0$, the boundary formula gives
\begin{equation*}
 \chi_\pm f=f-KU=U,\quad
 \chi_+-\chi_-=2\pi\ri Ug^{\mathsf T}.
\end{equation*}
The same computation for
\begin{equation*}
 Y(z)=I-\int_\R \frac{H(t)f(t)^{\mathsf T}}{t-z}\,\rd t
\end{equation*}
yields $Y_\pm g=H$ and $Y_+=Y_-J^{-\mathsf T}$.

For any solution, $\det\chi-1$ has equal traces on the two sides of $\R$ and, by the Cauchy representation and the product inequality for Hardy spaces, belongs to $H^2+H^1$ in each half-plane. Since the traces from the two sides are locally integrable and equal, the two functions can be glued analytically across $\R$. On a disk of radius $R$, the integral of the modulus is $O(R^{3/2}+R)$ by the horizontal norm bounds. Letting $R\to\infty$, the area mean-value inequality gives $\det\chi=1$. Since the adjugate in dimension two is linear, applying the same reasoning to $\chi_1\chi_2^{-1}-I$ and $\chi Y^{\mathsf T}-I$ proves uniqueness and $Y=\chi^{-\mathsf T}$. This yields \eqref{eq:FLFR-static}.

Conversely, suppose that a solution exists and $(I+K)h=0$. The row
\begin{equation*}
 B(z)=\int_\R\frac{h(t)g(t)^{\mathsf T}}{t-z}\,\rd t
\end{equation*}
has density in $L^1\cap L^2$, tends to zero away from the real axis at infinity, and satisfies $B_\pm f=-Kh=h$, hence $B_+=B_-J$. Adding this row to the first row of $\chi$ preserves all conditions. Uniqueness forces $B=0$, whence $h=0$. Finally, the Fredholm alternative gives invertibility.

For
\begin{equation*}
\widehat R=K(I+K)^{-1}
\end{equation*}
and the multiplication operator $M_s$ given by multiplication by $\re^{\ri s\lambda}$, we have
\begin{equation*}
 [M_s,\widehat R]=(I+K)^{-1}[M_s,K](I+K)^{-1}.
\end{equation*}
After division by $\ri s$, dominated convergence shows that the middle kernel tends in Hilbert-Schmidt norm to
\begin{equation*}
f(\lambda)^{\mathsf T}g(\mu),
\end{equation*}
while on bounded rectangles the kernel on the left tends in $L^2$ to
\begin{equation*}
(\lambda-\mu)\widehat R(\lambda,\mu).
\end{equation*}
Removing the weights then gives the asserted formula. The analytic jump allows local continuation of the boundary factors by gluing after multiplication by $J$ or its inverse, so the unweighted quotient has a continuous diagonal.
 On that diagonal,
\begin{equation*}
F_L^{\mathsf T}F_R=E_L^{\mathsf T}E_R=0,
\end{equation*}
thus
\begin{equation*}
R(\lambda,\lambda)=F_L'(\lambda)^{\mathsf T}F_R(\lambda)=E_R^{\mathsf T}\chi_+^{-1}\chi_+'E_L+E_R^{\mathsf T}E_L'.
\end{equation*}
By \eqref{eq:ab}, the last term is
\begin{equation*}
E_R^{\mathsf T}E_L'=\frac1{2\pi\ri}\Bigl(\frac{\ri xq'}{2}(a_1b_1-a_2b_2)+a_1'b_1+a_2'b_2\Bigr)=\frac{F(\ri xq'+h')}{2\pi\ri}.
\end{equation*}
This completes the proof of the lemma.
\end{proof}

\vspace{-8pt}\subsection{A homotopy from the trivial kernel}\label{subsec:static-homotopy}
The branch $\cL=\ln(1+F)$ is defined by requiring that
\begin{equation*}
\cL\to0, \quad \operatorname{Re}\lambda\to-\infty.
\end{equation*}
Recall that hypothesis (iii) given in Theorem \ref{thm:static} provides two alternatives. If $|\operatorname{Im}\cL|\le2\pi-\varkappa$ on $\Omw$, we take
\begin{equation}\label{eq:path1}
F_\theta=\re^{\theta\cL}-1,\quad m_\theta=\frac{F_\theta}{F},\quad\theta\in[0,1].
\end{equation}
Alternatively, when $|1+\theta F|\ge\varkappa$ for all $\theta\in[0,1]$, we may set
\begin{equation}\label{eq:path2}
F_\theta=\theta F,\quad m_\theta=\theta.
\end{equation}
In both cases, we define
\begin{equation}\label{eq:Vstaticm-scaled}
V_\theta(\lambda,\mu)=\frac{m_\theta a_1(\lambda)b_1(\mu)\,\re^{\ri x(q(\lambda)-q(\mu))/2}+m_\theta a_2(\lambda)b_2(\mu)\,\re^{-\ri x(q(\lambda)-q(\mu))/2}}{2\pi\ri(\lambda-\mu)},
\end{equation}
by virtue of \eqref{eq:ab} and \eqref{eq:Vstatic}.

\begin{lemma}\label{lem:path}
The function $m_\theta$ is holomorphic on $\Omw$, and
\begin{equation}\label{eq:mtheta}
|m_\theta|\le C\theta,\quad |1+F_\theta|\ge\min\{1,\varkappa\},\quad |\operatorname{Im}\ln(1+F_\theta)|\le|\operatorname{Im}\cL|.
\end{equation}
For all $\theta\in[0,1]$, $V_\theta$ satisfies hypotheses (i)–(iv) uniformly. The quantities $N$ and $T_b$ are scaled by at most $C$. Furthermore, $\det(I+V_0)=1$, and for $\det(I+V_\theta)\neq 0$,
\begin{equation}\label{eq:dtheta}
\partial_\theta\ln\det(I+V_\theta)=\int_\mathbb R\frac{\dot F_\theta(\lambda)}{F_\theta(\lambda)}\,R_\theta(\lambda,\lambda)\,\mathrm d\lambda.
\end{equation}
As $V_\theta=M_{m_\theta}V$ and $F_\theta=m_\theta F$, the integrand equals
\begin{equation*}
\dot m_\theta(\lambda)\,\bigl(V(I+V_\theta)^{-1}\bigr)(\lambda,\lambda).
\end{equation*}
This expression remains regular at $\theta=0$ and at the zeros of $F$.

\end{lemma}

\begin{proof}
It can be seen that the poles of $m_\theta$ correspond to $\mathcal L\in 2\pi\ri\mathbb Z\setminus\{0\}$ and its zeros to $\theta\mathcal L\in 2\pi\ri\mathbb Z\setminus\{0\}$. Both cases are therefore excluded by the condition $|\operatorname{Im}\mathcal L|<2\pi$. For $|\mathcal L|\le 1$, Taylor expansion gives
\begin{equation*}
|m_\theta|\le C\theta,
\end{equation*}
with $m_\theta=\theta$ at $F=0$. Observe that $\mathcal L$ lies in a compact subset of $\{|\operatorname{Im}v|\le 2\pi-\varkappa\}$, so $|e^{\mathcal L}-1|$ is bounded away from zero on $\{|\mathcal L|\ge 1\}$. The remaining estimates follow immediately, and $e^{\theta\mathcal L}$ has no zeros.

By \cref{lem:trace}, $\widehat V_\theta=M_{m_\theta}\widehat V$ with $\widehat V=\widehat V_1$. We then obtain $\partial_\theta\widehat V_\theta=M_{\dot m_\theta}\widehat V$ in trace norm, and
\begin{equation*}
\partial_\theta\ln\det(I+V_\theta)
=\tr\bigl((I+\widehat V_\theta)^{-1}M_{\dot m_\theta}\widehat V\bigr)
=\tr\bigl(M_{\dot m_\theta}\widehat V(I+\widehat V_\theta)^{-1}\bigr).
\end{equation*}
Since $\dot m_\theta/m_\theta=\dot F_\theta/F_\theta$, the diagonal of the latter kernel is $(\dot F_\theta/F_\theta)R_\theta(\lambda,\lambda)$ wherever $m_\theta\neq 0$. At $\theta=0$, the kernel $V_0$ vanishes identically.

\end{proof}

\subsection{The scalar function \texorpdfstring{$\delta$}{delta} and the opening of lenses}
Define
\begin{equation}\label{eq:delta}
\delta(\lambda)=\exp\Bigl\{\frac1{2\pi\ri}\int_\R\frac{\cL(\mu)}{\mu-\lambda}\,\rd\mu\Bigr\},\quad\lambda\in\C\setminus\R.
\end{equation}

\begin{lemma}\label{lem:delta}
The function $\delta$ is analytic in $\C\setminus\R$. The asymptotic expansion of $\delta(\lambda)$ is
\begin{equation*}
\delta=1+\mathcal O(\lambda^{-1}), \quad \lambda\to\infty.
\end{equation*}
The jump condition has the form
\begin{equation}\label{eq:delta-jump}
\delta_+=\delta_-(1+F), \quad \lambda\in\R.
\end{equation}
$|\ln\delta|$ is bounded on $\C\setminus\R$. In particular, the restriction of $\delta$ to the upper half-plane admits an analytic continuation to $\{-w<\operatorname{Im}\lambda\le 0\}$ given by $\delta(1+F)$. A similar statement holds starting from the lower half-plane.
\end{lemma}

\begin{proof}
One observes that if $|F|\le c_\varkappa$, then $|\arg(1+F)|\le \tfrac\varkappa2$, where
\begin{equation*}
c_\varkappa=\min\left\{\tfrac12,\sin\tfrac\varkappa2\right\},
\end{equation*}
and $\mathcal L$ denotes the principal branch of the logarithm. In the first alternative of (iii), this holds. In the second, $\cL$ is the logarithm along the segment $[1,1+F]$, which avoids $0$. Therefore,
\begin{equation*}
|\cL|\le2|F|.
\end{equation*}
Otherwise,
\begin{equation*}
|F|\ge c_\varkappa, \quad |\cL|\le\ln(1+N)+|\ln\varkappa|+2\pi.
\end{equation*}
Hence
\begin{equation*}
|\cL(\lambda)|\le C\,\tilde{f}(\lambda)\le CN(1+|\lambda|)^{-2},\quad\lambda\in\Omw.
\end{equation*}
For $0<\operatorname{Im}\lambda<w/2$, we shift the line of integration in \eqref{eq:delta} to $\R-\ri w/2$, which gives
\begin{equation*}
|\ln\delta(\lambda)|\le\frac1{\pi w}\int_\R|\cL(\mu-\ri w/2)|\,\rd\mu\le C.
\end{equation*}
For $\operatorname{Im}\lambda\ge w/2$, the same bound follows directly. The jump arises from the Sokhotski–Plemelj formula, and the continuation from the same contour shift.
\end{proof}

Next, we introduce the first transformation
\begin{equation*}
\widehat\chi=\chi\,\delta^{-\sigma_3}.
\end{equation*}
Its jump matrix is
\begin{equation*}
G^{(1)}=\delta_-^{\sigma_3}G\,\delta_+^{-\sigma_3}
=\begin{pmatrix}1&a_1b_2\,\re^{\ri xq}\delta_+\delta_-\\ \dfrac{a_2b_1\,\re^{-\ri xq}}{\delta_+\delta_-}&1-F^2\end{pmatrix}.
\end{equation*}
We write
\begin{equation*}
\sigma_3=\operatorname{diag}(1,-1), \quad \sigma_+=E_{12}, \quad \sigma_-=E_{21},
\end{equation*}
where $E_{jk}$ denotes the matrix unit. $G^{(1)}$ admits the triangular factorization of the form
\begin{equation}\label{eq:factor-static}
G^{(1)}=(I+\beta_-\sigma_-)(I+\beta_+\sigma_+),
\end{equation}
where
\begin{equation*}
\beta_+=\frac{a_1b_2\,\re^{\ri xq}\delta^2}{1+F},\quad
\beta_-=\frac{a_2b_1\,\re^{-\ri xq}\delta^{-2}}{1+F},
\end{equation*}
and $\delta$ is taken from the upper half-plane in $\beta_+$ and from the lower half-plane in $\beta_-$.

\begin{figure}[htbp]
\centering
\includegraphics[width=0.82\textwidth]{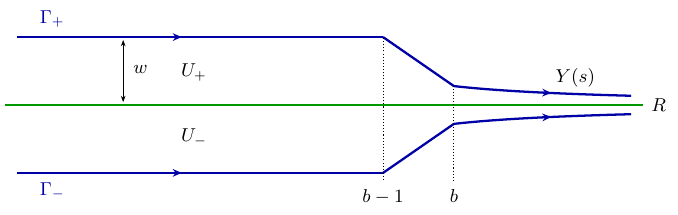}
\caption{The lens contours $\Gamma_\pm$ of \cref{rhp:Upsilon}. The real axis carries no jump.}\label{fig:lens-static}
\end{figure}

Let
\begin{equation}\label{eq:Y}
Y(r)=
\begin{cases}
w, & r\le b-1,\\
\text{linear}, & b-1\le r\le b,\\
\dfrac{w}{(1+x)\,Q(r)}, & r\ge b,
\end{cases}
\end{equation}
which is continuous on $\mathbb R$. Define
\begin{equation*}
\Gamma_\pm=\{r\pm\ri Y(r):r\in\mathbb R\},\quad
U_\pm=\{r+\ri y:0<\pm y<Y(r)\},\quad
\Sigma=\Gamma_+\cup\Gamma_-,
\end{equation*}
where $\Gamma_\pm$ are oriented from left to right (see \cref{fig:lens-static}).

Define
\begin{equation}\label{eq:Upsilon-static}
\Upsilon(\lambda)=
\begin{cases}
\widehat\chi\,(I+\beta_+\sigma_+)^{-1}, & \lambda\in U_+,\\
\widehat\chi\,(I+\beta_-\sigma_-), & \lambda\in U_-,\\
\widehat\chi, & \text{elsewhere}.
\end{cases}
\end{equation}
By \eqref{eq:factor-static}, the jump across $\R$ cancels, and $\Upsilon$ satisfies the following RH problem.

\begin{rhp}\label{rhp:Upsilon}
Find $\Upsilon(\lambda)\in\C^{2\times2}$ such that
\begin{conds}
\cond{1}{Analyticity and class:} $\Upsilon$ is analytic on $\mathbb{C}\setminus\Sigma$, and $\Upsilon = I + \mathcal{C}_\Sigma h$ is the Cauchy integral over $\Sigma$ for some $h\in L^2(\Sigma)$. In particular, the boundary values $\Upsilon_\pm$ exist a.e., with $\Upsilon_\pm - I\in L^2(\Sigma)$.

\cond{2}{Jump condition:} $\Upsilon_+=\Upsilon_-(I+\beta_+\sigma_+)$ on $\Gamma_+$ and $\Upsilon_+=\Upsilon_-(I+\beta_-\sigma_-)$ on $\Gamma_-$, a.e.
\cond{3}{Normalization:} $\Upsilon(\lambda)\to I$ as $\lambda\to\infty$ with $\operatorname{dist}(\lambda,\Sigma)\ge1$.
\end{conds}
\end{rhp}

For the tail estimate,
\begin{equation*}
|\operatorname{Im} q(r+\ri y)|\le \int_0^{|y|} |q'(r+\ri s)|\,\rd s \le |y|\,Q(r),
\end{equation*}
since $q$ is real on $\mathbb R$. Then, on $\Gamma_\pm\cap\{\operatorname{Re}\lambda\ge b\}$,
\begin{equation}\label{eq:tail-exp}
|\mathrm e^{\pm\ri xq}|\le \mathrm e^{xY(r)Q(r)}\le \mathrm e^{w}.
\end{equation}

\begin{lemma}\label{lem:geometry}
\begin{enumerate}[label=\textup{(\roman*)},leftmargin=2em]
\item $Y$ is Lipschitz continuous, with $0<Y\le w$ and $\operatorname{Lip}(Y)\le w(1+C_Q)$.
\item The Cauchy boundary operators $\mathcal C_\pm$ are bounded on $L^2(\Sigma)$, with operator norm $c_\Sigma$ depending only on $w$ and $C_Q$.
\item For $\lambda\in\mathbb R$,
\begin{equation*}
\operatorname{dist}(\lambda,\Sigma)\ge d_0 \quad (\lambda\le b-1),\quad
\operatorname{dist}(\lambda,\Sigma)\ge\frac{c\,w}{(1+x)\,Q(\lambda)} \quad (\lambda>b-1),
\end{equation*}
where $d_0=d_0(w)>0$.
\end{enumerate}
\end{lemma}

\begin{proof}
On the tail of contours $\Gamma_\pm$,
\begin{equation*}
|Y'| = w|Q'|/((1+x) Q^2) \le wC_Q,
\end{equation*}
while on $[b-1,b]$ the slope is at most $w$. This establishes (i). For (ii), the Cauchy operator associated with each Lipschitz graph $\Gamma_\pm$ is bounded on that graph \cite{CMM82}. As for the cross terms, $\mathcal C_{\Gamma_+} f$ is analytic below $\Gamma_+$, and $\Gamma_-$ lies within the vertical cones of $\Gamma_+$, whose aperture depends only on $\operatorname{Lip}(Y)$. Consequently, on $\Gamma_-$,
\begin{equation*}
|\mathcal C_{\Gamma_+} f| \le \mathcal N (\mathcal C_{\Gamma_+} f),
\end{equation*}
and the nontangential maximal operator is $L^2$-bounded. Finally, for a Lipschitz graph,
\begin{equation*}
\operatorname{dist}(\lambda,\Gamma_\pm) \ge Y(\lambda)/\sqrt{1+\operatorname{Lip}(Y)^2},
\end{equation*}
and for $\lambda\in[b-1,b]$,
\begin{equation*}
Q(b) \le \mathrm e^{C_Q}Q(\lambda).
\end{equation*}

\end{proof}

Set
\begin{equation*}
W = J_\Upsilon - I, \quad \varepsilon = \mathrm e^{-c_0 w x} + T_b.
\end{equation*}

\begin{lemma}\label{lem:jumps-static}
On $\Sigma$, we have the following estimates
\begin{equation*}
|W(\lambda)|\le C\,\tilde{f}(\lambda)\times
\begin{cases}
\mathrm e^{-c_0 w x}, & \operatorname{Re}\lambda\le b-1,\\
1, & b-1\le \operatorname{Re}\lambda\le b,\\
\mathrm e^{w}, & \operatorname{Re}\lambda\ge b.
\end{cases}
\end{equation*}
Here $\|W\|_{L^1\cap L^\infty(\Sigma)}\le C\varepsilon$.
\end{lemma}

\begin{proof}
For $\operatorname{Re}\lambda\le b$, hypothesis (i) implies
\begin{equation*}
\operatorname{Im}q\ge c_0 Y(\operatorname{Re}\lambda)\ge0, \quad \operatorname{Re}\lambda\in\Gamma_+.
\end{equation*}
By Schwarz reflection, the analogous bound holds for $-\operatorname{Im}q$ on $\Gamma_-$. For $r\ge b$, we rely on \eqref{eq:tail-exp}. The remaining factors in $\beta_\pm$ are bounded owing to \cref{lem:delta}, and $|1+F|\ge\varkappa$. On $\{\operatorname{Re}\lambda\ge b-1\}$, we obtain
\begin{equation*}
\tilde{f}\le T_b(1+|\lambda|)^{-2},
\end{equation*}
which yields the desired norm bound.

\end{proof}

\subsection{The small-norm problem without a local parametrix}
We introduce the operator $\mathcal C_W $ by
\begin{equation*}
\mathcal C_W f=\mathcal C_-(fW).
\end{equation*}
The following proposition holds.

\begin{proposition}\label{prop:smallnorm-static}
There exist $x_0,\epsilon_0>0$ such that the statement below holds uniformly for $\theta\in[0,1]$ for all $x\ge x_0$ satisfying $(1+x)T_b\le\epsilon_0$.
\begin{enumerate}[label=\textup{(\roman*)},leftmargin=2em]
\item \cref{rhp:Upsilon} has a unique solution
\begin{equation*}
\Upsilon(\lambda)=I+\frac1{2\pi\ri}\int_\Sigma\frac{\mu(s)W(s)}{s-\lambda}\,\rd s,\quad
\|\mu-I\|_{L^2(\Sigma)}+\|\mu W\|_{L^1(\Sigma)}\le C\varepsilon,
\end{equation*}
where $(I-\mathcal C_W)\mu=I$. In particular, $\det(I+V)\neq0$.
\item For $\lambda\in\R$,
\begin{gather*}
|\Upsilon(\lambda)-I|+|\Upsilon'(\lambda)|\le C\varepsilon,\quad\lambda\le b-1,\\
|\Upsilon(\lambda)-I|\le C(1+x)Q(\lambda)\,\varepsilon,\quad|\Upsilon'(\lambda)|\le C(1+x)^2Q(\lambda)^2\varepsilon,\quad\lambda>b-1.
\end{gather*}
\end{enumerate}
\end{proposition}

\begin{proof}
Choose $x_0$, $\epsilon_0$ satisfying $c_\Sigma C\bigl(\re^{-c_0 w x_0}+\epsilon_0\bigr)\le \tfrac12$. Then,
\begin{equation*}
\|\mathcal C_W\|_{L^2(\Sigma)}\le c_\Sigma\|W\|_{L^\infty}\le \tfrac12.
\end{equation*}
Thus the Neumann series converges, and
\begin{equation*}
\|\mu-I\|_{L^2}\le 2c_\Sigma\|W\|_{L^2}\le C\varepsilon,\quad
\|\mu W\|_{L^1}\le\|W\|_{L^1}+\|\mu-I\|_{L^2}\|W\|_{L^2}\le C\varepsilon.
\end{equation*}
Let $r=\operatorname{dist}(\lambda,\Sigma)$. Then
\begin{equation*}
|\Upsilon(\lambda)-I|\le\frac{\|\mu W\|_{L^1}}{2\pi r},\quad
|\Upsilon'(\lambda)|\le\frac{\|\mu W\|_{L^1}}{2\pi r^2},
\end{equation*}
and \cref{lem:geometry}(iii) yields (ii). 

It remains to verify the Cauchy representation in \cref{rhp:chi}. We can see from \cref{lem:geometry} that $\Upsilon-I$ has uniformly bounded horizontal $L^2$ norms. Inside the lenses the triangular factors and their inverses differ from $I$ by $O((1+|\operatorname{Re}z|)^{-2})$. The bounded Cauchy integral $\ln\delta$ has uniformly bounded horizontal $L^2$ norms, and the same holds for $\delta^{\pm1}-1$. Hence \cref{lem:IIKS} gives $\det(I+V)\ne0$.
\end{proof}

Returning from $\Upsilon$ to $\chi$ on the real axis is a straightforward computation. Set
\begin{equation}\label{eq:fLfR}
f_L=\begin{pmatrix}\delta_-a_1\re^{\ri xq/2}\\ \delta_+^{-1}a_2\re^{-\ri xq/2}\end{pmatrix},\quad
f_R=\frac1{2\pi\ri}\begin{pmatrix}\delta_+^{-1}b_1\re^{-\ri xq/2}\\ \delta_-b_2\re^{\ri xq/2}\end{pmatrix}.
\end{equation}

\begin{lemma}\label{lem:back}
On $\R$, we have
\begin{equation*}
\chi_+=\Upsilon(I+\beta_+\sigma_+)\delta_+^{\sigma_3},
\end{equation*}
and
\begin{equation}\label{eq:FL-Upsilon}
F_L=\Upsilon f_L,\quad F_R=\Upsilon^{-\mathsf T}f_R,\quad
R(\lambda,\lambda)=f_L'^{\mathsf T}f_R+f_R^{\mathsf T}\,\Upsilon^{-1}\Upsilon'\,f_L.
\end{equation}
The second term of $R(\lambda,\lambda)$ satisfies
\begin{equation}\label{eq:Rerr}
\int_\R\Bigl|\frac{\dot F_\theta}{F_\theta}\,(f_R^{\mathsf T}\,\Upsilon^{-1}\Upsilon'\,f_L)\Bigr|\,\rd\lambda\le C\bigl(\re^{-cx}+(1+x)T_b\bigr),\quad c=\tfrac12c_0w.
\end{equation}
\end{lemma}

\begin{proof}
Since $\det\Upsilon = 1$ implies $|\Upsilon^{-1}| = |\Upsilon|$, we have
\begin{equation*}
|\Upsilon^{-1}\Upsilon'| \le |\Upsilon'| + |\Upsilon - I|\,|\Upsilon'|.
\end{equation*}
By \eqref{eq:mtheta},
\begin{equation*}
\Bigl|\frac{\dot F_\theta}{F_\theta}\Bigr|\,|f_L|\,|f_R|
\le C\,\frac{|\cL\re^{\theta\cL}|}{|F|}\,\tilde{f}
\le C\,\tilde{f}.
\end{equation*}
We know from \Cref{prop:smallnorm-static}(ii) that the integrand is bounded by $C\tilde{f}\varepsilon$ when $\lambda\le b-1$ and by
$C\tilde{f}\,\bigl[(1+x)^2Q^2\varepsilon + (1+x)^3Q^3\varepsilon^2\bigr]$ when $\lambda>b-1$. On the latter region,
\begin{equation*}
\int\tilde{f}Q^k \le T_b\int(1+|\lambda|)^{-2}, \quad k\le3.
\end{equation*}
Finally, the lemma holds.

\end{proof}

\subsection{Integration along the homotopy: proof of \texorpdfstring{\cref{thm:static}}{Theorem 1.1}}\label{subsec:proof-static}
The main term in Theorem \ref{thm:static} is given explicitly in \eqref{eq:FL-Upsilon}. It remains to treat the rest.
\begin{lemma}\label{lem:main-static}
On $\R$,
\begin{equation}\label{eq:main-static}
f_L'^{\mathsf T}f_R=\frac{F}{2\pi\ri\,(1+F)}\Bigl[\ri xq'+h'+(\ln\delta_+\delta_-)'\Bigr].
\end{equation}
Along the contour, $h'$ remains unchanged, but $F$ in \eqref{eq:main-static} is replaced by $F_\theta$. The corresponding $\ln\delta^{(\theta)}_+\delta^{(\theta)}_-$ is the function constructed from $\ln(1+F_\theta)$.

\end{lemma}

\begin{proof}
The lemma follows by using $\delta_-/\delta_+=(1+F)^{-1}$.
\end{proof}

By Plemelj's formula,
\begin{equation}\label{eq:lndelta-sum}
\ln\delta_+\delta_-=2\,\mathcal H\ell,\quad(\mathcal Hf)(\lambda)=\mathrm{p.v.}\int_\R\frac{f(\mu)}{\lambda-\mu}\,\rd\mu,\quad\ell=-\frac{\cL}{2\pi\ri},
\end{equation}
where the operator $\mathcal H$ is skew-adjoint and commutes with $\partial_\lambda$.

\begin{lemma}\label{lem:Hilbert}
The following identity holds
\begin{equation}\label{eq:Hilbert}
-\frac12\int_\R\ell\,(\ln\delta_+\delta_-)'\,\rd\lambda=\int_\R\ell'\,\mathcal H\ell\,\rd\lambda
=\frac12\iint_{\R^2}\frac{\ell'(\lambda)\ell(\mu)-\ell(\lambda)\ell'(\mu)}{\lambda-\mu}\,\rd\lambda\,\rd\mu,
\end{equation}
and the integrand in the last term is absolutely integrable.
\end{lemma}

\begin{proof}
The first equality follows from skew-adjointness. For the second equality, we express the principal value as a limit over the set $\{|\lambda-\mu|>\epsilon\}$, which is symmetric under $\lambda\leftrightarrow\mu$. On $\Omega_{w/2}$, using Cauchy estimates, we obtain
\begin{equation*}
|\ell^{(k)}|\le C(1+|\lambda|)^{-2}, \quad k\le 2.
\end{equation*}
By the mean value theorem, the symmetric kernel is bounded by
\begin{equation*}
C(1+|\lambda|)^{-4}, \quad |\lambda-\mu|<1,
\end{equation*}
and by a product of two decaying functions otherwise. The proof is then complete by the dominated convergence theorem.

\end{proof}

From \cref{lem:back,lem:main-static}, we get
\begin{equation*}
\partial_\theta\ln\det(I+V_\theta)=\int_\R\frac{\dot F_\theta}{2\pi\ri(1+F_\theta)}\Bigl[\ri xq'+h'+\bigl(\ln\delta^{(\theta)}_+\delta^{(\theta)}_-\bigr)'\Bigr]\rd\lambda+\mathcal E_\theta,
\end{equation*}
with $|\mathcal E_\theta|$ bounded by the right-hand side of \eqref{eq:Rerr}. Since $\theta\cL$ is the admissible branch of $\ln(1+F_\theta)$, on the first path
\begin{equation*}
\frac{\dot F_\theta}{1+F_\theta}=\cL,\quad\ln\delta^{(\theta)}=\theta\ln\delta.
\end{equation*}
The first two terms inside the bracket thus yield $-\int\ell(\ri xq'+h')$, while the third gives $-\theta\int\ell(\ln\delta_+\delta_-)'$. Integration over $\theta\in[0,1]$ and \cref{lem:Hilbert} yield
\begin{equation*}
\ln\det(I+V)=-\int_\R\ell\,(\ri xq'+h')\,\rd\lambda+\frac12\iint_{\R^2}\frac{\ell'(\lambda)\ell(\mu)-\ell(\lambda)\ell'(\mu)}{\lambda-\mu}\,\rd\lambda\,\rd\mu+\int_0^1\mathcal E_\theta\,\rd\theta.
\end{equation*}
On the second path, the first two terms integrate to the same expression. For the third term, set
\begin{equation*}
\ell_\theta=-\ln(1+\theta F)/(2\pi\ri).
\end{equation*}
Then,
\begin{equation*}
F/(2\pi\ri(1+\theta F))=-\partial_\theta\ell_\theta,
\end{equation*}
 and
\begin{equation*}
-2\int_0^1\!\!\int_\R\partial_\theta\ell_\theta\,\mathcal H\ell_\theta'\,\rd\lambda\,\rd\theta
=\int_0^1\frac{\rd}{\rd\theta}\Bigl(\int_\R\ell_\theta'\,\mathcal H\ell_\theta\,\rd\lambda\Bigr)\rd\theta
=\int_\R\ell'\,\mathcal H\ell\,\rd\lambda.
\end{equation*}
By \cref{prop:smallnorm-static}, the determinant remains nonvanishing along the path. Consequently, $\ln\det(I+V_\theta)$ is continuous in $\theta$ and vanishes at $\theta=0$. This establishes \eqref{eq:static}.

\begin{remark}\label{rem:static}
For $q(\lambda)=\lambda$, $h=0$, and $b=\infty$, the kernel is that of a truncated Wiener-Hopf operator of length $x$ with symbol $1+F$, and \eqref{eq:static} recovers the Akhiezer-Kac formula \cite{Kac54,Achiezer64}. The constant appears in \cite{KKMST09}, and a Fourier transform gives $\int_0^\infty y\,\hat\ell(y)\hat\ell(-y)\,\rd y$ modulo normalization \cite{BC03}. For $q(\lambda)=\lambda$ and general $h$, \eqref{eq:static} reduces to the real-axis formula from \cite{Sla10}, under the condition that $1+F$ has no zeros in the strip.

\end{remark}
% ====================================================================
\section{Steepest descent at a fixed saddle point with explicit constants}\label{sec:dynamic}
% ====================================================================

In this section, $\lambda_0$ is fixed and conditions \ref{A1}-\ref{A5} from subsection \ref{subsec:notation} hold. We further impose only the following qualitative assumption to ensure that the operators are trace class and the Cauchy integrals converge
\begin{equation}\label{eq:qual-decay}
\sup_{\Omw}(1+|\lambda|)^m|\vartheta(\lambda)|<\infty\quad\text{for all } m\ge0.
\end{equation}
It is removed in \cref{sec:decay}. The bounds for the final large-$x$ remainder depend only on
\begin{multline}\label{eq:data-norms}
\mathfrak D=\Bigl(w,\ k,\ C_u,\ c_u,\ \eta,\ |u''(\lambda_0)|^{\pm1},\ \sup_{D_{\delta_0}(\lambda_0)}|u'''|,\ \mathfrak n,\\ \mathfrak N_0,\ \|\vartheta\|_{L^1(\mathbb R)},\Lambda,\ \varkappa_0,\ \varkappa_\varphi,\ \varkappa_1,\ \delta_0,\ \tfrac12-|\operatorname{Re}\tau_0|\Bigr),
\end{multline}
where
\begin{equation*}
\mathfrak n=\max_{j\le2}\sup_{\Omw}(|\nu^{(j)}|+|g^{(j)}|), \quad \mathfrak N_0=\sup_{\Omw}|\vartheta|, \quad \Lambda=\sup|L_\ell|+\sup|L_r|,
\end{equation*}
and $\varkappa_\varphi$ denotes the infimum of $|\varphi_\ell|$ over $\Omw$ and of $|\varphi_r|$ over $\Omw\cap\{\operatorname{Re}\lambda\ge\lambda_0-\delta_0\}$, and $\varkappa_1=\inf|1-\vartheta|$ over this latter set. These quantities are positive and finite under \ref{A1}-\ref{A5}. We set $u(\lambda_0)=0$ for normalization. Indeed, the map $u\mapsto u+c$ multiplies $e$, so $E_L(\lambda)^{\mathsf T}E_R(\mu)$ remains invariant. Thus it can be seen that, on $\Omw$, 
\begin{equation*}
|u|\le C_u(1+|\lambda-\lambda_0|)^{k+1}.
\end{equation*}

\subsection{The RH problem of the dynamic kernel and the trace identity}
Let $E_L$, $E_R$ be as in \eqref{eq:GKM-kernel}. Set
\begin{equation*}
E=-eC_-+\varsigma e^{-1}, \quad \sin(\pi\nu)\,\varsigma=\tfrac\ri2\re^{\ri\pi\nu},
\end{equation*}
where $\varsigma=(\re^{-2\pi\ri\nu}-1)^{-1}$. The functions $E_L$, $E_R$ are regular at integer $\nu$, and $E_L^{\mathsf T}E_R=0$. Here and below, determinants and traces are those of $\rho V\rho^{-1}$, where $\rho=(1+\lambda^2)^{-k'}$ with $k'$ sufficiently large. By \eqref{eq:qual-decay} and the argument in \cref{lem:trace}, the operator $\rho V\rho^{-1}$ is of trace class.

\begin{figure}[htbp]
\centering
\includegraphics[width=0.85\textwidth]{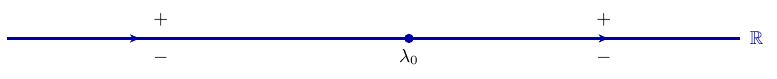}
\caption{The jump contour of \cref{rhp:chi-dyn}.}\label{fig:chi-dyn}
\end{figure}

\begin{rhp}\label{rhp:chi-dyn}
Find $\chi(\lambda)\in\C^{2\times2}$ such that
\begin{conds}
\cond{1}{Analyticity and class:} $\chi$ is analytic in $\C\setminus\R$, with continuous boundary values and $\chi-I$ the Cauchy integral of an $L^2(\R)$ density.
\cond{2}{Jump condition:} $\chi_-(\lambda)=\chi_+(\lambda)G(\lambda)$ for $\lambda\in\R$ (see Figure \ref{fig:chi-dyn}), where
\begin{equation*}
G=I+2\pi\ri\,E_RE_L^{\mathsf T}=I+4\vartheta\sin^2(\pi\nu)\begin{pmatrix}-eE&E^2\\-e^2&eE\end{pmatrix}.
\end{equation*}
\cond{3}{Normalization:} $\chi(\lambda)=I+\mathcal O(\lambda^{-1})$ as $\lambda\to\infty$, $|\operatorname{Im}\lambda|\ge w/2$.
\end{conds}
\end{rhp}

For the same pair $E_L,E_R$, the solution of \cref{rhp:chi-dyn} is the inverse transpose of the solution of \cref{rhp:chi}. Thus the determinant and uniqueness arguments in \cref{lem:IIKS} apply here as well. In particular, existence implies invertibility of $I+\rho V\rho^{-1}$. Conversely, if $\det(I+V)\ne0$, then
\begin{equation*}
\chi(\lambda)=I-\int_\mathbb R\frac{F_R(\mu)E_L(\mu)^{\mathsf T}}{\mu-\lambda}\,\rd\mu
\end{equation*}
gives the unique solution, with $\det\chi\equiv 1$. On $\mathbb R$, $F_R=\chi_\pm E_R$ and $F_L^{\mathsf T}=E_L^{\mathsf T}\chi_\pm^{-1}$, where $F_L$ and $F_R$ are as defined in \cref{lem:IIKS}. The density estimates below also give the stated normalisation. Its derivative admits no bound in terms of $|\vartheta|$ alone. For instance, when $g=\nu=0$, $V=0$ and $(F_R E_L^{\mathsf T})_{12}=\frac{\ri}{2\pi}\vartheta\re^{\ri xu}$, whereas $\vartheta'/\vartheta$ fails to be bounded near the zeros of $\vartheta$. Therefore, we instead factor $\vartheta$ out of the dependence of the kernel on its second variable. Since $E_R(\lambda)$ carries the factor $\vartheta(\lambda)$, we may write
\begin{equation*}
V(\mu,\lambda)=\vartheta(\lambda)\,\widetilde V(\mu,\lambda),\quad
\widetilde V(\mu,\lambda)=\frac{E_L(\mu)^{\mathsf T}\widetilde E_R(\lambda)}{\mu-\lambda},\quad
\widetilde E_R=\frac{4\sin(\pi\nu)}{2\pi\ri}\begin{pmatrix}E\\ e\end{pmatrix},
\end{equation*}
and $\widetilde V$ remains well defined even at points where $\vartheta$ vanishes. Using the resolvent equation
\begin{equation*}
F_R(\lambda)=E_R(\lambda)-\int_\R V(\mu,\lambda)F_R(\mu)\,\rd\mu,
\end{equation*}
we then obtain $F_R=\vartheta H$, where
\begin{equation*}
H(\lambda)=\widetilde E_R(\lambda)-\int_\R\widetilde V(\mu,\lambda)\,F_R(\mu)\,\rd\mu.
\end{equation*}

The boundedness of the kernel $\widetilde V(\mu,\lambda)$ and of its $\lambda$-derivative is ensured by a polynomial bound in $|\lambda|,|\mu|$. It remains to verify that $(1+|\mu|)^{2k+2}F_R\in L^1$. Let
\begin{equation*}
\rho_m=(1+\lambda^2)^m.
\end{equation*}
For $m$ sufficiently large, the operator with kernel $\rho_m(\lambda)V(\mu,\lambda)\rho_m(\mu)^{-1}$ is Hilbert-Schmidt on $L^2(\mathbb R)$. This follows from \eqref{eq:qual-decay} together with the polynomial bound for $\widetilde V$, and moreover this operator has the same Fredholm determinant as $V^{\mathsf T}$. Hence $I+\rho_mV^{\mathsf T}\rho_m^{-1}$ is invertible on
$L^2(\mathbb R)$, and
\begin{equation*}
\rho_mF_R=\bigl(I+\rho_mV^{\mathsf T}\rho_m^{-1}\bigr)^{-1}\rho_mE_R\in L^2(\mathbb R).
\end{equation*}
The Cauchy–Schwarz inequality gives
\begin{equation*}
\int_\R(1+|\mu|)^{2k+2}|F_R(\mu)|\,\rd\mu\le\|\rho_mF_R\|_{L^2}\,\bigl\|(1+|\mu|)^{2k+2}\rho_m^{-1}\bigr\|_{L^2}<\infty
\end{equation*}
for sufficiently large $m$. Together with the bounds for $\mathcal C_\pm$ from \cref{lem:chit-dyn}, this produces
\begin{equation*}
|H|+|H'|+|E_L|+|E_L'|\le C_x(1+|\mu|)^{2k+2}.
\end{equation*}
and thus
\begin{equation*}
|F_RE_L^{\mathsf T}|+|(F_RE_L^{\mathsf T})'|\le C_x(1+|\mu|)^{4k+4}\bigl(|\vartheta(\mu)|+|\vartheta'(\mu)|\bigr)\le C_x(1+|\mu|)^{4k+4}M(\mu),
\end{equation*}
where $M$ is the local majorant in \eqref{eq:M} and the bound for $\vartheta'$ comes from Cauchy’s estimate. By \eqref{eq:qual-decay}, the right-hand side decays faster than any power.

To eliminate the Cauchy transform contained in $E$, set
\begin{equation*}
\mathcal C(\lambda)=\frac1{2\pi\ri}\int_\R\frac{e^{-2}(\mu)}{\mu-\lambda}\,\rd\mu,\quad
\widetilde\chi=\chi\,(I-\mathcal C\sigma_+).
\end{equation*}

\begin{lemma}\label{lem:chit-dyn}
$\mathcal C$ is bounded on $\overline\Omega_{w/2}\setminus\mathbb R$. For $\det(I+V)\neq 0$, $\widetilde\chi$ gives the unique solution of the RH problem with jump relation $\widetilde\chi_-=\widetilde\chi_+\widetilde G$ on $\mathbb R$ and normalisation $\widetilde\chi\to I$ as $\lambda\to\infty$ with $|\operatorname{Im}\lambda|\ge w/2$. We require $\widetilde\chi(I+\mathcal C\sigma_+)$ to belong to the Cauchy class of \cref{rhp:chi-dyn}. The jump matrix is
\begin{equation}\label{eq:Gt-dyn}
\widetilde G=\begin{pmatrix}\varphi_r&(1-\vartheta)\,e^{-2}\\-4\vartheta\sin^2(\pi\nu)\,e^2&\varphi_\ell\end{pmatrix},\quad\det\widetilde G=1.
\end{equation}
\end{lemma}

\begin{proof}
For boundedness, we deform $\mathbb R$ to a curve $L$ that lies at height $\tfrac w4$ left of $\lambda_0-1$, at height $-\tfrac w4$ right of $\lambda_0+1$, and connects these segments linearly. Since $w\le 1$, \eqref{eq:A1} holds on $L$. For $|\operatorname{Re}\lambda-\lambda_0|\ge 1$, $|e^{-2}|=\mathrm{e}^{-x\operatorname{Im}u+\operatorname{Re}g}$ decays along $L$ like $\mathrm{e}^{-c|\operatorname{Re}\lambda|^\eta}$. The quantity stays bounded in the region between $\mathbb R$ and $L$, bounded by $\mathrm{e}^{\mathfrak n}$ outside the strip $|\operatorname{Re}\lambda-\lambda_0|\le 1$ and by an $x$-dependent constant inside this strip. The jump condition for the function $\widetilde\chi$ follows directly by pointwise evaluation. Using
\begin{equation*}
E+\mathcal C_-e=\varsigma e^{-1}, \quad E+\mathcal C_+e=(\varsigma+1)e^{-1},
\end{equation*}
it suffices to verify
\begin{equation*}
4\sin^2(\pi\nu)(\varsigma+1)=1-\re^{-2\pi\ri\nu},\quad
4\sin^2(\pi\nu)\,\varsigma=\re^{2\pi\ri\nu}-1,\quad
4\sin^2(\pi\nu)\,\varsigma(\varsigma+1)=-1,
\end{equation*}
while $\det\widetilde G=\varphi_\ell\varphi_r+4\vartheta(1-\vartheta)\sin^2(\pi\nu)=1$ merely restates \eqref{eq:phi}.

\end{proof}

Set
\begin{equation*}
e=\re^{d}, \quad d=-\tfrac{\ri x}{2}u-\tfrac g2,
\end{equation*}
and let $\beta$ denote a parameter on which only $u$ and possibly $x$ depend. We use the two derivatives
\begin{equation}\label{eq:dbeta}
d_x=-\tfrac{\ri}{2}u,\quad d_s=\tfrac{\ri x}{2}u',
\end{equation}
where the second corresponds to the translation $u\mapsto u(\cdot-s)$ evaluated at $s=0$. Let $\Gamma$ be the positively oriented boundary of $\Omega_{w/2}$.

\begin{proposition}\label{prop:trace-dyn}
If $\det(I+V)\neq0$, then
\begin{equation}\label{eq:trace-dyn}
\partial_\beta\ln\det(I+V)=-\lim_{\epsilon'\downarrow0}\oint_\Gamma\frac{\rd z}{2\pi\ri}\,d_\beta(z)\,\re^{-\epsilon' z^2}\,\tr\bigl(\widetilde\chi'(z)\,\sigma_3\,\widetilde\chi(z)^{-1}\bigr).
\end{equation}
\end{proposition}

\begin{proof}
Following the kernel calculation of \cite[Proposition~1]{GKM26}, we establish the following identity, with the limit taken in trace norm after weighting,
\begin{equation}\label{eq:kernel-id}
\partial_\beta V(\lambda,\mu)=\lim_{\epsilon'\downarrow0}\oint_\Gamma\frac{\rd z}{2\pi\ri}\,\frac{d_\beta(z)\re^{-\epsilon' z^2}}{(z-\lambda)(z-\mu)}\,E_L(\lambda)^{\mathsf T}\bigl(\sigma_3+2\mathcal C(z)\sigma_+\bigr)E_R(\mu),
\end{equation}
and then evaluate its trace. Set
\begin{equation*}
e_\lambda=e(\lambda), \quad C_\lambda=C_-(\lambda), \quad \varsigma_\lambda=\varsigma(\lambda), \quad c_{\lambda\mu}=\frac{2\vartheta(\mu)\sin(\pi\nu(\lambda))\sin(\pi\nu(\mu))}{\pi\ri}.
\end{equation*}
From \eqref{eq:GKM-kernel} and the relation $E=-eC_-+\varsigma e^{-1}$, we obtain
\begin{gather*}
E_L(\lambda)^{\mathsf T}\sigma_3E_R(\mu)=-c_{\lambda\mu}\bigl(e_\lambda E_\mu+E_\lambda e_\mu\bigr),\quad
E_L(\lambda)^{\mathsf T}\sigma_+E_R(\mu)=-c_{\lambda\mu}\,e_\lambda e_\mu,
\end{gather*}
so the matrix element in \eqref{eq:kernel-id} becomes
\begin{equation}\label{eq:kernel-mel}
c_{\lambda\mu}\Bigl[e_\lambda e_\mu\bigl(C_\lambda+C_\mu-2\mathcal C(z)\bigr)-\varsigma_\lambda e_\lambda^{-1}e_\mu-\varsigma_\mu e_\lambda e_\mu^{-1}\Bigr].
\end{equation}

Let $b$ be holomorphic in the strip with polynomial growth. Define the Cauchy transform $\mathcal C^b$ of $be^{-2}$ by the contour deformation in \cref{lem:chit-dyn}. For its lower boundary value $C_-^b(\lambda)$, take $L$ avoiding $\lambda$, and subtract $b(\lambda)e_\lambda^{-2}$ if $L$ passes below $\lambda$. Locally uniform decay on both tails for $x>0$ gives
\begin{equation*}
\partial_\beta C_-=-2C_-^{d_\beta}.
\end{equation*}
Since $\varsigma$ is independent of $\beta$, differentiation gives
\begin{multline}\label{eq:dbeta-V}
\partial_\beta V(\lambda,\mu)=\frac{c_{\lambda\mu}}{\lambda-\mu}\Bigl\{e_\lambda e_\mu\bigl[(d_\beta(\lambda)+d_\beta(\mu))(C_\mu-C_\lambda)+2\bigl(C^d_\lambda-C^d_\mu\bigr)\bigr]\\
-\bigl(\varsigma_\lambda e_\lambda^{-1}e_\mu+\varsigma_\mu e_\lambda e_\mu^{-1}\bigr)\bigl(d_\beta(\lambda)-d_\beta(\mu)\bigr)\Bigr\},
\end{multline}
where $C^d_\lambda=C^{d_\beta}_-(\lambda)$. Take
\begin{equation*}
b(z)=d_\beta(z)\re^{-\epsilon' z^2}, \quad \epsilon'>0.
\end{equation*}
Then, the jump terms in $b\mathcal C-\mathcal C^b$ cancel, and $\mathcal C^b$ is analytic outside $\Gamma$ and tends to zero at infinity. By Cauchy's formula, the two integrals in \eqref{eq:kernel-id}, with numerators $b$ and $b\mathcal C$, are the first divided differences of $b$ and $bC_--C_-^b$ at $\lambda,\mu$, respectively, with the corresponding derivatives taken on the diagonal. Substituting \eqref{eq:kernel-mel} into the integral in \eqref{eq:kernel-id} thus gives the right-hand side of \eqref{eq:dbeta-V} with $d_\beta$ replaced throughout by $b$.

For $0\le\epsilon'\le1$, $b$ and its first two derivatives have a common polynomial bound in a narrower strip. By the separated-contour formula, $C^b_-$ and its first two real derivatives also have polynomial bounds and converge locally as $\epsilon'\downarrow0$. Before taking divided differences, group $\sin(\pi\nu)\varsigma$ together. The integral formula for the first divided difference, together with its derivative version, then bounds the weighted kernels and their $\lambda$-derivatives by
\begin{equation*}
 C\rho(\lambda)\rho(\mu)^{-1}\vartheta(\mu)(1+|\lambda|+|\mu|)^N
\end{equation*}
for some fixed $N$ (the derivatives of the weight satisfy $|\rho'|\le C\rho$). Choosing the exponent of $\rho$ sufficiently large, \eqref{eq:qual-decay} yields an $L^2$ majorant even after multiplication by $\langle\lambda\rangle$. Dominated convergence and \cref{lem:trace-crit} prove convergence in trace norm. Applying the same local bounds to the parameter derivative and integrating along a parameter interval gives differentiability in trace norm.

Finally, let $f=\rho E_L$, $g=\rho^{-1}E_R$, $K=\rho V\rho^{-1}$, $H=(I+K^{\mathsf T})^{-1}g$, and set
\begin{equation*}
 D(z)=\sigma_3+2\mathcal C(z)\sigma_+,\quad
 K_z(\lambda,\mu)=\frac{f(\lambda)^{\mathsf T}D(z)g(\mu)}{(\lambda-z)(\mu-z)}.
\end{equation*}
At positive cutoff, the weighted integral of these finite-rank operators converges absolutely in trace norm, since $\Gamma$ stays at a positive distance from $\mathbb R$ and $\mathcal C$ is bounded there. Subtracting the Cauchy denominators gives
\begin{equation*}
 (I+K^{\mathsf T})\left[\frac{H(\cdot)}{\cdot-z}\right](\lambda)
 =\frac{\chi(z)g(\lambda)}{\lambda-z}.
\end{equation*}
Solving for the right factor and taking the trace now yields
\begin{equation*}
 \tr((I+K)^{-1}K_z)
 =\int_\mathbb R\frac{f(t)^{\mathsf T}D(z)\chi(z)^{-1}H(t)}{(t-z)^2}\,\rd t
 =-\tr(\chi'(z)D(z)\chi(z)^{-1}).
\end{equation*}
Since $\widetilde\chi=\chi(I-\mathcal C\sigma_+)$ and $\tr(\sigma_+\sigma_3)=0$, the last expression equals $-\tr(\widetilde\chi'\sigma_3\widetilde\chi^{-1})$. The logarithmic derivative formula and the trace-norm limit prove \eqref{eq:trace-dyn}.

\end{proof}

\subsection{The scalar function \texorpdfstring{$\alpha$}{alpha}, factorisation of the jump and lenses}
Let
\begin{equation}\label{eq:alpha}
\alpha(\lambda)=\exp\Bigl(\int_\R\frac{L(\mu\mid\lambda_0)}{\mu-\lambda}\,\rd\mu\Bigr),\quad \lambda\in\mathbb C\setminus\mathbb R ,
\end{equation}
and $D_r$ denote the open disk of radius $r$ centered at $\lambda_0$, and fix $0<\epsilon\le\delta_0/2$. Further constraints on $\epsilon$ are introduced in \eqref{eq:eps-choice}.

\begin{lemma}\label{lem:alpha}
The function $\alpha$ has no zeros, satisfies $\alpha\to 1$ at infinity, and obeys
\begin{equation*}
\frac{\alpha_+}{\alpha_-}=\varphi_\ell^{-1}\quad (\lambda<\lambda_0),\quad
\frac{\alpha_+}{\alpha_-}=\varphi_r\quad (\lambda>\lambda_0).
\end{equation*}
On $D_\epsilon\setminus\mathbb R$, let $\sigma=\sgn\operatorname{Im}\lambda$ and take the principal branch. Then
\begin{equation}\label{eq:alpha-local}
\alpha(\lambda)=\hat\kappa(\lambda)\,(\lambda-\lambda_0)^{\tau(\lambda)}\,\re^{\ri\pi\sigma L_r(\lambda)},
\end{equation}
where $\hat\kappa$ is holomorphic and zero-free on $D_\epsilon$, with $\hat\kappa(\lambda_0)=\kappa(\lambda_0)$ given by \eqref{eq:kappa}. Furthermore, on $|\operatorname{Im}\lambda|=y$,
\begin{equation}\label{eq:alpha-bounds}
|\ln\alpha|\le\frac{\|L\|_{L^1}}{y},
\end{equation}
and in $D_\epsilon$,
\begin{equation}\label{eq:alpha-bounds2}
|\alpha(\lambda)^{\pm2}|\le C_\alpha\,|\lambda-\lambda_0|^{\pm2\operatorname{Re}\tau_0},
\end{equation}
where $\|L\|_{L^1}\le C\|\vartheta\|_{L^1(\mathbb R)}$ and $C_\alpha=C_\alpha(\mathfrak D,\epsilon)$.

\end{lemma}

\begin{proof}
The jump relations follow from the Sokhotski–Plemelj formula. We split the integral at
$\lambda_0\pm2\epsilon$ and use
\begin{equation*}
\int_a^b f(\mu)(\mu-\lambda)^{-1}\rd\mu
=f(\lambda)\ln\frac{b-\lambda}{a-\lambda}
+\int_a^b\frac{f(\mu)-f(\lambda)}{\mu-\lambda}\rd\mu
\end{equation*}
for $f=L_\ell$ on $[\lambda_0-2\epsilon,\lambda_0]$ and $f=L_r$ on $[\lambda_0,\lambda_0+2\epsilon]$. This yields \eqref{eq:alpha-local}. Taking the limit $\lambda\to\lambda_0$ and integrating by parts determines $\hat\kappa(\lambda_0)$. For the bounds, first note that $|L_\ell|+|L_r|\le C|\vartheta|$. We consider two cases. When $|\vartheta(\re^{\pm2\pi\ri\nu}-1)|\le\min\{\tfrac12,\sin\tfrac{\varkappa_0}{2}\}$, $\ln\varphi$ is the principal logarithm by the bound in \ref{A4}, so
\begin{equation*}
|\ln\varphi|\le C|\vartheta|.
\end{equation*}
In the other case $|\vartheta|\ge c(\mathfrak n,\varkappa_0)$, one still has
\begin{equation*}
|L|\le\Lambda\le C|\vartheta|.
\end{equation*}
The contributions to $\ln\hat\kappa$ are controlled by $\|L\|_1/\epsilon$, by Cauchy estimates for $L'$ on $D_{2\epsilon}$, and by $\Lambda|\ln\epsilon|$. Finally,
\begin{equation*}
|(\lambda-\lambda_0)^{\tau}|\le|\lambda-\lambda_0|^{\operatorname{Re}\tau}\re^{\pi|\operatorname{Im}\tau|},
\end{equation*}
and $\operatorname{Re}\tau(\lambda)$ may be replaced by $\operatorname{Re}\tau_0$ at the cost of $\exp\bigl(|\lambda-\lambda_0|\,|\ln|\lambda-\lambda_0||\,\sup|\tau'|\bigr)$.

\end{proof}

Set $\Xi=\widetilde\chi\,\alpha^{\sigma_3}$. Then $\Xi_-=\Xi_+G_\Xi$ on $\mathbb R\setminus\{\lambda_0\}$,
with $G_\Xi=\alpha_+^{-\sigma_3}\widetilde G\alpha_-^{\sigma_3}$. Near $\lambda_0$,
\begin{equation*}
\Xi=(\Xi_{0,\pm}+\mathcal O(\lambda-\lambda_0))(\lambda-\lambda_0)^{\tau(\lambda)\sigma_3},\quad \pm\operatorname{Im}\lambda>0.
\end{equation*}
Define
\begin{gather*}
Q_\ell^+=\frac{1-\vartheta}{\alpha_+^2\varphi_\ell},\quad
Q_\ell^-=-\frac{4\vartheta\sin^2(\pi\nu)\,\alpha_-^2}{\varphi_\ell},\quad
Q_r^+=-\frac{4\vartheta\sin^2(\pi\nu)\,\alpha_+^2}{\varphi_r},\quad
Q_r^-=\frac{1-\vartheta}{\alpha_-^2\varphi_r},\\
T_\ell^+=I+e^{-2}Q_\ell^+\sigma_+,\quad T_\ell^-=I+e^{2}Q_\ell^-\sigma_-,\quad
T_r^+=I+e^{2}Q_r^+\sigma_-,\quad T_r^-=I+e^{-2}Q_r^-\sigma_+.
\end{gather*}
A direct calculation relying only on \eqref{eq:phi} yields
\begin{align}\label{eq:factor-dyn}
G_\Xi=\left\{\begin{aligned}
&T_\ell^+T_\ell^-,&\quad&\,\,\lambda<\lambda_0,\\
&T_r^+T_r^-,&\quad&\,\, \lambda>\lambda_0.
\end{aligned}
\right.
\end{align}
The factors $Q_\ell^\pm$ and $Q_r^\pm$ are continued from the indicated sides into their respective lens sectors in $\Omega_{w/2}$, using the branches in \eqref{eq:alpha-local} near $\lambda_0$. The right sectors are restricted to $\operatorname{Re}\lambda\ge\lambda_0-\delta_0$. In these respective domains, we have
\begin{equation*}
|\varphi_\ell^{-1}|\le\varkappa_\varphi^{-1}, \quad |\varphi_r^{-1}|\le\varkappa_\varphi^{-1}.
\end{equation*}
Set
\begin{equation*}
u_0=u(\lambda_0), \quad u_0''=u''(\lambda_0), \quad C_3=\tfrac16\sup_{D_{\delta_0}}|u'''|, \quad \epsilon_0=\min\{\delta_0,|u_0''|/(4C_3)\}.
\end{equation*}

\begin{lemma}\label{lem:omega}
On $D_{\epsilon_0}$, we have
\begin{equation*}
u-u_0=-\omega^2, \quad \omega(\lambda)=\hat\omega(\lambda)(\lambda-\lambda_0),\quad
\hat\omega=\sqrt{|u_0''|/2}\,\bigl(1+h\bigr)^{1/2},\quad |h(\lambda)|\le\frac{2C_3|\lambda-\lambda_0|}{|u_0''|}\le\frac12.
\end{equation*}
When $\epsilon\le\epsilon_0/16$, the map $\omega$ is univalent in $D_{2\epsilon}$, real and increasing on $\mathbb R$. It sends the upper and lower half-discs into the upper and lower half-planes, and satisfies
\begin{equation*}
|\arg\hat\omega|\le\frac{\pi}{6},\quad \frac{|u_0''|}{4}\le|\hat\omega|^2\le\frac{3|u_0''|}{4},\quad
|\omega(\lambda)|\ge c_\omega|\lambda-\lambda_0|,\quad c_\omega^2=\frac{|u_0''|}{4}.
\end{equation*}

\end{lemma}

\begin{proof}
This lemma can be obtained from Taylor’s formula, the Cauchy estimates, and the Noshiro–Warschawski theorem \cite{Duren83}.
\end{proof}

\begin{figure}[htbp]
\centering
\includegraphics[width=0.85\textwidth]{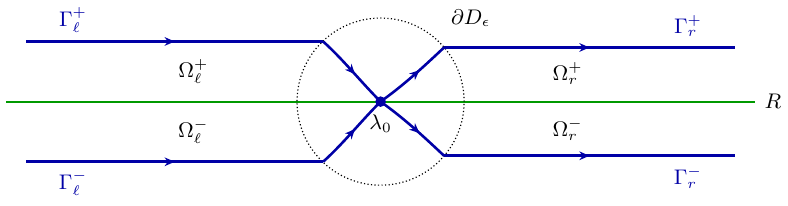}
\caption{The lens contours of \cref{rhp:Upsilon-dyn}. The real axis carries no jump.}\label{fig:lens-dyn}
\end{figure}

Inside $D_\epsilon$, the lenses are the preimages under $\omega$ of the four rays $\re^{\pm\ri\pi/4}\mathbb R_+$ and $\re^{\pm 3\pi\ri/4}\mathbb R_+$. They intersect $\partial D_\epsilon$ at points $p_\vartheta$ with $\vartheta\in\{\pm\tfrac\pi4,\pm\tfrac{3\pi}{4}\}$, satisfying $|\arg(p_\vartheta-\lambda_0)-\vartheta|\le\tfrac\pi6$. Hence
\begin{equation*}
\tfrac\epsilon4\le|\operatorname{Im} p_\vartheta|\le\epsilon,\quad|\operatorname{Re} p_\vartheta-\lambda_0|\ge\tfrac\epsilon4.
\end{equation*}
Outside $D_\epsilon$, the lenses extend horizontally from each $p_\vartheta$ to $\pm\infty$. We denote by $\Gamma_\ell^\pm$, $\Gamma_r^\pm$ the four contours constructed in this way, oriented from left to right, and by $\Omega_\ell^\pm$, $\Omega_r^\pm$ the regions bounded between them and $\mathbb R$ (see \cref{fig:lens-dyn}). We impose
\begin{equation}\label{eq:eps-choice}
\epsilon\le\min\Bigl\{\frac{\delta_0}{2},\ \frac{\delta_K}{2},\ \frac{\epsilon_0}{16},\ \frac{\delta_0}{160\Lambda},\ \frac{\tfrac12-|\operatorname{Re}\tau_0|}{2\sup_{D_{\delta_0/2}}|\tau'|}\Bigr\},\quad\delta_K=\min\bigl\{1,\tfrac w2,\delta_0\bigr\}.
\end{equation}
Here and in the definition of $\epsilon_0$, a positive numerator divided by zero is interpreted as $+\infty$. In particular,
\begin{equation}\label{eq:rho-tau}
\sup_{D_{2\epsilon}}|\tau-\tau_0|\le\tfrac1{20}, \quad \rho_\tau=\sup_{D_\epsilon}|\operatorname{Re}\tau|\le\tfrac12\bigl(\tfrac12+|\operatorname{Re}\tau_0|\bigr)<\tfrac12.
\end{equation}

Set
\begin{align*}
\Upsilon=\left\{\begin{aligned}
&\Xi\,T_\ell^+,\quad\quad&\,\,\, \lambda\in\Omega_\ell^+,\\
&\Xi\,(T_\ell^-)^{-1},\quad&\,\,\ \lambda\in\Omega_\ell^-,\\
&\Xi\,T_r^+,\quad& \lambda\in \Omega_r^+,\\
&\Xi\,(T_r^-)^{-1},\quad& \lambda\in \Omega_r^-,\\
&\Xi,\quad& \text{elsewhere}.
\end{aligned}
\right.
\end{align*}

\begin{rhp}\label{rhp:Upsilon-dyn}
Find $\Upsilon(\lambda)\in\C^{2\times2}$ such that
\begin{conds}
\cond{1}{Analyticity:} $\Upsilon$ is analytic in $\C\setminus\Gamma_\Upsilon$, $\Gamma_\Upsilon=\Gamma_\ell^+\cup\Gamma_\ell^-\cup\Gamma_r^+\cup\Gamma_r^-$.
\cond{2}{Jump condition:} $\Upsilon_-=\Upsilon_+T_\ell^\pm$ on $\Gamma_\ell^\pm$ and $\Upsilon_-=\Upsilon_+T_r^\pm$ on $\Gamma_r^\pm$.
\cond{3}{Normalization:} $\Upsilon(\lambda)=I+\mathcal O(\lambda^{-1})$ as $\lambda\to\infty$, $|\operatorname{Im}\lambda|\ge w/2$.
\cond{4}{Local behaviour:} $\Upsilon(\lambda)=\mathcal O\bigl(|\lambda-\lambda_0|^{-|\operatorname{Re}\tau_0|}\bigr)$ as $\lambda\to\lambda_0$.
\end{conds}
\end{rhp}

\begin{lemma}\label{lem:lens-est}
Let $c_1=\min\{c_u/16,\ 2^{-\eta}|u_0''|/64\}$. On $\Gamma_\Upsilon$,
\begin{equation*}
|T-I|\le C_\Upsilon\min\{1,|\lambda-\lambda_0|\}^{-2|\operatorname{Re}\tau_0|}
\exp\Bigl(-c_1x\min\{|\lambda-\lambda_0|,\epsilon\}^2\bigl(1+|\operatorname{Re}\lambda-\lambda_0|\bigr)^{\eta}\Bigr),
\end{equation*}
with $C_\Upsilon=C_\Upsilon(\mathfrak D,\epsilon)$.
\end{lemma}

\begin{proof}
The decay is explicit on the arcs inside $D_\epsilon$
\begin{equation*}
|e^{\mp2}|=\re^{\pm\operatorname{Re}g}\re^{-x|\omega|^2}\le\re^{\mathfrak n}\re^{-c_\omega^2x|\lambda-\lambda_0|^2}.
\end{equation*}
On the horizontal segments, we have
\begin{equation*}
y=|\operatorname{Im}\lambda|\in[\tfrac\epsilon4,\epsilon], \quad |\operatorname{Re}\lambda-\lambda_0|\ge\tfrac\epsilon4.
\end{equation*}
When $|\operatorname{Re}\lambda-\lambda_0|\ge y$, condition \eqref{eq:A1} applies. When $\tfrac\epsilon4\le|\operatorname{Re}\lambda-\lambda_0|<y\le\epsilon$, the segment from $\operatorname{Re}\lambda$ to $\operatorname{Re}\lambda\pm\ri y$ lies in $D_{2\epsilon}$. Since $u''(\operatorname{Re}\lambda)$ is real, Taylor's formula yields
\begin{equation*}
\begin{aligned}
&\pm\sgn(\lambda_0-\operatorname{Re}\lambda)\operatorname{Im}u(\operatorname{Re}\lambda\pm\ri y)\ge y\,|u'(\operatorname{Re}\lambda)|-C_3y^3,\\
&|u'(\operatorname{Re}\lambda)|\ge|u_0''||\operatorname{Re}\lambda-\lambda_0|-3C_3|\operatorname{Re}\lambda-\lambda_0|^2\ge\tfrac12|u_0''||\operatorname{Re}\lambda-\lambda_0|.
\end{aligned}
\end{equation*}
Because $\epsilon\le\epsilon_0/16$, we have
\begin{equation*}
C_3y^3\le C_3\epsilon^2y\le\tfrac1{16}|u_0''||\operatorname{Re}\lambda-\lambda_0|\,y.
\end{equation*}
The exponent is therefore at least
\begin{equation*}
\tfrac14|u_0''||\operatorname{Re}\lambda-\lambda_0|\,xy\ge\tfrac1{64}|u_0''|\,x\epsilon^2.
\end{equation*}
As $|\operatorname{Re}\lambda-\lambda_0|\le\epsilon\le1$ in this region,
\begin{equation*}
(1+|\operatorname{Re}\lambda-\lambda_0|)^\eta\le2^\eta.
\end{equation*}
This accounts for the factor $2^{-\eta}$ in $c_1$. The same estimate holds on the curved arcs. The factors in $Q$ are governed by $\mathfrak n$, $\mathfrak N_0$, $\varkappa_\varphi$ and \cref{lem:alpha}.

\end{proof}

Collapsing $\Gamma$ onto $\mathbb R$ in \eqref{eq:trace-dyn} turns the factor $\alpha^{\sigma_3}$ into an explicit term. As
\begin{equation*}
\tr(\widetilde\chi'\sigma_3\widetilde\chi^{-1})=\tr(\Xi'\sigma_3\Xi^{-1})-2\alpha'/\alpha,
\end{equation*}
integration by parts gives
\begin{equation}\label{eq:trace-Xi}
\partial_\beta\ln\det(I+V)=2\int_\mathbb R L(\lambda|\lambda_0)\,d_\beta'(\lambda)\,\rd\lambda-\lim_{\epsilon'\downarrow0}\oint_\Gamma\frac{\rd z}{2\pi\ri}\,d_\beta(z)\re^{-\epsilon' z^2}\tr\bigl(\Xi'\sigma_3\Xi^{-1}\bigr).
\end{equation}
For the two parameters appearing in \eqref{eq:dbeta},
\begin{equation}\label{eq:abeta}
a_x=-\ri\int_\mathbb R L\,u'\,\rd\lambda=\partial_x a,\quad a_s=\ri x\int_\mathbb R L\,u''\,\rd\lambda=\partial_s a+\tau_0\,g'(\lambda_0),
\end{equation}
where $a$ denotes the exponent from \eqref{eq:GKM-thm},
\begin{equation*}
a(x,s)=-\int_\mathbb R L(\lambda|\lambda_0+s)\bigl(\ri x u'(\lambda-s)+g'(\lambda)\bigr)\rd\lambda.
\end{equation*}
The extra term in $a_s$ comes from the motion of the point $\lambda_0+s$. $L$ has a jump of size $\tau_0$ there, and we also use $u'(\lambda_0)=0$.

\subsection{The parabolic cylinder parametrix at the saddle point}\label{subsec:parametrix-dyn}
On $D_\epsilon$, set $\zeta=\sqrt{x}\,\omega(\lambda)$. Define
\begin{equation}\label{eq:mn}
\begin{aligned}
m(\lambda)&=\re^{\ri x u_0}\,x^{\tau(\lambda)}\bigl(1-\vartheta(\lambda)\bigr)\re^{g(\lambda)}\hat\kappa(\lambda)^{-2}\hat\omega(\lambda)^{2\tau(\lambda)},\\
n(\lambda)&=-\re^{-\ri x u_0}\,x^{-\tau(\lambda)}\,4\vartheta(\lambda)\sin^2\bigl(\pi\nu(\lambda)\bigr)\,\re^{-g(\lambda)}\hat\kappa(\lambda)^{2}\hat\omega(\lambda)^{-2\tau(\lambda)}.
\end{aligned}
\end{equation}

\begin{lemma}\label{lem:local-jumps}
On $\Gamma_\Upsilon\cap D_\epsilon$, let $\zeta=\zeta(\lambda)$ and $\tau=\tau(\lambda)$. Then
\begin{equation}\label{eq:Gamma pm}
\begin{aligned}
&T_\ell^+=I+m\,\re^{2\pi\ri\tau}\re^{-\ri\zeta^2}\zeta^{-2\tau}\sigma_+,\quad
T_\ell^-=I+n\,\re^{2\pi\ri\tau}\re^{\ri\zeta^2}\zeta^{2\tau}\sigma_-,\\
&T_r^+=I+n\,\re^{\ri\zeta^2}\zeta^{2\tau}\sigma_-,\quad
T_r^-=I+m\,\re^{-\ri\zeta^2}\zeta^{-2\tau}\sigma_+,
\end{aligned}
\end{equation}
and $mn=\re^{-2\pi\ri\tau}-1$.
\end{lemma}

\begin{proof}
It is easy to see that
\begin{equation*}
e^{\mp2}=\re^{\pm\ri x u_0}\re^{\pm g}\re^{\mp\ri\zeta^2},\quad
(\lambda-\lambda_0)^{\pm2\tau}=x^{\mp\tau}\hat\omega^{\mp2\tau}\zeta^{\pm2\tau}.
\end{equation*}
Since $\omega$ maps $(-\infty,\lambda_0]\cap D_\epsilon$ into $(-\infty,0]$ and preserves the half-planes, the second identity above holds for the principal branches. Thus
\begin{equation*}
\arg\zeta-\arg(\lambda-\lambda_0)=\arg\hat\omega\in[-\tfrac\pi6,\tfrac\pi6],
\end{equation*}
and the argument never crosses the branch cut. Together with \eqref{eq:alpha-local}, $\varphi_\ell=\re^{-2\pi\ri L_\ell}$ and
$\varphi_r=\re^{2\pi\ri L_r}$, these yield \eqref{eq:Gamma pm}. Finally,
\begin{equation*}
mn=-4\vartheta(1-\vartheta)\sin^2(\pi\nu)=\varphi_\ell\varphi_r-1=\re^{-2\pi\ri\tau}-1.
\end{equation*}

\end{proof}
Let $P(\zeta;\tau,m)$ denote the parabolic-cylinder solution of the model RH problem. It is constructed in \cref{app:model} under the assumptions $|\operatorname{Re}\tau|<\tfrac12$ and $m\neq 0$. This solution satisfies
\begin{equation*}
P(\zeta;\tau,cm)=c^{\sigma_3/2}P(\zeta;\tau,m)c^{-\sigma_3/2}.
\end{equation*}
As $\zeta\to\infty$, locally uniformly in $(\tau,m)$ and uniformly on closed sectors
\begin{equation}\label{eq:P-exp}
P=I+\frac{P_1}{\zeta}+\frac{P_2}{\zeta^2}+\mathcal O(\zeta^{-3}),\quad
P_1=\begin{pmatrix}0&p_{12}\\p_{21}&0\end{pmatrix},\quad
P_2=\frac{\ri\tau}{4}\begin{pmatrix}\tau+1&0\\0&1-\tau\end{pmatrix},
\end{equation}
\begin{equation*}
p_{12}=\sqrt{\pi}\,2^{\tau}\re^{3\pi\ri/4}\re^{-\pi\ri\tau/2}\,\frac{\tau}{n\,\Gamma(1+\tau)},\quad
p_{21}=\frac{\ri\tau}{2p_{12}},
\end{equation*}
where the ratio $\tau/n$ is equal to $m\tau/(\re^{-2\pi\ri\tau}-1)$ by the identity $mn=\re^{-2\pi\ri\tau}-1$. In this representation, $p_{12}$ remains regular even at points where $n=0$, for example where $\vartheta(\lambda_0)=0$. Define
\begin{equation*}
P^{(0)}(\lambda)=P\bigl(\zeta(\lambda);\tau(\lambda),m(\lambda)\bigr),\quad\lambda\in D_\epsilon\setminus\Gamma_\Upsilon.
\end{equation*}

\begin{lemma}\label{lem:P0}
$P^{(0)}$ possesses the jump conditions of \cref{rhp:Upsilon-dyn} inside $D_\epsilon$, and $\Upsilon(P^{(0)})^{-1}$ is holomorphic in $D_\epsilon$. Moreover, uniformly on $\partial D_\epsilon$,
\begin{equation*}
P^{(0)}=c^{\sigma_3/2}\Bigl(I+\frac{P_1(\tau,m_0)}{\zeta}+\frac{P_2(\tau)}{\zeta^2}+\mathcal O(x^{-3/2})\Bigr)c^{-\sigma_3/2},\quad
c=\re^{\ri x u_0}x^{\tau},\quad m_0=\frac{m}{c},
\end{equation*}
where $(\tau,m_0)$ takes values in a compact set $K_P$ satisfying
\begin{equation*}
|\operatorname{Re}\tau|\le\rho_\tau, \quad |\tau|\le 2\Lambda,
\end{equation*}
and 
\begin{equation*}
C_m^{-1}\le|m_0|\le C_m, \quad C_m=C_m(\mathfrak D,\epsilon).
\end{equation*}

\end{lemma}

\begin{proof}
Since $\zeta$ maps the arcs onto the rays, the jump relations follow from \cref{lem:local-jumps}. The estimates for $m_0=(1-\vartheta)\re^{g}\hat\kappa^{-2}\hat\omega^{2\tau}$ are obtained from $\varkappa_1$, $\mathfrak n$, $C_\alpha$ and \cref{lem:omega}. At $\lambda_0$,
\begin{equation*}
\Upsilon(P^{(0)})^{-1}=\mathcal O(|\lambda-\lambda_0|^{-2\rho_\tau}).
\end{equation*}
As $2\rho_\tau<1$, this singularity is removable. On $\partial D_\epsilon$,
\begin{equation*}
|\zeta|\ge c_\omega\epsilon\sqrt{x}.
\end{equation*}
\end{proof}

The two-sided bound $|\operatorname{Re}\tau|<\tfrac12$ in this paper serves two purposes. It guarantees that $P$ can be constructed as in \cref{app:model}, and it ensures that the singularity at $\lambda_0$ is removable.
\subsection{The small-norm problem}
\begin{figure}[htbp]
\centering
\includegraphics[width=0.85\textwidth]{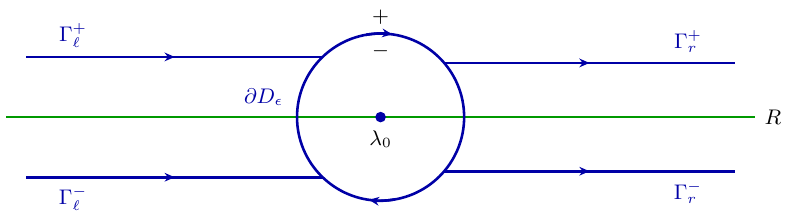}
\caption{The jump contour $\Gamma_\Pi$ of the small-norm problem. The circle
$\partial D_\epsilon$ is oriented clockwise.}\label{fig:Pi}
\end{figure}

Define $\Pi=\Upsilon$ outside $\overline{D_\epsilon}$ and $\Pi=\Upsilon(P^{(0)})^{-1}$ inside $D_\epsilon$, and
\begin{equation*}
\widehat\Pi=\hat{c}^{-\sigma_3/2}\,\Pi\,\hat{c}^{\sigma_3/2},\quad r(\mu)=x^{\tau(\mu)-\tau_0}, \quad \hat{c}=\re^{\ri x u_0}x^{\tau_0}.
\end{equation*}
The jump contour of $\widehat\Pi$ is $\Gamma_\Pi=(\Gamma_\Upsilon\setminus\overline{D_\epsilon})\cup\partial D_\epsilon$, where $\partial D_\epsilon$ carries the clockwise orientation (see \cref{fig:Pi}). On $\partial D_\epsilon$, the jump matrix is
\begin{equation*}
\widehat G(\mu)=r(\mu)^{\sigma_3/2}\,P\bigl(\zeta(\mu);\tau(\mu),m_0(\mu)\bigr)^{-1}\,r(\mu)^{-\sigma_3/2}.
\end{equation*}

\begin{lemma}\label{lem:Ghat}
Recall that $\theta_\tau=\sup_{D_{2\epsilon}}|\tau-\tau_0|\le\tfrac1{20}$. Then
\begin{equation*}
\|\widehat G-I\|_{L^\infty(\partial D_\epsilon)}\le Cx^{\theta_\tau-1/2},\quad
\|\widehat G-I\|_{L^1\cap L^\infty(\Gamma_\Upsilon\setminus\overline{D_\epsilon})}\le C\re^{-c_2x},\quad c_2=\frac{c_1\epsilon^2}{32}.
\end{equation*}
The Cauchy operators on $L^2(\Gamma_\Pi)$ are bounded uniformly in $x$ and $u$, with the bound depending only on $\epsilon$.
\end{lemma}

\begin{proof}
On the circle, we have
\begin{equation*}
P^{-1}=I+\mathcal O(x^{-1/2}),
\end{equation*}
uniformly on $K_P$, and $|r^{\pm1}|\le x^{\theta_\tau}$. Along the lenses, the conjugation contributes at most $|\hat{c}^{\pm1}|\le x^{1/2}$, and this factor is dominated by the exponential decay from \cref{lem:lens-est}. After scaling by $\epsilon$, the contours belong to a compact family of configurations. The Cauchy operators on such curves are bounded uniformly across this family.

\end{proof}

\begin{proposition}\label{prop:Pi}
There exists $x_0=x_0(\mathfrak D)$ such that for all $x\ge x_0$, the RH problem for $\widehat\Pi$ has a unique solution. Moreover, $\det(I+V)\neq 0$, and
\begin{equation*}
|\widehat\Pi-I|+|\widehat\Pi'|\le Cx^{\theta_\tau-1/2}
\end{equation*}
holds at all points whose distance to $\partial D_\epsilon$ is at least $\epsilon/2$, with the corresponding one-sided analytic continuations on the lens contours. With
\begin{equation*}
\mathcal P_1(\mu)=\frac{r(\mu)^{\sigma_3/2}P_1(\tau(\mu),m_0(\mu))\,r(\mu)^{-\sigma_3/2}}{\hat\omega(\mu)},\quad
\mathcal P_2(\mu)=\frac{P_2(\tau(\mu))}{\hat\omega(\mu)^2},
\end{equation*}
we have, uniformly on $\gamma_0=\partial D_{2\epsilon}$,
\begin{equation}\label{eq:Pi-exp}
\widehat\Pi=I+\sum_{n=1}^4\widehat\Pi_n+\mathcal O(x^{-9/4}),\quad
\widehat\Pi_1=\frac{\mathcal P_1(\lambda_0)}{\sqrt x\,(\lambda-\lambda_0)},
\end{equation}
\begin{equation}\label{eq:Pi2}
\widehat\Pi_2=\frac1x\Bigl[\frac{\mathcal P_2(\lambda_0)}{(\lambda-\lambda_0)^2}+\frac{\mathcal P_2'(\lambda_0)-\mathcal P_1'(\lambda_0)\mathcal P_1(\lambda_0)}{\lambda-\lambda_0}\Bigr],
\end{equation}
and the same expansion holds for $\widehat\Pi'$. Each $\widehat\Pi_n$ is rational with a single pole at $\lambda_0$. Its Laurent coefficients satisfy
\begin{equation}\label{eq:cnk}
\widehat\Pi_n=\sum_{k=1}^n\frac{c_{n,k}}{(\lambda-\lambda_0)^k},\quad|c_{n,k}|\le C\,x^{-n/2}\ln^{n-k}x.
\end{equation}
All constants depend only on $\mathfrak D$.

\end{proposition}

\begin{proof}
The Neumann series in \cref{lem:Ghat} yields a solution of the error problem. Reversing these transformations gives a solution in the class required by \cref{rhp:chi-dyn}. Near $\lambda_0$, by the local model and the explicit triangular factors, the reconstruction satisfies $O(|\lambda-\lambda_0|^{-2|\operatorname{Re}\tau_0|})$. The jump matrix $G$ extends analytically across a real neighbourhood of $\lambda_0$ by the separated-contour representation of $C_-$. Multiplying the lower branch of $\chi$ by $G^{-1}$ glues it to the upper branch. By \eqref{eq:rho-tau} the resulting isolated singularity has growth exponent less than one and is removable. On the tails, after shifting these tails a fixed distance into the decay sector, the same bounds still hold. Thus $\chi$ is bounded, has the prescribed normalisation, and its jump difference belongs to $L^1\cap L^2$. Subtracting the Cauchy integral of this difference from $\chi-I$ leaves an entire function. The uniform horizontal $L^2$ bounds for the Cauchy integral and the mean-value inequality on unit discs show that this function is bounded. It tends to zero at infinity along the imaginary axis and hence vanishes identically. Hence $\chi$ is the unique solution, and \cref{lem:IIKS} gives
\begin{equation*}
\det(I+V)\neq0.
\end{equation*}

By \eqref{eq:eps-choice}, shifting the lens line by $\epsilon/8$ leaves it inside $\{|\operatorname{Im}\lambda|\le\delta_K\}$. By \cref{prop:model}, \eqref{eq:P-full} holds for $P^{-1}$ with $N=4$. Thus
\begin{equation*}
P^{-1}=I+\sum_{k=1}^4\frac{\mathcal Q_k}{\zeta^k}+\mathcal O(\zeta^{-5}),\quad \mathcal Q_1=-P_1,\quad \mathcal Q_2=P_1^2-P_2,
\end{equation*}
uniformly for $(\tau,m_0)\in K_P$ in closed sectors. In particular, $\mathcal Q_k$ is off-diagonal for odd $k$ and diagonal for even $k$. On $\partial D_\epsilon$, substituting $\zeta=\sqrt x\,\hat\omega(\mu)(\mu-\lambda_0)$ gives
\begin{equation*}
\widehat G-I=\sum_{k=1}^4\widehat B_k+\mathcal E,\quad
\widehat B_k(\mu)=\frac{b_k(\mu)}{x^{k/2}(\mu-\lambda_0)^k},\quad
b_k=\frac{r^{\sigma_3/2}\mathcal Q_k\,r^{-\sigma_3/2}}{\hat\omega^k},
\end{equation*}
where
\begin{equation*}
|\widehat B_k|\le Cx^{k(\theta_\tau-1/2)}, \quad |\mathcal E|\le Cx^{5(\theta_\tau-1/2)}\le Cx^{-9/4}.
\end{equation*}
The $b_k$ are holomorphic in $D_{2\epsilon}$. Since $r(\lambda_0)=1$ and $\partial_\mu^jr^{\pm1}(\lambda_0)=\mathcal O(\ln^jx)$, we obtain
\begin{equation*}
b_k^{(j)}(\lambda_0)=\mathcal O(\ln^jx).
\end{equation*}
Set $\widehat\Pi_0=I$ and
\begin{equation}\label{eq:Pin}
\widehat\Pi_n(\lambda)=\sum_{k=1}^n\operatorname*{Res}_{\mu=\lambda_0}\frac{\widehat\Pi_{n-k}(\mu)\widehat B_k(\mu)}{\mu-\lambda}.
\end{equation}
The jump relation $\widehat\Pi_-=\widehat\Pi_+\widehat G$ is equivalent to
\begin{equation*}
\widehat\Pi(\lambda)=I-\int_{\Gamma_\Pi}\widehat\Pi_+(\mu)\bigl(\widehat G(\mu)-I\bigr)\frac{\rd\mu}{2\pi\ri(\mu-\lambda)},
\end{equation*}
where $\widehat\Pi_+$ denotes the boundary value taken from outside $D_\epsilon$, consistent with the clockwise orientation of $\partial D_\epsilon$. We expand the Neumann series, discarding the lens contributions ($\mathcal O(\re^{-c_2x})$ by \cref{lem:Ghat}). The $n$-order term obtained through induction is
\begin{equation*}
-\sum_{k=1}^n\int_{\partial D_\epsilon}\widehat\Pi_{n-k}(\mu)\widehat B_k(\mu)\frac{\rd\mu}{2\pi\ri(\mu-\lambda)},
\end{equation*}
and this recovers \eqref{eq:Pin}. For points on $\gamma_0$ near a horizontal lens, displace the nearby segment locally by $\epsilon/8$ away from the point, keeping the endpoints fixed. The estimates of \cref{lem:lens-est} still give exponentially small jumps there. Cauchy's estimate on discs of radius $\epsilon/32$ gives \eqref{eq:Pi-exp} and its derivative on either side of a crossing. The same argument applies away from $\partial D_\epsilon$. The same representation yields
\begin{equation}\label{eq:Pi-inf}
\lim_{\lambda\to\infty}\lambda\Bigl(\widehat\Pi(\lambda)-I-\sum_{n=1}^4\widehat\Pi_n(\lambda)\Bigr)=\mathcal O(x^{-9/4}).
\end{equation}

Next, we substitute $\widehat\Pi_{n-k}=\sum_j c_{n-k,j}(\mu-\lambda_0)^{-j}$ into \eqref{eq:Pin} to establish \eqref{eq:cnk}. For any function $f$ holomorphic near $\lambda_0$, we have
\begin{equation*}
\operatorname*{Res}_{\mu=\lambda_0}\frac{f(\mu)}{(\mu-\lambda_0)^N(\mu-\lambda)}=-\sum_{i=0}^{N-1}\frac{f^{(i)}(\lambda_0)}{i!\,(\lambda-\lambda_0)^{N-i}}.
\end{equation*}
Taking $f=b_k$, $N=j+k$, the coefficient of $(\lambda-\lambda_0)^{-K}$ receives a contribution
\begin{equation*}
-\frac{x^{-k/2}c_{n-k,j}}{(j+k-K)!}\,b_k^{(j+k-K)}(\lambda_0)=\mathcal O\bigl(x^{-n/2}\ln^{n-k-j}x\,\ln^{j+k-K}x\bigr)=\mathcal O\bigl(x^{-n/2}\ln^{n-K}x\bigr).
\end{equation*}
The parity claim follows analogously.

According to $\widehat B_1=-x^{-1/2}\mathcal P_1(\mu)/(\mu-\lambda_0)$, $\widehat\Pi_1$ is obtained. Next,
\begin{equation*}
\widehat B_2=\frac{\mathcal P_1(\mu)^2-\mathcal P_2(\mu)}{x(\mu-\lambda_0)^2},\quad
\widehat\Pi_1(\mu)\widehat B_1(\mu)=-\frac{\mathcal P_1(\lambda_0)\mathcal P_1(\mu)}{x(\mu-\lambda_0)^2},
\end{equation*}
and the residue formula with $N=2$ recovers \eqref{eq:Pi2}.

\end{proof}

Let $\hat P_1=r^{\sigma_3/2}P_1r^{-\sigma_3/2}$, so that $\mathcal P_1=\hat P_1/\hat\omega$. Since $\hat P_1^2=p_{12}p_{21}I$, the term obtained by differentiating the explicit factor $\hat\omega^{-1}$ has zero trace against $\sigma_3$. Therefore,
\begin{equation*}
\tr(\mathcal P_1'\mathcal P_1\sigma_3)
=\hat\omega^{-2}\tr(\hat P_1'\hat P_1\sigma_3).
\end{equation*}
We also use
\begin{equation*}
\mathcal P_2'=\frac{P_2'}{\hat\omega^2}-\frac{2\hat\omega'}{\hat\omega^3}P_2,\quad
\frac{\hat\omega'}{\hat\omega}(\lambda_0)=-\frac{u'''(\lambda_0)}{6|u_0''|}.
\end{equation*}

\subsection{Logarithmic derivatives as residues and the integration constant}
\begin{proposition}\label{prop:residue}
Suppose $d_\beta$ is holomorphic on $\Omw$ with
 \begin{equation*}
|d_\beta(\lambda)|\le M_\beta(1+|\lambda-\lambda_0|)^{k+1}.
\end{equation*}
Then
\begin{equation}\label{eq:residue}
\begin{aligned}
\partial_\beta\ln\det(I+V)=&a_\beta+\frac1x\bigl(p\,d_\beta''(\lambda_0)+q\,d_\beta'(\lambda_0)\bigr)\\
&+\mathcal O\Bigl(x^{-2}\bigl(\ln^3x\,|d_\beta'(\lambda_0)|+\ln^2x\sup_{\gamma_0}|d_\beta|\bigr)+M_\beta\re^{-c_2x}\Bigr),
\end{aligned}
\end{equation}
where $c_2=c_1\epsilon^2/32$ as in \cref{lem:Ghat}, $x\ge x_0$ and
\begin{equation*}
p=\tr\bigl(\mathcal P_2(\lambda_0)\sigma_3\bigr)=\frac{\ri\tau_0^2}{|u_0''|},\quad
q=\tr\Bigl(\bigl(\mathcal P_2'-\mathcal P_1'\mathcal P_1\bigr)(\lambda_0)\,\sigma_3\Bigr).
\end{equation*}

\end{proposition}

\begin{proof}
In \eqref{eq:trace-Xi}, we deform $\Gamma$ to $\gamma_0$, keeping the lens contours outside $D_{2\epsilon}$. For the jump matrix $T = I + b\sigma_\pm$, the trace jump on the lenses reads $\mp 2b\operatorname{tr}(\sigma_\pm\Pi_+^{-1}\Pi_+')$. Outside $D_{2\epsilon}$, \cref{lem:lens-est} gives
\begin{equation*}
|b|\le C\mathrm{e}^{-c_1x\epsilon^2(1+|\operatorname{Re}\lambda-\lambda_0|)^\eta},
\end{equation*}
and the growth bound for $d_\beta$ turns the lens contribution into $\mathcal O(M_\beta\mathrm{e}^{-c_2x})$. On $\gamma_0$, we expand $\operatorname{tr}(\widehat\Pi'\sigma_3\widehat\Pi^{-1})$ via \eqref{eq:Pi-exp}. Odd-order terms are traces of off-diagonal matrices and therefore vanish. Moreover, we find that
\begin{equation*}
\tr(\widehat\Pi_1'\sigma_3\widehat\Pi_1)=0.
\end{equation*}
The remaining fourth-order terms define a rational function $X$ satisfying
\begin{equation*}
[X]_{-K}=\mathcal O\bigl(x^{-2}\ln^{5-K}x\bigr),\quad[X]_{-1}=0,
\end{equation*}
so that
\begin{equation*}
\operatorname*{Res}_{\lambda_0}(d_\beta X)=\sum_{K=2}^5d_\beta^{(K-1)}(\lambda_0)[X]_{-K}/(K-1)!.
\end{equation*}
Finally,
\begin{equation*}
-\operatorname*{Res}_{\lambda=\lambda_0}\bigl[d_\beta\,\tr(\widehat\Pi_2'\sigma_3)\bigr]=\frac1x\bigl(p\,d_\beta''(\lambda_0)+q\,d_\beta'(\lambda_0)\bigr)
\end{equation*}
by virtue of \eqref{eq:Pi2}.

\end{proof}

For $\beta = x$, $d_x'(\lambda_0)=0$ and $d_x''(\lambda_0)=-\tfrac{\ri}{2}u_0''$. The correction term is then $-\tau_0^2/(2x)$, with error $\mathcal O(x^{-2}\ln^2 x)$.

\begin{proposition}\label{prop:D}
Let
\begin{equation*}
D(x)=\ln\det(I+V)-a(x)+\frac{\tau_0^2}{2}\ln x.
\end{equation*}
The limit $C(\lambda_0)=\lim_{x\to\infty}D(x)$ exists modulo $2\pi\ri$, and
\begin{equation}\label{eq:D-C}
|D(x)-C(\lambda_0)|\le K\,\frac{\ln^2 x}{x},\quad x\ge x_0,
\end{equation}
where $K$ and $x_0$ depend only on $\mathfrak D$.
\end{proposition}

\begin{proof}
The proposition is proved by \cref{prop:residue} and \eqref{eq:abeta}.
\end{proof}

The translation parameter gives the derivative of $C$. Here
\begin{equation*}
d_s'(\lambda_0)=\tfrac{\ri x}{2}u_0'', \quad d_s''(\lambda_0)=\tfrac{\ri x}{2}u_0''',
\end{equation*}
so the factor $x$ cancels the $1/x$ from \eqref{eq:residue}, leaving error $\mathcal O(x^{-1}\ln^3 x)$. To evaluate $q$, we
set $A=r\,p_{12}$, $B=p_{21}/r$ for the entries of $\hat P_1$. Then $AB=\tfrac{\ri\tau}{2}$ and
\begin{equation*}
\tr\bigl(\hat P_1'\hat P_1\sigma_3\bigr)=A'B-AB'=\ri\tau\,\frac{r'}{r}+\ri\tau\,(\ln p_{12})'-\frac{\ri\tau'}{2},\quad
\frac{r'}{r}(\lambda_0)=\tau'(\lambda_0)\ln x.
\end{equation*}
In the normalised model, $p_{12}$ is given by the product
\begin{equation*}
 p_{12}=\sqrt{\pi}\,2^\tau\re^{3\pi\ri/4-\pi\ri\tau/2}
 \frac{m_0}{\Gamma(1+\tau)}
 \frac{\tau}{\re^{-2\pi\ri\tau}-1}.
\end{equation*}
The last quotient takes the value $-1/(2\pi\ri)$ at zero. This product is regular and nonzero near the saddle. Away from the zeros, one may use \eqref{eq:mn} to write its logarithmic derivative as
\begin{equation*}
 \frac{p_{12}'}{p_{12}}=
 \tau'(\ln2-\tfrac{\pi\ri}{2}-\psi(1+\tau))+g'
 -2\partial_\lambda\ln\hat\kappa+2(\tau\ln\hat\omega)'
 +\partial_\lambda\ln\frac{\tau}{\vartheta\sin^2(\pi\nu)}.
\end{equation*}
To distinguish the two derivatives, set $a=\lambda_0$ and display the splitting point explicitly in $\hat\kappa(z;a)$. For fixed nonreal $z$, \eqref{eq:alpha} gives $\partial_a\ln\alpha(z;a)=\tau(a)/(a-z)$. Thus \eqref{eq:alpha-local} and analytic continuation yield
\begin{equation*}
 \partial_a\ln\hat\kappa(z;a)=\frac{\tau(z)-\tau(a)}{z-a},\quad
 \left.\partial_z\ln\hat\kappa(z;a)\right|_{z=a}
 =\frac{\dot\kappa(a)}{\kappa(a)}-\tau'(a).
\end{equation*}
In \eqref{eq:residue}, apart from curvature derivatives, the derivative of $\tr(\mathcal P_2\sigma_3)$ contributes $+\tau\tau'$. The logarithmic derivative of $p_{12}$ enters with multiplier $-\tau$. Hence the moving splitting point contributes $-2\tau\tau'$, and $\ln2+2\ln\hat\omega(a)=\ln|u_0''|$. Combining these terms, the coefficient of $\tau\tau'$ in \eqref{eq:F} is $-1+\pi\ri/2-\ln|u_0''|$. After combining like terms, the coefficient corresponding to the third derivative of $u$ is
\begin{equation*}
\tau_0^2\,\frac{u'''(\lambda_0)}{|u_0''|}\Bigl(-\frac12+\frac16+\frac13\Bigr)=0.
\end{equation*}
We conclude as follows.

\begin{proposition}\label{prop:dC}
Let $u_s=u(\cdot-s)$ and $C(\lambda_0+s)$ denote the constant from \cref{prop:D} corresponding to the data $(u_s,\nu,g,\vartheta)$. Then
\begin{equation}\label{eq:dDs}
\partial_sD(x,s)\big|_{s=0}=\cF(\lambda_0)+\mathcal O(x^{-1}\ln^3 x),
\end{equation}
\begin{equation}\label{eq:F}
\cF=\tau\tau'\Bigl(-1+\frac{\pi\ri}{2}-\ln|u_0''|\Bigr)+\frac{\tau'}{2}+\tau\tau'\psi(\tau)+2\tau\,\frac{\dot\kappa}{\kappa}+\tau\,\partial_\lambda\ln\bigl(\vartheta\sin^2\pi\nu\bigr),
\end{equation}
where all functions are evaluated at $\lambda_0$, and $\psi=\Gamma'/\Gamma$. Indeed,
\begin{equation*}
\tau\psi(\tau)=\tau\psi(1+\tau)-1\to-1,
\end{equation*}
and because $\tau=-(2\pi\ri)^{-1}\ln\bigl(1-4\vartheta(1-\vartheta)\sin^2\pi\nu\bigr)$ near such points, the term $\tau\,\partial_\lambda\ln(\vartheta\sin^2\pi\nu)$ extends continuously to the zeros of $\vartheta\sin^2\pi\nu$. If the data $(u_s,\nu,g,\vartheta)$ satisfy the hypotheses of this section uniformly for $s\in[s_1,s_2]$, then $C$ is $C^1$ on $[\lambda_0+s_1,\lambda_0+s_2]$, and
\begin{equation}\label{eq:Cprime-proof}
C'=\cF=\frac{\rd}{\rd\lambda_0}\ln A.
\end{equation}

\end{proposition}

\begin{proof}
The first assertion follows from the computation above. Since $D(x,\cdot)\to C$ and $\partial_s D(x,\cdot)\to \cF$ uniformly on $[s_1,s_2]$, $C$ is $C^1$ with $C'=\cF$. It remains to differentiate \eqref{eq:A} while keeping $u''(\lambda_0)$ fixed. Using
\begin{equation}\label{123}
\begin{aligned}
\frac{\rd}{\rd\lambda_0}\ln G(1+\tau)=\tau'\Bigl(\tau\psi(\tau)+\frac12-\tau+\frac12\ln 2\pi\Bigr),\\
\frac{\rd}{\rd\lambda_0}\int_\R L\,\partial\ln(\vartheta\sin^2\pi\nu)=\tau\,\partial_\lambda\ln(\vartheta\sin^2\pi\nu),\\
\frac{\rd}{\rd\lambda_0}\,\frac12\iint_{\R^2}\frac{L'(\lambda)L(\mu)-L(\lambda)L'(\mu)}{\lambda-\mu}\,\rd\lambda\,\rd\mu=\tau\,\frac{\dot\kappa}{\kappa}-\tau'\ln\kappa,
\end{aligned}
\end{equation}
the terms $\tfrac12\ln 2\pi$ and $\tau'\ln\kappa$ cancel, and their sum equals $\cF$.

The first two identities of \eqref{123} are immediate. For the third, set
\begin{equation*}
\Lambda(s)=L(\lambda_0+s|\lambda_0).
\end{equation*}
Along the translation, $\Lambda$ coincides with $L_\ell(\lambda_0+s)$ for $s<0$ and $L_r(\lambda_0+s)$ for $s>0$, so $\partial_{\lambda_0}\Lambda(s)=\Lambda'(s)$ whenever $s\neq 0$. In the variable $s$, the double integral takes the same form, and differentiation under the integral sign yields
\begin{equation*}
\frac{\dot\kappa}{\kappa}=-\int_\R L''(\lambda)\ln|\lambda-\lambda_0|\,\rd\lambda,\quad
\frac{\rd}{\rd\lambda_0}\,\frac12\iint_{\R^2}\frac{L'(\lambda)L(\mu)-L(\lambda)L'(\mu)}{\lambda-\mu}=\int_\R L''(\lambda)H(\lambda)\,\rd\lambda,
\end{equation*}
where the terms containing $L'(\lambda)L'(\mu)$ cancel by antisymmetry, and
\begin{equation*}
H(\lambda)=\mathrm{p.v.}\int_\R\frac{L(\mu)}{\lambda-\mu}\,\rd\mu.
\end{equation*}
Integration by parts separately on the two sides of $\lambda_0$, together with $L(\lambda_0-0)-L(\lambda_0+0)=\tau$, gives
\begin{equation*}
\int_{|\mu-\lambda_0|>\varepsilon}\frac{L(\mu)}{\mu-\lambda_0}\,\rd\mu=\tau\ln\varepsilon+\ln\kappa+o(1),\quad
\int_{|\mu-\lambda_0|>\varepsilon}\frac{L'(\mu)}{\mu-\lambda_0}\,\rd\mu=\tau'\ln\varepsilon+\frac{\dot\kappa}{\kappa}+o(1),
\end{equation*}
and, by comparison with a pure step at $\lambda_0$,
\begin{equation*}
H(\lambda_0\pm\varepsilon)=-\tau\ln\varepsilon-\ln\kappa+o(1),\quad
H'(\lambda)=\mathrm{p.v.}\int_\R\frac{L'(\mu)}{\lambda-\mu}\,\rd\mu-\frac{\tau}{\lambda-\lambda_0}\quad(\lambda\neq\lambda_0).
\end{equation*}
We now integrate $L''H$ by parts over $\{|\lambda-\lambda_0|>\varepsilon\}$. Using
$L'(\lambda_0-0)-L'(\lambda_0+0)=\tau'$,
\begin{equation*}
\begin{aligned}
\int_{|\lambda-\lambda_0|>\varepsilon}L''H\,\rd\lambda
=&-\tau'\bigl(\tau\ln\varepsilon+\ln\kappa\bigr)\\
&-\int_{|\lambda-\lambda_0|>\varepsilon}L'(\lambda)\,\mathrm{p.v.}\!\int_\R\frac{L'(\mu)}{\lambda-\mu}\,\rd\mu\,\rd\lambda
+\tau\Bigl(\tau'\ln\varepsilon+\frac{\dot\kappa}{\kappa}\Bigr)+o(1).
\end{aligned}
\end{equation*}
The double integral vanishes in the limit by antisymmetry, the logarithmic terms cancel, and the proposition follows.

\end{proof}

In summary, $C-\ln A$ is constant on any translation interval where the hypotheses hold uniformly. The constant will be determined in the next section.

% ====================================================================
\section{Identification of the integration constant}\label{sec:constant}
% ====================================================================

By \cref{prop:dC}, $C-\ln A$ is translation-invariant whenever the hypotheses hold along the translation path. To determine this constant, we need error control as the stationary point tends to $+\infty$. We achieve this control using the assumptions in \eqref{eq:data-norms}, and compare the translated determinant with \cref{thm:static} at fixed large $x$.

In this section, we assume that \ref{A1}-\ref{A5} and \eqref{eq:qual-decay} hold. The determinant logarithms $C$ and $\ln A$ are defined modulo $2\pi\ri$. Define
\begin{equation}\label{eq:E-functional}
\mathcal E[f]=\frac12\iint_{\mathbb R^2}\frac{f'(\lambda)f(\mu)-f(\lambda)f'(\mu)}{\lambda-\mu}\,\rd\lambda\,\rd\mu,
\end{equation}
where $f'$ is the pointwise derivative of $f$ away from its jump points. We use the local majorant
\begin{equation}\label{eq:M}
M(\lambda)=\sup_{|\zeta-\lambda|\le r_0}|\vartheta(\zeta)|,\quad r_0=\tfrac12\min\{w,\delta_0\},\quad \lambda\in\R.
\end{equation}
Equation \eqref{eq:qual-decay} gives \(M(\lambda)\le C_m(1+|\lambda|)^{-m}\) for all $m$. The bound \(|L_\ell|+|L_r|\le C|\vartheta|\) holds (see the proof of \cref{lem:alpha}). Cauchy's estimate implies
\begin{equation}\label{eq:L-derivs}
\begin{aligned}
&|L_\ell^{(j)}(\lambda)|\le C M(\lambda),\quad \lambda\in\R,\\
&|L_r^{(j)}(\lambda)|\le C M(\lambda),\quad \lambda\ge\lambda_0,\quad j=0,1,2.
\end{aligned}
\end{equation}

\subsection{Translation of the phase and a uniform remainder}
Set
\begin{equation*}
u_s(\lambda)=u(\lambda-s),\quad \lambda_s=\lambda_0+s, \quad s\ge 0,
\end{equation*}
and let $V_s$ be the operator constructed from $(u_s,\nu,g,\vartheta)$. Only the phase changes. The functions $\nu$, $g$ and $\vartheta$ remain unchanged. The function $u_s$ has saddle point $\lambda_s$, and $u_s''(\lambda_s)=u_0''$. Let $\tau_s=\tau(\lambda_s)$, $L_s=L(\cdot|\lambda_s)$, and let $A(\lambda_s)$ denote the expression in \eqref{eq:A} evaluated at $\lambda_s$.

\begin{lemma}\label{lem:translation}
For all $s\ge 0$, the data $(u_s,\nu,g,\vartheta)$ satisfy \ref{A1}-\ref{A5} with saddle point $\lambda_s$, together with \eqref{eq:qual-decay}. The upper bounds and positive margins in \eqref{eq:data-norms} can be chosen uniformly in $s$.
\end{lemma}

\begin{proof}
The sign condition \eqref{eq:A1}, the uniqueness of the critical point, $u_0''$, and $\sup_{D_{\delta_0}}|u'''|$ are all invariant under translation. The same is true of $C_u$, $k$, and the normalisation $u_s(\lambda_s)=u(\lambda_0)=0$. The quantities $\mathfrak n$, $\mathfrak N_0$, and $\|\vartheta\|_{L^1(\mathbb R)}$ depend only on $\nu$, $g$, and $\vartheta$. By \eqref{eq:qual-decay}, the second integral in \eqref{eq:A3} remains finite for all $s$. The remaining entries are suprema or infima taken over sets that shrink as $s$ increases. The quantities $\sup |L_r|$, $\varkappa_\varphi$, $\varkappa_1$, and the contribution to $\varkappa_0$ from $\varphi_r$ are taken over
\begin{equation*}
\{\operatorname{Re}\lambda\ge\lambda_s-\delta_0\}\subset\{\operatorname{Re}\lambda\ge\lambda_0-\delta_0\}.
\end{equation*}
By contrast, $\sup|L_\ell|$ and $\inf|\varphi_\ell|$ are taken over the entire strip, so these quantities can only improve.

It remains to bound $|\operatorname{Re}\tau_s|$ away from $\tfrac12$. The function $\tau=L_\ell-L_r$ is continuous on $[\lambda_0,\infty)$, satisfies $|\operatorname{Re}\tau|<\tfrac12$ there by \ref{A5}, and obeys
\begin{equation*}
|\tau|\le C|\vartheta|\to 0,\quad \lambda\to+\infty.
\end{equation*}
Consequently,
\begin{equation*}
\tfrac12-\sup_{s\ge 0}|\operatorname{Re}\tau_s|
=\tfrac12-\sup_{\lambda\ge\lambda_0}|\operatorname{Re}\tau(\lambda)|>0.
\end{equation*}
Finally, the required bound on $\tau'$ for \eqref{eq:eps-choice} follows from $|\tau|\le\Lambda$ on $D_{\delta_0}(\lambda_s)$ together with Cauchy's estimate, which gives
\begin{equation*}
\sup_{D_{\delta_0/2}(\lambda_s)}|\tau'|\le \frac{2\Lambda}{\delta_0}.
\end{equation*}

\end{proof}

Define
\begin{equation*}
D(x,s)=\ln\det(I+V_s)-a(x,s)+\frac{\tau_s^2}2\ln x,
\end{equation*}
where $a(x,s)$ is defined as in the discussion following \eqref{eq:abeta}. Combining \cref{lem:translation} with \cref{prop:D,prop:dC} yields the following result.

\begin{corollary}\label{cor:translation}
There exist constants $K$ and $x_0$, independent of $s$, such that
\begin{equation}\label{eq:D-unif}
|D(x,s)-C(\lambda_s)|\le K\,\frac{\ln^2x}{x},\quad x\ge x_0,\ s\ge 0.
\end{equation}
Furthermore, $C(\lambda_s)$ is $C^1$ for $s\ge 0$ and
\begin{equation}\label{eq:cstar}
C(\lambda_s)-\ln A(\lambda_s)=c_*,
\end{equation}
where $c_*$ is a constant.
\end{corollary}

\subsection{The static limit of the translated determinants at fixed \texorpdfstring{$x$}{x}}
Substitute $E=-eC_-+\varsigma e^{-1}$ into \eqref{eq:GKM-kernel}. Using the identity $\sin(\pi\nu)\,\varsigma=\frac{\ri}{2}\re^{\ri\pi\nu}$, we obtain
\begin{equation*}
V_s=V_s^{(1)}+V_s^{(2)},
\end{equation*}
where $V_s^{(1)}$ is the kernel \eqref{eq:Vstatic} with $q=u_s$ and the coefficients given in \eqref{eq:dict-S}, and
\begin{equation}\label{eq:V2}
V_s^{(2)}(\lambda,\mu)=\frac{2\ri}\pi\,\sin(\pi\nu(\lambda))\sin(\pi\nu(\mu))\,\vartheta(\mu)\,e(\lambda)e(\mu)\,\frac{C_-(\lambda)-C_-(\mu)}{\lambda-\mu}.
\end{equation}
Here $e$ and $C_-$ are built from $u_s$, and the dependence on $s$ suppressed. As noted after \eqref{eq:dict-S}, these coefficients satisfy
\begin{equation}\label{eq:hprime-4}
F=\varphi_\ell-1,\quad \ell=L_\ell,\quad h'=g'-\partial_\lambda\ln\bigl(\re^{-2\pi\ri\nu}-1\bigr).
\end{equation}
Define
\begin{equation}\label{eq:Cst}
C_{\mathrm{st}}=\int_\R L_\ell(\lambda)\,\partial_\lambda\ln\bigl(\re^{-2\pi\ri\nu(\lambda)}-1\bigr)\,\rd\lambda+\mathcal E[L_\ell].
\end{equation}
The integrand is bounded by $C|\vartheta|$, as $L_\ell=\mathcal O(|F|)$ near the zeros of $\sin\pi\nu$. Moreover, $\mathcal E[L_\ell]$ converges absolutely on account of \eqref{eq:L-derivs}.

\begin{lemma}\label{lem:static-input}
There exist constants $x_S,c_S,C_S,\epsilon_S>0$, independent of $s$, and a quantity $T_s\ge0$ satisfying $T_s\to0$ as $s\to\infty$, such that the following holds. If $x\ge x_S$ and $(1+x)T_s\le\epsilon_S$, then $\det(I+V_s^{(1)})\ne 0$ and
\begin{equation}\label{eq:static-input}
\Bigl|\ln\det\bigl(I+V_s^{(1)}\bigr)+\int_\R L_\ell\,(\ri xu_s'+g')\,\rd\lambda-C_{\mathrm{st}}\Bigr|
\le C_S\bigl(\re^{-c_Sx}+(1+x)T_s\bigr).
\end{equation}

\end{lemma}

\begin{proof}
To prove this lemma, we apply \cref{thm:static} with $q=u_s$ and $b=\lambda_s-1$. Since the functions $a_i$ and $b_j$ do not depend on $s$, and \ref{A4} provides the required condition for $1+F=\varphi_\ell$, the hypotheses of the theorem are applicable. On $(-\infty,b]$, we have 
\begin{equation*}
\min\{1,|\lambda-\lambda_s|\}=1.
\end{equation*}
Then, \eqref{eq:A1} shows that $u_s$ satisfies hypothesis (i) with $c_0=c_u$. By \ref{A1} and $w\le1$, we have $|u_s'(\lambda)|\le Q(\operatorname{Re}\lambda)$ on $\Omw$, where $Q(r)=C_1(1+(r-\lambda_s)^2)^{k/2}$, $C_1=\max\{1,2^k C_u\}$ and $|Q'|\le kQ$. The constants $N$ and $\varkappa$ depend only on $a_i$ and $b_j$. In addition, taking
\begin{equation*}
\rho=(1+\lambda^2)^{-k'},
\end{equation*}
\eqref{eq:qual-decay} shows that hypotheses (ii) and (iv) hold. Notice that the constants in \cref{thm:static} depend only on $w$, $c_0$, $C_Q$, $N$, and $\varkappa$, hence the quantities $x_S$, $c_S$, $C_S$, $\epsilon_S$ are uniform in $s$. On the tail, when $\operatorname{Re}\lambda\ge b-1=\lambda_s-2$, we have
\begin{equation*}
|\lambda-s|\le|\lambda|+|\lambda_0|+2,
\end{equation*}
which leads to
\begin{equation*}
Q\le C(1+|\lambda|)^k.
\end{equation*}
Together with $\tilde{f}\le C|\vartheta|$, this gives
\begin{equation*}
T_s:=T_b\le C\sup_{\operatorname{Re}\lambda\ge\lambda_s-2}(1+|\lambda|)^{3k+2}|\vartheta(\lambda)|\longrightarrow 0,\quad s\to\infty.
\end{equation*}
Finally, \Cref{thm:static} yields the bound \eqref{eq:static-input}, with $-\int\ell(\ri xq'+h')$ replacing $-\int L_\ell(\ri xu_s'+g')+\int L_\ell\,\partial\ln(\re^{-2\pi\ri\nu}-1)$ and $\mathcal E[\ell]$ denoting the double integral. The two expressions coincide by \eqref{eq:hprime-4}.
\end{proof}

\begin{figure}[htbp]
\centering
\includegraphics[width=0.85\textwidth]{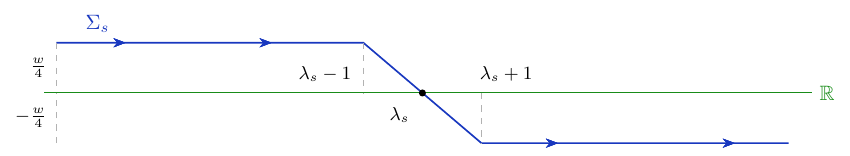}
\caption{The contour $\Sigma_s$.}\label{fig:sigmas}
\end{figure}

We then define the contour $\Sigma_s$ as shown in Figure~\ref{fig:sigmas}. On $\Sigma_s$, the factor $e^{-2}=\re^{\ri xu_s+g}$ decays away from $\lambda_s$. From \eqref{eq:A1}, we find
\begin{equation}\label{eq:e2-on-L}
|e^{-2}(\zeta)|\le\re^{\mathfrak n}\,\re^{-cx(1+|\operatorname{Re}\zeta-\lambda_s|)^{\eta}}, \quad |\operatorname{Re}\zeta-\lambda_s|\ge1,
\end{equation}
Otherwise,
\begin{equation}\label{eq:e2-on-L1}
|e^{-2}(\zeta)|\le\re^{\mathfrak n+C_wx},
\end{equation}
where $c=c_uw/4$ and $C_w=w\sup|u'|$ on $\{|\operatorname{Re}\zeta-\lambda_0|\le1,\ |\operatorname{Im}\zeta|\le w\}$. The first estimate follows from \eqref{eq:A1} and $|\operatorname{Re}\zeta-\lambda_s|\ge1\ge\tfrac w4$. In particular, $\int_{\Sigma_s}|e^{-2}||\rd\zeta|\le C_x$ uniformly in $s$.

\begin{lemma}\label{lem:Cminus}
There exists $C_x$, independent of $s$, such that
\begin{equation}\label{eq:Cminus-bounds}
\begin{aligned}
&|C_-^{(j)}(\lambda)|\le C_x(1+\lambda_s-\lambda)^{-1-j},\quad \lambda\le\lambda_s-2,\\
&|C_-^{(j)}(\lambda)|\le C_x(1+|\lambda|)^{jk},\quad \lambda\in\R, \quad j=0,1,2.
 \end{aligned}
\end{equation}
For $\lambda\le\lambda_s-2$,
\begin{equation}\label{eq:C-repr}
C_-(\lambda)=\frac1{2\pi\ri}\int_{\Sigma_s}\frac{e^{-2}(\zeta)}{\zeta-\lambda}\,\rd\zeta.
\end{equation}

\end{lemma}

\begin{proof}
Observe that a strip in the upper half-plane lies between $\mathbb R$ and $\Sigma_s$ to the left of $\lambda_s$. The point $\lambda-\ri 0$ is therefore not enclosed, and \eqref{eq:C-repr} follows from Cauchy's theorem. We next differentiate under the integral sign. Using the estimate
\begin{equation*}
|\zeta-\lambda|\ge w'=\min\{1,\tfrac w8\},
\end{equation*}
we partition $\Sigma_s$ according to whether $|\operatorname{Re}\zeta-\lambda|\le\tfrac12(\lambda_s-\lambda)$. On the first portion, we have
\begin{equation*}
|\operatorname{Re}\zeta-\lambda_s|\ge\tfrac12(\lambda_s-\lambda)\ge1,
\end{equation*}
so \eqref{eq:e2-on-L} yields a contribution bounded by
\begin{equation*}
C\,w'^{-1-j}\,\re^{\mathfrak n}\int_{|t|\ge(\lambda_s-\lambda)/2}\re^{-cx(1+|t|)^\eta}\,\rd t\le C_x(1+\lambda_s-\lambda)^{-1-j}.
\end{equation*}
On the second portion, \(|\zeta-\lambda|\ge c'(1+\lambda_s-\lambda)\). Hence the contribution is bounded by
\begin{equation*}
C(1+\lambda_s-\lambda)^{-1-j}\int_{\Sigma_s}\lvert e^{-2}\rvert\,\lvert\rd\zeta\rvert.
\end{equation*}

For $\lambda>\lambda_s+1$, the point $\lambda-\ri0$ lies between $\mathbb R$ and $\Sigma_s$, and $|\zeta-\lambda|\ge w'$ on $\Sigma_s$. Then,
\begin{equation*}
C_-(\lambda)=\frac1{2\pi\ri}\int_{\Sigma_s}\frac{e^{-2}(\zeta)}{\zeta-\lambda}\,\rd\zeta-e^{-2}(\lambda).
\end{equation*}
For $\lambda\in(\lambda_s-2,\lambda_s+1]$, we instead use the shifted contour $\Sigma_s+2$, which passes above $\lambda$ at a distance at least $w'$. On $\Sigma_s+2$, the bound \eqref{eq:e2-on-L} holds outside the window
\begin{equation*}
|\operatorname{Re}\zeta-\lambda_s|\le3.
\end{equation*}
Inside this window,
\begin{equation*}
|e^{-2}|\le\re^{\mathfrak n+C'x},
\end{equation*}
where $C'=\tfrac w4\sup|u'|$, the supremum being taken over $\{|\operatorname{Re}\zeta-\lambda_0|\le3,\ |\operatorname{Im}\zeta|\le w\}$. In all cases, the contour integral and its derivatives are bounded by $C_x$. Taking into account
\begin{equation*}
|u_s'|+|u_s''|\le C_1(1+|\lambda|)^k,
\end{equation*}
so the residue term satisfies
\begin{equation*}
|(e^{-2})^{(j)}(\lambda)|\le C(1+x)^j(1+|\lambda|)^{jk}, \quad \lambda\ge\lambda_s-2.
\end{equation*}
Combining this with the first estimate yields the second bound in \eqref{eq:Cminus-bounds}.

\end{proof}

Set \(\langle\lambda\rangle=(1+\lambda^2)^{1/2}\), and let \(\|\cdot\|_1\) and \(\|\cdot\|_2\) denote the trace and Hilbert-Schmidt norms, respectively.

\begin{lemma}\label{lem:trace-crit}
Let $K$ be an integral operator on $L^2(\mathbb R)$ whose kernel is absolutely continuous with respect to $\lambda$, and suppose $\langle\lambda\rangle K$ and $\langle\lambda\rangle\partial_\lambda K$ belong to $L^2(\mathbb R^2)$. Then,
\begin{equation*}
\|K\|_1\le\sqrt{\pi/2}\,\bigl(\|\langle\lambda\rangle K\|_{L^2(\mathbb R^2)}+\|\langle\lambda\rangle\partial_\lambda K\|_{L^2(\mathbb R^2)}\bigr).
\end{equation*}
The corresponding statement holds with $\lambda$ replaced by $\mu$.
\end{lemma}

\begin{proof}
Let $J$ be the integral operator with kernel $\re^{t-\lambda}\mathbf 1_{t<\lambda}$. If $f$ satisfies $f,f'\in L^2$, then integration by parts gives $J(f+f')=f$. Accordingly,
\begin{equation*}
K=\bigl(J\langle\cdot\rangle^{-1}\bigr)\bigl(\langle\cdot\rangle(1+\partial_\lambda)K\bigr),
\end{equation*}
which expresses $K$ as the product of two Hilbert-Schmidt operators. On the other hand,
\begin{equation*}
\|J\langle\cdot\rangle^{-1}\|_2^2=\iint_{t<\lambda}\re^{2(t-\lambda)}\langle t\rangle^{-2}\rd t\,\rd\lambda=\frac\pi2.
\end{equation*}
The corresponding estimate for $\mu$ follows by passing to the adjoint.
\end{proof}

Recall that determinants are computed after conjugation by $\rho=(1+\lambda^2)^{-k'}$, with $k'$ sufficiently large. The following lemma is then introduced.

\begin{lemma}\label{lem:V2}
For each fixed $x\ge x_S$,
\begin{equation}
\lim_{s\to\infty}\bigl|\rho V_s^{(2)}\rho^{-1}\bigr|_1=0.
\end{equation}
\end{lemma}

\begin{proof}
Let the kernel of the operator $K=\rho V_s^{(2)}\rho^{-1}$ be of the form $f(\lambda)Q(\lambda,\mu)h(\mu)$, where
\begin{gather*}
f=\frac{2\ri}\pi\,\rho\,\sin(\pi\nu)\,e,\quad h=\sin(\pi\nu)\,\vartheta\,e\,\rho^{-1},\\
Q(\lambda,\mu)=\frac{C_-(\lambda)-C_-(\mu)}{\lambda-\mu}=\int_0^1C_-'\bigl(\mu+\theta(\lambda-\mu)\bigr)\,\rd\theta.
\end{gather*}
On $\mathbb R$, we have the estimates
\begin{equation*}
|f|\le C\rho, \quad |h|\le C|\vartheta|\rho^{-1}.
\end{equation*}
For $\lambda\ge\lambda_s-3$,
\begin{equation*}
|f'(\lambda)|\le C(1+x)\rho(\lambda)(1+|\lambda|)^k,\quad |h'(\lambda)|\le C(1+x)(1+|\lambda|)^kM(\lambda)\rho(\lambda)^{-1},
\end{equation*}
and \eqref{eq:Cminus-bounds} gives
\begin{equation*}
|Q|\le C_x(1+|\lambda|)^k(1+|\mu|)^k,\quad |\partial_\lambda Q|+|\partial_\mu Q|\le C_x(1+|\lambda|)^{2k}(1+|\mu|)^{2k}.
\end{equation*}
Let $\chi$ be a smooth cutoff function with $\chi=0$ on $(-\infty,\lambda_s-3]$, $\chi=1$ on $[\lambda_s-2,\infty)$, and $|\chi'|\le 2$. Decompose $K$ as
\begin{equation*}
K=\chi(\lambda)K+(1-\chi(\lambda))K\chi(\mu)+(1-\chi(\lambda))K(1-\chi(\mu))=K_1+K_2+K_3.
\end{equation*}
For $K_1$, we apply \cref{lem:trace-crit} in the variable $\lambda$. Since the derivatives act only on $\chi f$ and $Q$, and the support is contained in $\lambda\ge\lambda_s-3$, we obtain
\begin{equation*}
\|K_1\|_1\le C_x\,\bigl\|\mathbf 1_{[\lambda_s-3,\infty)}\,\rho\,(1+|\cdot|)^{3k+1}\bigr\|_{L^2}\,\bigl\|(1+|\cdot|)^{2k}\vartheta\rho^{-1}\bigr\|_{L^2},
\end{equation*}
which tends to $0$ as $s\to\infty$ provided $k'$ is chosen sufficiently large. Similarly, applying \cref{lem:trace-crit} in the variable $\mu$ yields
\begin{equation*}
\|K_2\|_1\le C_x\,\bigl\|(1+|\cdot|)^{2k}\rho\bigr\|_{L^2}\,\bigl\|\mathbf 1_{[\lambda_s-3,\infty)}(1+|\cdot|)^{3k+1}M\rho^{-1}\bigr\|_{L^2}\to 0.
\end{equation*}
On the support of $K_3$, both variables are at most $\lambda_s-2$, and \eqref{eq:C-repr} expresses $Q$ as a superposition of rank-one kernels
\begin{equation*}
K_3=\frac1{2\pi\ri}\int_{\Sigma_s}e^{-2}(\zeta)\,f_\zeta\otimes h_\zeta\,\rd\zeta,\quad
f_\zeta(\lambda)=\frac{(1-\chi(\lambda))f(\lambda)}{\zeta-\lambda},\quad h_\zeta(\mu)=\frac{(1-\chi(\mu))h(\mu)}{\zeta-\mu}.
\end{equation*}
Here $\|f_\zeta\|_2\le C\|\rho\|_2/w'$. If $\operatorname{Re}\zeta\ge\lambda_s/2$, then $|\zeta-\mu|\ge\lambda_s/4$ for $\mu\le\lambda_s/4$, so
\begin{equation*}
\|h_\zeta\|_2\le\frac4{\lambda_s}\|h\|_2+\frac1{w'}\|h\|_{L^2(\lambda_s/4,\infty)}=:\eta_s\to 0.
\end{equation*}
If $\operatorname{Re}\zeta<\lambda_s/2$, we use only the bound $\|h_\zeta\|_2\le\|h\|_2/w'$. However, in this case $|\operatorname{Re}\zeta-\lambda_s|>\lambda_s/2$, and \eqref{eq:e2-on-L} makes $e^{-2}$ exponentially small. Then,
\begin{equation*}
\|K_3\|_1\le C\Bigl(\eta_s\int_{\Sigma_s}|e^{-2}||\rd\zeta|+\int_{|t|>\lambda_s/2}\re^{-cx(1+|t|)^\eta}\,\rd t\Bigr)\to 0.
\qedhere
\end{equation*}

\end{proof}

\begin{lemma}\label{lem:resolvent}
Fix $x\ge x_S$, and take $s$ sufficiently large so that $(1+x)T_s \le \epsilon_S$. Then
\begin{equation}
\bigl|(I+\rho V_s^{(1)}\rho^{-1})^{-1}\bigr|_{L^2\to L^2}\le C_x,
\end{equation}
where $C_x$ is independent of $s$.

\end{lemma}

\begin{proof}
By \cref{lem:IIKS}, we know that
\begin{equation}
(I+V_s^{(1)})^{-1}=I-R,
\end{equation}
where
\begin{equation}
R(\lambda,\mu)=F_L(\lambda)^{\mathsf T}F_R(\mu)/(\lambda-\mu),
\end{equation}
and $F_L^{\mathsf T}F_R = E_L^{\mathsf T}E_R = 0$ on the diagonal. A kernel of the form $\sum_j G_j(\lambda)H_j(\mu)/(\lambda-\mu)$ satisfying $\sum_j G_j H_j = 0$ defines the operator $\sum_j M_{G_j}\mathcal H M_{H_j}$. With the normalisation
in \eqref{eq:lndelta-sum}, $\|\mathcal H\|_{L^2\to L^2}=\pi$. Hence
\begin{equation}
|\rho R\rho^{-1}|\le\pi\sum_j|\rho F_{L,j}|_{L^\infty}|F_{R,j}\rho^{-1}|_{L^\infty}.
\end{equation}
\Cref{lem:back} expresses $F_L$ and $F_R$ in terms of $\Upsilon$, $\delta^{\pm1}$, $a_i$, and $b_j$.
\Cref{prop:smallnorm-static} provides uniform bounds for $\Upsilon$ on $(-\infty,b-1]$ together with the tail estimate
\begin{equation*}
|\Upsilon(\lambda)-I|\le C(1+x)Q(\lambda)\varepsilon,\quad\lambda>b-1.
\end{equation*}
On this tail, we have
\begin{equation*}
Q(\lambda)\le C(1+|\lambda|)^k,
\end{equation*}
and this estimate is uniform in $s$, as stated in \cref{lem:static-input}. For fixed $x$, the polynomial factor can be absorbed by $\rho$ in $\rho F_L$ and by \eqref{eq:qual-decay} in $F_R\rho^{-1}$, respectively, since
\begin{equation*}
|a_i|\le C,\quad |b_j|\le C|\vartheta|,\quad |\delta^{\pm1}|\le C.
\end{equation*}
For such $x$, the resulting bound is uniform in $s$.

\end{proof}

\begin{proposition}\label{prop:static-limit}
For any fixed $x\ge \max\{x_0,x_S\}$,
\begin{equation}\label{limDCst}
\limsup_{s\to\infty}\operatorname{dist}\bigl(D(x,s)-C_{\mathrm{st}},\,2\pi\ri\mathbb Z\bigr)
\le C_S \re^{-c_S x}.
\end{equation}
\end{proposition}

\begin{proof}
Decompose $D(x,s)-C_{\mathrm{st}}$ into the sum of the following four terms:
\begin{equation}
\begin{aligned}
&\mathrm I=\ln\det(I+V_s)-\ln\det\bigl(I+V_s^{(1)}\bigr),\\
&\mathrm{II}=\ln\det\bigl(I+V_s^{(1)}\bigr)+\int_\mathbb R L_\ell(\ri x u_s'+g')\,\rd\lambda-C_{\mathrm{st}},\\
&\mathrm{III}=-\int_\mathbb R L_\ell(\ri x u_s'+g')\,\rd\lambda-a(x,s),\\
&\mathrm{IV}=\frac{\tau_s^2}{2}\ln x.
 \end{aligned}
\end{equation}
By \cref{prop:Pi} and \cref{lem:static-input}, both determinants are nonzero. After conjugation by $\rho$, we have
\begin{equation}
\det(I+V_s)=\det\bigl(I+V_s^{(1)}\bigr)\det(I+K_s),\quad K_s=\bigl(I+\rho V_s^{(1)}\rho^{-1}\bigr)^{-1}\rho V_s^{(2)}\rho^{-1},
\end{equation}
and $\|K_s\|_1\to 0$ by \cref{lem:V2,lem:resolvent}. Since
\begin{equation*}
|\ln\det(I+K)|\le 2\|K\|_1, \quad \|K\|_1\le \tfrac12,
\end{equation*}
it follows that the term $\mathrm I$ converges to $0$ modulo $2\pi\ri$. By \cref{lem:static-input}, we find
\begin{equation*}
\limsup_s|\mathrm{II}|\le C_S\re^{-c_Sx}.
\end{equation*}
The definitions of $a$ and $L_s$ yield
\begin{equation*}
\mathrm{III}=\int_{\lambda_s}^\infty(L_r-L_\ell)(\ri xu_s'+g')\,\rd\lambda=-\int_{\lambda_s}^\infty\tau\,(\ri xu_s'+g')\,\rd\lambda,
\end{equation*}
and using $|\tau|\le C|\vartheta|$ together with $|u_s'|\le C_1(1+|\lambda|)^k$ on $[\lambda_s,\infty)$,
\begin{equation*}
|\mathrm{III}|\le C(1+x)\int_{\lambda_s}^\infty(1+|\lambda|)^k|\vartheta(\lambda)|\,\rd\lambda\to 0.
\end{equation*}
Lastly, $\tau_s\to 0$, so $\mathrm{IV}\to 0$. Therefore, \eqref{limDCst} holds.
\end{proof}

\subsection{The limit of \texorpdfstring{$\ln A$}{ln A} and the equality \texorpdfstring{$C=\ln A$}{C = ln A}}
Two further properties of $\ln A$ remain to be established. The first is the cancellation of $\vartheta$ inside the single integral in \eqref{eq:A}. We state the following lemma for this purpose.

\begin{lemma}\label{lem:identity}
Assume conditions \ref{A3} and \ref{A4}, and suppose $\ln\varphi_\ell(\lambda)\to 0$ as $\lambda\to+\infty$. Then
\begin{equation}\label{eq:identity}
\int_\mathbb R L_\ell \partial_\lambda\ln\bigl(\vartheta(\re^{2\pi\ri\nu}-1)\bigr)\,\rd\lambda=0,
\end{equation}
where the integrand is continuously extended across the zeros of $\vartheta(\re^{2\pi\ri\nu}-1)$. It follows that
\begin{equation}\label{eq:identity2}
\int_\mathbb R L_\ell \partial_\lambda\ln\bigl(\vartheta\sin^2\pi\nu\bigr)\,\rd\lambda
=\int_\mathbb R L_\ell \partial_\lambda\ln\bigl(\re^{-2\pi\ri\nu}-1\bigr)\,\rd\lambda.
\end{equation}
\end{lemma}

\begin{proof}
Set
\begin{equation*}
\mathcal L=\ln\varphi_\ell=-2\pi\ri L_\ell,
\end{equation*}
thus
\begin{equation*}
F=\vartheta(\re^{2\pi\ri\nu}-1)=\re^{\mathcal L}-1.
\end{equation*}
We further obtain
\begin{equation*}
\frac{F'}{F}=\frac{\mathcal L'\re^{\mathcal L}}{\re^{\mathcal L}-1},\quad
L_\ell\,\frac{F'}{F}=-\frac1{2\pi\ri}\,\frac{\rd}{\rd\lambda}\Psi(\mathcal L),\quad
\Psi(v)=\int_0^v\frac{t\,\re^t}{\re^t-1}\,\rd t.
\end{equation*}
The function $\Psi$ is holomorphic in the strip $|\operatorname{Im}v|<2\pi$. In the first case of \ref{A4}, $\mathcal L$ is the principal logarithm. In the second case, the assumption gives $|\operatorname{Im}\mathcal L|<2\pi$. In particular, the integrand is continuous at the zeros of $F$. By the choice of branch, $\mathcal L\to 0$ as $\lambda\to-\infty$. By hypothesis, $\mathcal L\to 0$ as $\lambda\to+\infty$.
The integral therefore equals
\begin{equation*}
-\frac1{2\pi\ri}\bigl[\Psi(\mathcal L)\bigr]_{-\infty}^{+\infty}=0.
\end{equation*}
For \eqref{eq:identity2}, observe that
\begin{equation}
(\re^{2\pi\ri\nu}-1)(\re^{-2\pi\ri\nu}-1)=4\sin^2\pi\nu,
\end{equation}
so the difference of the two integrands is $L_\ell\,F'/F$.

\end{proof}

\begin{lemma}\label{lem:A-limit}
As $s\to\infty$,
\begin{equation*}
\ln A(\lambda_s)\to C_{\mathrm{st}}.
\end{equation*}
\end{lemma}

\begin{proof}
From \eqref{eq:A}, we see that
\begin{equation}
\ln A(\lambda_s)
=\ln G(1+\tau_s)-\frac{\tau_s}{2}\ln 2\pi-\frac{\tau_s^2}{2}\ln(\ri u_0'')
+\tau_s\ln\kappa(\lambda_s)
+\int_\mathbb R L_s \partial_\lambda\ln(\vartheta\sin^2\pi\nu)\,\rd\lambda
+\mathcal E[L_s].
\end{equation}
Since $|\tau_s|\le C M(\lambda_s)\to 0$ and $G(1)=1$, the first three terms vanish in the limit. Next, combining \eqref{eq:L-derivs} with $\ln\kappa(\lambda_s)=-\int L_s'(\lambda)\ln|\lambda_s-\lambda|\,\rd\lambda$, we obtain
\begin{equation}
|\ln\kappa(\lambda_s)|\le C\int_\mathbb R M(\lambda)\bigl|\ln|\lambda_s-\lambda|\bigr|\,\rd\lambda
\le C\ln(2+\lambda_s),
\end{equation}
and hence $\tau_s\ln\kappa(\lambda_s)\to 0$.

We can find a majorant for the single integral
\begin{equation}\label{eq:integrand-bound}
\bigl|L(\lambda|\lambda_0)\partial_\lambda\ln\bigl(\vartheta\sin^2\pi\nu\bigr)\bigr|
\le C M(\lambda),\quad \lambda\in\mathbb R\setminus\{\lambda_0\},
\end{equation}
where $C$ depends only on $n$, $N_0$, $\Lambda$, $\varkappa_1$, and the margins appearing in \ref{A4} and \ref{A5}. To the left of $\lambda_0$, the argument in \cref{lem:identity} allows us to rewrite the integrand as
\begin{equation}
-\frac1{2\pi\ri}\Psi'(\mathcal L)\mathcal L'
+L_\ell\partial\ln\bigl(\re^{-2\pi\ri\nu}-1\bigr).
\end{equation}
The first term is bounded by $C|\mathcal L'|\le C M$. Besides, consider that $L_\ell=O(|F|)$ whenever $|F|\le \tfrac12$, and
\begin{equation}
F\partial\ln\bigl(\re^{-2\pi\ri\nu}-1\bigr)=2\pi\ri\nu'\vartheta,
\end{equation}
the second is also bounded by $C\vartheta$. To the right of $\lambda_0$, write $L_r=L_\ell-\tau$. Here the relevant variable is $v=-2\pi\ri\tau$. Indeed, since $\varphi_\ell\varphi_r=\re^{v}$, it follows from \eqref{eq:phi} that
\begin{equation}
\vartheta\sin^2\pi\nu=\frac{1-\re^{v}}{4(1-\vartheta)},
\end{equation}
and consequently
\begin{equation}
\tau\partial\ln\bigl(\vartheta\sin^2\pi\nu\bigr)
=-\frac1{2\pi\ri}\Psi'(v)v'
-\tau\partial\ln(1-\vartheta).
\end{equation}
By \ref{A5}, $|\operatorname{Im}v|=2\pi|\operatorname{Re}\tau|$ remains less than $\pi$, so $\Psi'$ is holomorphic there. And by \ref{A4}, $|1-\vartheta|\ge \varkappa_1$. This establishes \eqref{eq:integrand-bound}. Hence
\begin{equation}
\Bigl|\int_\mathbb R (L_s-L_\ell)\partial_\lambda\ln(\vartheta\sin^2\pi\nu)\,\rd\lambda\Bigr|
\le C\int_{\lambda_s}^\infty M(\lambda)\,\rd\lambda\to 0,
\end{equation}
and \cref{lem:identity} identifies the limit with the single integral in \eqref{eq:Cst}.

It remains to prove that $\mathcal E[L_s]\to \mathcal E[L_\ell]$. Let $k_s$ and $k_\infty$ denote the integrands in \eqref{eq:E-functional} corresponding to $L_s$ and $L_\ell$, respectively. These two integrands differ only when $\lambda>\lambda_s$ or $\mu>\lambda_s$. It suffices to estimate $\iint_{\lambda>\lambda_s}\bigl(|k_s|+|k_\infty|\bigr)$ by symmetry. Define
\begin{equation*}
\widetilde M(\lambda)=\sup_{|t-\lambda|\le 1}M(t).
\end{equation*}
When $|\lambda-\mu|\ge 1$, \eqref{eq:L-derivs} gives $|k|\le C M(\lambda)M(\mu)$. When $|\lambda-\mu|<1$ and $\lambda,\mu$ lie on the same side of $\lambda_s$, the numerator vanishes on the diagonal, and
\begin{equation}
|k|\le C \widetilde M(\lambda)^2.
\end{equation}
If $\mu<\lambda_s<\lambda$ and $|\lambda-\mu|<1$, then the numerator is bounded by $C\widetilde M(\lambda_s)^2$, while
\begin{equation}
\iint_{\mu<\lambda_s<\lambda,\ |\lambda-\mu|<1} (\lambda-\mu)^{-1}\,\rd\lambda\,\rd\mu=1.
\end{equation}
In particular, $\mathcal E[L_s]$ converges absolutely despite the jump of $L_s$ at $\lambda_s$, and
\begin{equation}
\iint_{\lambda>\lambda_s}\bigl(|k_s|+|k_\infty|\bigr)
\le C\biggl(\int_{\lambda_s}^\infty M \int_\mathbb R M
+\int_{\lambda_s}^\infty \widetilde M^2
+\widetilde M(\lambda_s)^2\biggr)\to 0.
\qedhere
\end{equation}

\end{proof}

\begin{theorem}\label{thm:constant}
If \ref{A1}–\ref{A5} and \eqref{eq:qual-decay} hold, then
\begin{equation*}
C(\lambda_0)\equiv \ln A(\lambda_0)\pmod{2\pi\ri},
\end{equation*}
and
\begin{equation}\label{eq:main-qual}
\det(I+V)=A(\lambda_0)\,x^{-\tau_0^2/2}\,\re^{a(x)}\Bigl(1+\mathcal O\Bigl(\frac{\ln^2 x}{x}\Bigr)\Bigr),\quad x\to\infty,
\end{equation}
where the implied constant depends only on $\mathfrak D$.

\end{theorem}

\begin{proof}
Fix $x\ge \max\{x_0,x_S\}$. For any $s\ge 0$, it follows from \eqref{eq:cstar} that
\begin{equation}
\operatorname{dist}(c_*,2\pi\ri\mathbb Z)
\le |C(\lambda_s)-D(x,s)|
+\operatorname{dist}\bigl(D(x,s)-C_{\mathrm{st}},2\pi\ri\mathbb Z\bigr)
+|C_{\mathrm{st}}-\ln A(\lambda_s)|.
\end{equation}
Letting $s\to\infty$ and using \cref{cor:translation}, \cref{prop:static-limit}, and \cref{lem:A-limit}, we obtain
\begin{equation}\label{eq:identify-bound}
\operatorname{dist}(c_*,2\pi\ri\mathbb Z)
\le K\frac{\ln^2 x}{x}+C_S\re^{-c_S x}.
\end{equation}
Since the left-hand side is independent of $x$, we have $c_*\in 2\pi\ri\mathbb Z$. Setting $s=0$ in \eqref{eq:cstar} then gives $C(\lambda_0)\equiv\ln A(\lambda_0)\pmod{2\pi\ri}$. Choosing the corresponding branch of the logarithm, \eqref{eq:D-C} becomes
\begin{equation}
\ln\det(I+V)
=\ln A(\lambda_0)-\frac{\tau_0^2}{2}\ln x+a(x)
+\mathcal O\Bigl(\frac{\ln^2 x}{x}\Bigr),
\end{equation}
which is exactly \eqref{eq:main-qual}.
\end{proof}

% ====================================================================
\section{Removal of the decay assumption on \texorpdfstring{$\vartheta$}{theta}}\label{sec:decay}
% ====================================================================

Consider
\begin{equation}\label{eq:theta-eps}
\vartheta_\varepsilon(\lambda)=\vartheta(\lambda)\,\mathrm{e}^{-\varepsilon\lambda^2},\quad \varepsilon>0.
\end{equation}
In this subsection we still assume \ref{A1}-\ref{A5}, but drop \eqref{eq:qual-decay}. If $\vartheta\sin^2\pi\nu$ vanishes identically, then $V=0$, $L=0$, and $A=1$. We therefore exclude this degenerate case. Then the zeros of $\vartheta\sin^2\pi\nu$ on $\mathbb R$ are isolated.

\subsection{Convergence of the Fredholm series}
We define the determinant via its Fredholm series
\begin{equation}\label{eq:Fredholm-series}
\det(I+V)=\sum_{n\ge0}\frac1{n!}\int_{\mathbb R^n}\det_{1\le i,j\le n}\bigl[V(\lambda_i,\lambda_j)\bigr]\,\rd^n\lambda.
\end{equation}
By \cref{lem:trace}, under \eqref{eq:qual-decay} this agrees with the determinant used previously. Let $\sigma_0$ denote the radius appearing in \eqref{eq:A3}, and set
\begin{equation}\label{eq:frak-m}
\mathfrak m(\lambda)=\vartheta(\lambda)\Bigl(1+\sup_{\xi\in\mathbb R,\ |\xi-\lambda|\le\sigma_0}|u'(\xi)|\Bigr),\quad\lambda\in\mathbb R.
\end{equation}
Condition \ref{A3} ensures that $\mathfrak m\in L^1(\mathbb R)$.

\begin{lemma}\label{lem:Fredholm}
Fix $x$. There exists a constant $C_x$ such that
\begin{equation*}
|V(\lambda,\mu)|\le C_x\,\mathfrak m(\mu),\quad \lambda,\mu\in\mathbb R.
\end{equation*}
Then, the series \eqref{eq:Fredholm-series} converges absolutely. As $\varepsilon\downarrow 0$,
\begin{equation*}
\det(I+V_\varepsilon)\to\det(I+V),
\end{equation*}
where $V_\varepsilon$ denote the kernel constructed from $\vartheta_\varepsilon$.

\end{lemma}

\begin{proof}
On $\mathbb R$, we have
\begin{equation*}
|e|=\mathrm{e}^{-\operatorname{Re}g/2},
\end{equation*}
and $C_-$ is controlled by \cref{lem:chit-dyn}. Because
\begin{equation*}
\sin(\pi\nu)\,\varsigma=\frac{\ri}{2}\mathrm{e}^{\ri\pi\nu},
\end{equation*}
both components of $E_L$ are bounded on $\mathbb R$, as is $E_R/\vartheta$. In the contour representation of $C_-$ from \cref{prop:trace-dyn}, the tails stay a fixed distance from the evaluation point and finitely many local deformations suffice on the remaining compact interval. The differentiated integral is $O_x(1)$ and the possible residue contributes $-(e^{-2})'$. Thus
\begin{equation}
|C_-'(\lambda)|\le C_x\bigl(1+|u'(\lambda)|\bigr),\quad\lambda\in\mathbb R.
\end{equation}
Combined with $e'=-\frac12(\ri x u'+g')e$, this yields
\begin{equation*}
|E_L'|\le C_x(1+|u'|).
\end{equation*}
Now suppose $|\lambda-\mu|\le\sigma_0$. According to $E_L(\mu)^{\mathsf T}E_R(\mu)=0$, we obtain
\begin{equation}
|V(\lambda,\mu)|
=\frac{|(E_L(\lambda)-E_L(\mu))^{\mathsf T}E_R(\mu)|}{|\lambda-\mu|}
\le C\vartheta(\mu)\sup_{[\lambda,\mu]}|E_L'|
\le C_x\mathfrak m(\mu).
\end{equation}
For $|\lambda-\mu|>\sigma_0$, we use the simpler bound $|V(\lambda,\mu)|\le C\vartheta(\mu)/\sigma_0$. Hadamard's inequality yields
\begin{equation}
\Bigl|\det_{1\le i,j\le n}\bigl[V(\lambda_i,\lambda_j)\bigr]\Bigr|
\le n^{n/2}C_x^n\prod_{j=1}^n\mathfrak m(\lambda_j),
\end{equation}
and hence the series is dominated by
\begin{equation}
\sum_{n\ge0}\frac{n^{n/2}}{n!}\bigl(C_x\|\mathfrak m\|_{L^1}\bigr)^n<\infty.
\end{equation}
Finally, since $\vartheta$ enters the kernel solely through $E_R$, we have
\begin{equation}
V_\varepsilon(\lambda,\mu)=V(\lambda,\mu)\,\mathrm{e}^{-\varepsilon\mu^2}.
\end{equation}
The same majorant is valid uniformly in $\varepsilon$, each term of the series converges, and the dominated convergence theorem completes the proof.

\end{proof}

\subsection{Gaussian regularisation of \texorpdfstring{$\vartheta$}{theta}}
All quantities in \cref{subsec:notation} are now constructed from $\vartheta_\varepsilon$ rather than $\vartheta$, while $u$, $\nu$, and $g$ remain unchanged. Specifically,
\begin{equation}
\varphi_\ell^\varepsilon=1+\vartheta_\varepsilon\bigl(\re^{2\pi\ri\nu}-1\bigr),\quad
\varphi_r^\varepsilon=1+\vartheta_\varepsilon\bigl(\re^{-2\pi\ri\nu}-1\bigr),
\end{equation}
\begin{equation}
L_\ell^\varepsilon=-\frac1{2\pi\ri}\ln\varphi_\ell^\varepsilon,\quad
L_r^\varepsilon=\frac1{2\pi\ri}\ln\varphi_r^\varepsilon,\quad
\tau^\varepsilon=L_\ell^\varepsilon-L_r^\varepsilon,\quad
\tau_0^\varepsilon=\tau^\varepsilon(\lambda_0),
\end{equation}
with the branches chosen consistently with \ref{A4}, that is,
\begin{equation*}
\begin{aligned}
&\ln\varphi_\ell^\varepsilon\to 0, \quad \operatorname{Re}\lambda\to-\infty,\\
&\ln\varphi_r^\varepsilon\to 0, \quad \operatorname{Re}\lambda\to+\infty.
\end{aligned}
\end{equation*}
Further,
\begin{align*}
L^\varepsilon(\lambda|\lambda_0)=\left\{\begin{aligned}
&L_\ell^\varepsilon(\lambda),\quad \lambda<\lambda_0,\\
&L_r^\varepsilon(\lambda),\quad \lambda>\lambda_0,
\end{aligned}
\right.
\end{align*}
\begin{equation*}
\kappa_\varepsilon(\lambda_0)=\exp\Bigl\{-\int_\R\partial_\lambda L^\varepsilon(\lambda|\lambda_0)\ln|\lambda-\lambda_0|\,\rd\lambda\Bigr\},
\end{equation*}
\begin{equation*}
a_\varepsilon(x)=-\int_\R L^\varepsilon(\lambda|\lambda_0)\bigl(\ri xu'(\lambda)+g'(\lambda)\bigr)\rd\lambda,
\end{equation*}
and
\begin{equation*}
\begin{aligned}
A_\varepsilon(\lambda_0)=&\frac{G(1+\tau_0^\varepsilon)}{(2\pi)^{\tau_0^\varepsilon/2}}\bigl(\ri u''(\lambda_0)\bigr)^{-(\tau_0^\varepsilon)^2/2}\kappa_\varepsilon(\lambda_0)^{\tau_0^\varepsilon}\\
&\times\exp\Bigl\{\int_\R L^\varepsilon(\lambda|\lambda_0)\,\partial_\lambda\ln\bigl(\vartheta_\varepsilon\sin^2(\pi\nu)\bigr)\rd\lambda\Bigr\}\exp\Bigl\{\mathcal E\bigl[L^\varepsilon(\cdot|\lambda_0)\bigr]\Bigr\}.
 \end{aligned}
\end{equation*}
In the single integral, the only new ingredient is the Gaussian factor,
\begin{equation*}
\partial_\lambda\ln\bigl(\vartheta_\varepsilon\sin^2(\pi\nu)\bigr)
=\partial_\lambda\ln\bigl(\vartheta\sin^2(\pi\nu)\bigr)-2\varepsilon\lambda.
\end{equation*}
Finally, $M_\varepsilon$ denotes the local majorant \eqref{eq:M} of $\vartheta_\varepsilon$, namely
\begin{equation*}
M_\varepsilon(\lambda)=\sup_{|\zeta-\lambda|\le r_0}\bigl|\vartheta(\zeta)\,\re^{-\varepsilon\zeta^2}\bigr|,\quad\lambda\in\mathbb R.
\end{equation*}
Therefore
\begin{equation}\label{eq:M-eps}
M_\varepsilon\le\re^{\varepsilon r_0^2}M.
\end{equation}

\begin{lemma}\label{lem:reg}
There exists $\varepsilon_1>0$ such that, for all $0<\varepsilon\le\varepsilon_1$, the data $(u,\nu,g,\vartheta_\varepsilon)$ satisfy \ref{A1}-\ref{A5} and \eqref{eq:qual-decay}, with common upper bounds and positive lower margins in $\mathfrak D$ independent of $\varepsilon$. Moreover, $L_\ell^\varepsilon\to L_\ell$ uniformly on $\Omw$, and $L_r^\varepsilon\to L_r$ uniformly on $\Omw\cap\{\operatorname{Re}\lambda\ge\lambda_0-\delta_0\}$.
\end{lemma}

\begin{proof}
Recall that the phase, $\nu$, and $g$ remain unchanged, so \ref{A1}, \ref{A2}, and the corresponding entries of $\mathfrak D$ are preserved. Inside the strip, we have
\begin{equation*}
\bigl|\re^{-\varepsilon\zeta^2}\bigr|
=\re^{-\varepsilon\bigl((\operatorname{Re}\zeta)^2-(\operatorname{Im}\zeta)^2\bigr)}
\le\re^{\varepsilon w^2},
\end{equation*}
which immediately yields \eqref{eq:qual-decay} and verifies \ref{A3}. The same estimate also controls $\mathfrak N_0$, and
\begin{equation*}
\|\vartheta_\varepsilon\|_{L^1(\mathbb R)}\le\|\vartheta\|_{L^1(\mathbb R)}.
\end{equation*}

The remaining arguments rely on the following uniform convergence
\begin{equation*}
\sup_{\Omw}|\vartheta_\varepsilon-\vartheta|\to 0.
\end{equation*}
It follows that $\varphi_\ell^\varepsilon$, $\varphi_r^\varepsilon$, and $1-\vartheta_\varepsilon$ converge uniformly to $\varphi_\ell$, $\varphi_r$, and $1-\vartheta$, respectively.

The conditions in \ref{A4} are stable under small uniform perturbations. As $|\operatorname{Re}\lambda|\to\infty$, $\varphi_\ell\to 1$, so $|\varphi_\ell|$ is bounded away from zero on $\Omw$. In the first case of \ref{A4}, the closure of $\varphi_\ell(\Omw)$ is compact and maintains a positive distance from $(-\infty,0]$. In the second case, $\ln\varphi_\ell\to 0$ at both ends of the strip. At $+\infty$, this follows from \ref{A5}, as explained in \cref{subsec:notation}. Thus,
\begin{equation*}
\sup|\operatorname{Im}\ln\varphi_\ell|<2\pi.
\end{equation*}
The same property holds for $\ln\varphi_\ell^\varepsilon$, which is uniformly close to $\ln\varphi_\ell$.

The same argument applies to $\varphi_r$ and $1-\vartheta$ on the right half-strip. The difference $\ln\varphi_\ell^\varepsilon-\ln\varphi_\ell$ is continuous, tends to $0$ at $-\infty$, and has exponential $\varphi_\ell^\varepsilon/\varphi_\ell$ uniformly close to $1$. Hence the difference itself is uniformly small. This establishes the convergence of $L_\ell^\varepsilon$, while $L_r^\varepsilon$ is treated similarly, now approaching $+\infty$.

Therefore, $\Lambda$, $\varkappa_\varphi$, and $\varkappa_1$ undergo only small variations, and $\tau^\varepsilon\to\tau$ uniformly on $[\lambda_0,\infty)$. As in the proof of \cref{lem:translation},
\begin{equation*}
\sup_{\lambda\ge\lambda_0}|\operatorname{Re}\tau(\lambda)|<\tfrac12.
\end{equation*}
Thus \ref{A5} holds for sufficiently small $\varepsilon$, with a margin independent of $\varepsilon$. The required bound on $\tau'$ in \eqref{eq:eps-choice} then follows from $\Lambda$ via Cauchy's estimate.

\end{proof}

\subsection{Convergence of the constant under regularisation}
We use the first condition in \eqref{eq:A3} by means of the following observation, namely that the local majorant $M$ is integrable and remains integrable when multiplied by a logarithmic weight.

\begin{lemma}\label{lem:M}
Let $\widetilde M(\lambda)=\sup_{|t-\lambda|\le 1}M(t)$. Then $\widetilde M\le\mathfrak N_0$, and
\begin{equation*}
\int_{\mathbb R}\widetilde M(\lambda)\ln(2+|\lambda|)\,\rd\lambda
\le C\sup_{|y|\le w}\int_{\mathbb R}|\vartheta(t+\ri y)|\ln(2+|t|)\,\rd t,
\end{equation*}
where $C$ depends only on $w$ and $\delta_0$.
\end{lemma}

\begin{proof}
The function $|\vartheta|$ is subharmonic, so
\begin{equation*}
|\vartheta(\zeta)|\le\frac1{\pi r_0^2}\int_{D(\zeta,r_0)}|\vartheta|\,\rd A.
\end{equation*}
Points $\zeta$ contributing to $\widetilde M(\lambda)$ satisfy
$|\operatorname{Re}\zeta-\lambda|\le 1+r_0$ and
$|\operatorname{Im}\zeta|\le r_0$. The corresponding disks $D(\zeta,r_0)$ are all contained in the rectangle
\begin{equation*}
R_\lambda=\{\,|\operatorname{Re}\zeta-\lambda|\le 1+2r_0,\ |\operatorname{Im}\zeta|\le 2r_0\,\}
\end{equation*}
inside $\Omw$. This gives
\begin{equation*}
\widetilde M(\lambda)\le\frac1{\pi r_0^2}\int_{R_\lambda}|\vartheta|\,\rd A.
\end{equation*}
Multiply by $\ln(2+|\lambda|)$, integrate with respect to $\lambda$, and apply Fubini's theorem. The lemma is proven.

\end{proof}

\begin{lemma}\label{lem:A-eps}
As $\varepsilon\downarrow0$, for every $x$, we have
\begin{equation}\label{aAtau}
a_\varepsilon(x)\to a(x), \quad \tau^\varepsilon(\lambda_0)\to\tau_0, \quad A_\varepsilon(\lambda_0)\to A(\lambda_0).
\end{equation}
\end{lemma}

\begin{proof}
By \cref{lem:reg} and Cauchy estimates, $L^\varepsilon$ and its first two derivatives converge locally uniformly on $\mathbb R\setminus\{\lambda_0\}$. If $\vartheta\sin^2\pi\nu$ vanishes identically, the formulas reduce by continuity to the trivial determinant and unit amplitude. Otherwise, away from its discrete zero set, all integrands converge pointwise for the single integrals. It remains to construct dominating functions independent of $\varepsilon$.

On $\mathbb R$,
\begin{equation*}
|L^\varepsilon|\le C\vartheta_\varepsilon\le C\vartheta,
\end{equation*}
where $C$ may be taken as a uniform constant independent of $\varepsilon$ by \cref{lem:reg}. Hence
\begin{equation*}
\bigl|L^\varepsilon(\lambda|\lambda_0)\bigl(\ri xu'(\lambda)+g'(\lambda)\bigr)\bigr|
\le C\vartheta(\lambda)\bigl(x|u'(\lambda)|+\mathfrak n\bigr),
\end{equation*}
which is integrable by \ref{A3}, so $a_\varepsilon(x)\to a(x)$. Using \eqref{eq:L-derivs} for $\vartheta_\varepsilon$ together with \eqref{eq:M-eps},
\begin{equation*}
|(L^\varepsilon)^{(j)}(\lambda|\lambda_0)|\le C\,M(\lambda),
\quad j=0,1,2,\ \lambda\ne\lambda_0.
\end{equation*}
The integrand for $\ln\kappa_\varepsilon(\lambda_0)$ is therefore dominated by $M(\lambda)\,|\ln|\lambda-\lambda_0||$, which is integrable by \cref{lem:M}. Applying \eqref{eq:integrand-bound} to $\vartheta_\varepsilon$ gives the dominating function $CM$ for the single integral. For $\mathcal E[L^\varepsilon(\cdot|\lambda_0)]$, the argument of \cref{lem:A-limit} carries over: when $|\lambda-\mu|\ge 1$, the integrand is dominated by $CM(\lambda)M(\mu)$; when $|\lambda-\mu|<1$ and $\lambda,\mu$ lie on the same side of $\lambda_0$, by $C\widetilde M(\lambda)^2$; on the remaining part of the strip $\{|\lambda-\mu|<1\}$, by
$C\widetilde M(\lambda_0)^2|\lambda-\mu|^{-1}$. All three dominating functions are integrable by \cref{lem:M}.

The dominated convergence theorem now applies to each integral in \eqref{eq:A}. The remaining factors $G(1+\tau_0)$, $(2\pi)^{-\tau_0/2}$, $(\ri u_0'')^{-\tau_0^2/2}$, and $\kappa^{\tau_0}$ are continuous with respect to $\tau_0$ and $\kappa$.

In summary, \eqref{aAtau} holds.

\end{proof}

\subsection{Proof of \texorpdfstring{\cref{thm:main}}{Theorem 1.2}}
Let $0<\varepsilon\le\varepsilon_1$. By \cref{lem:reg}, \cref{thm:constant} applies to the data $(u,\nu,g,\vartheta_\varepsilon)$, and its constants $K$, $x_0$ may be chosen independent of $\varepsilon$. Enlarge $x_0$ so that
\begin{equation*}
K\ln^2 x/x\le \tfrac12
\end{equation*}
for all $x\ge x_0$. Since $|\re^\delta-1|\le 2|\delta|$ whenever $|\delta|\le \tfrac12$, we obtain
\begin{equation*}
\det(I+V_\varepsilon)=A_\varepsilon(\lambda_0)\,x^{-(\tau_0^\varepsilon)^2/2}\,\re^{a_\varepsilon(x)}\bigl(1+r_\varepsilon(x)\bigr),
\end{equation*}
where
\begin{equation*}
|r_\varepsilon(x)|\le 2K\,\frac{\ln^2 x}{x}, \quad x\ge x_0.
\end{equation*}
Fix such an $x$ and let $\varepsilon\downarrow0$. The left-hand side converges to $\det(I+V)$ with the help of \cref{lem:Fredholm}. By \cref{lem:A-eps}, the prefactor converges to
\begin{equation*}
A(\lambda_0)\,x^{-\tau_0^2/2}\re^{a(x)},
\end{equation*}
and this limit is nonzero. Indeed, since $\operatorname{Re}(1+\tau_0)>\tfrac12$, we have $G(1+\tau_0)\ne0$. It follows that $r_\varepsilon(x)$ has a limit $r(x)$ satisfying
\begin{equation*}
|r(x)|\le 2K\ln^2 x/x,
\end{equation*}
and
\begin{equation*}
\det(I+V)=A(\lambda_0)\,x^{-\tau_0^2/2}\,\re^{a(x)}\bigl(1+r(x)\bigr).
\end{equation*}
This is exactly \eqref{eq:GKM-thm}. The constant in the remainder depends only on $\mathfrak D$.

% ====================================================================
\section{The propagator of the impenetrable electron gas}\label{sec:gas}
% ====================================================================
In this subsection, we apply the above theory to a concrete example, namely the particle propagator in the one-dimensional impenetrable electron gas, and establish its rigorous long-time, large-distance asymptotic behavior in the spacelike region (with $k_0=x/(2t)$ fixed and $t\to\infty$).

\subsection{The determinant representation}
Throughout, $x$ and $t$ denote the physical variables, while $\beta$, $h$, $\lambda_0$, $\hat t$, $\gamma$, $\vartheta$, $\varphi_\pm$, and $\Omega_z$ are defined as in \cref{sec:intro}. We set
\begin{equation}\label{eq:gas-resc}
\hat x=4\lambda_0\hat t=\sqrt T\,x,\quad
e(\lambda)=\re^{\ri\hat t(\lambda^2-2\lambda_0\lambda)},\quad
e^{-2}(\lambda)=\re^{2\ri\lambda_0^2\hat t}\re^{-2\ri\hat t(\lambda-\lambda_0)^2}.
\end{equation}
In these variables, the representation due to Izergin, Pronko, G\"ohmann, and Korepin \cite{IP98,GIKP98,GIK98} takes the following form. For $\eta\in(-\pi,\pi)$, let
\begin{gather*}
\mathsf E(\lambda)=\mathrm{p.v.}\int_{\mathbb R}\frac{e^{-2}(\mu)}{\pi(\mu-\lambda)}\,\rd\mu,\quad
e_-=\sqrt{\vartheta/\pi}\;e,\quad
e_+=\frac12\sqrt{\vartheta/\pi}\,\Bigl[(1-\cos\eta)\,e\,\mathsf E+\frac{\sin\eta}{e}\Bigr],\\
\widehat V(\lambda,\mu)=\frac{e_+(\lambda)e_-(\mu)-e_+(\mu)e_-(\lambda)}{\lambda-\mu},\quad
B_{++}=\int_{\mathbb R} e_+\,(I+\widehat V)^{-1}e_+\,\rd\lambda,\\
b_{++}=B_{++}-\frac{1-\cos\eta}{2\pi}\int_{\mathbb R} e^{-2}\,\rd\mu.
\end{gather*}
Then
\begin{equation}\label{eq:GIK}
G^+(x,t)=-\sqrt T\,\frac{\re^{2\ri\hat t(\beta-h-\ln(2\cosh h))}}{2\pi}\int_{-\pi}^{\pi}\frac{f_\gamma(\re^{\ri\eta})}{1-\cos\eta}\,b_{++}\det(I+\widehat V)\,\rd\eta,
\end{equation}
where $f_\gamma$ is as defined in \cref{sec:intro}. The integrand has a removable singularity at $\eta=0$. We recast \eqref{eq:GIK} as a contour integral of a holomorphic function of $z=\re^{\ri\eta}$.

\begin{lemma}\label{lem:gas-C}
For $\lambda\in\mathbb R$,
\begin{equation*}
\mathsf E(\lambda)=\ri\,e^{-2}(\lambda)\operatorname{erf}\bigl(\sqrt{2\hat t}\,\re^{3\pi\ri/4}(\lambda-\lambda_0)\bigr),\quad
C_-(\lambda)=-\frac12\,e^{-2}(\lambda)\operatorname{erfc}\bigl(\sqrt{2\hat t}\,\re^{3\pi\ri/4}(\lambda-\lambda_0)\bigr),
\end{equation*}
where $C_-$ denotes the lower boundary value from \eqref{eq:GKM-e} associated with the phase $u$ defined in \eqref{eq:gas-data} below.
\end{lemma}

\begin{proof}
Set
\begin{equation*}
\sigma=\lambda-\lambda_0, \quad H(\sigma)=e^{2}(\lambda)\mathsf E(\lambda).
\end{equation*}
The change of variable $\mu=\lambda+r$ yields
\begin{equation*}
H(\sigma)=\mathrm{p.v.}\int_{\mathbb R}\re^{-2\ri\hat t(r^2+2\sigma r)}\,\frac{\rd r}{\pi r},\quad
H'(\sigma)=-\frac{4\ri\hat t}{\pi}\int_{\mathbb R}\re^{-2\ri\hat t(r^2+2\sigma r)}\,\rd r
=-\frac{2\sqrt{2\hat t}\,\re^{\ri\pi/4}}{\sqrt{\pi}}\,\re^{2\ri\hat t\sigma^2},
\end{equation*}
by evaluation of the Fresnel integral. The function $H$ is odd, so $H(0)=0$. Thus $\ri\operatorname{erf}(\sqrt{2\hat t}\,\re^{3\pi\ri/4}\sigma)$ shares the same derivative and vanishes at $0$, which identifies $\mathsf E$. By the Sokhotski–Plemelj formula,
\begin{equation*}
C_-=-\frac12 e^{-2}+\frac1{2\pi\ri}\,\mathrm{p.v.}\int_{\mathbb R}\frac{e^{-2}(\mu)}{\mu-\lambda}\,\rd\mu
=-\frac12 e^{-2}+\frac{\mathsf E}{2\ri}, \quad 1-\operatorname{erf}=\operatorname{erfc}.
\end{equation*}
\end{proof}

In particular, $|C_-|\le c_0$ on $\mathbb R$, where $c_0$ is some absolute constant. This holds because $\operatorname{erfc}$ is bounded on the line $\re^{3\pi\ri/4}\mathbb R$, and $|e^{-2}|=1$ on $\mathbb R$. For $z\in\mathbb C\setminus\{0\}$, define
\begin{gather*}
Q_z=\bigl(1-z^{-1}\bigr)eC_-+e^{-1},\quad
P_z(\lambda,\mu)=-\frac z{2\pi}\,\vartheta(\mu)Q_z(\lambda)Q_z(\mu),\\
V_z(\lambda,\mu)=\frac{(z-1)\vartheta(\mu)}{2\pi\ri}\,\frac{Q_z(\lambda)e(\mu)-e(\lambda)Q_z(\mu)}{\lambda-\mu},
\end{gather*}
and set
\begin{equation}\label{eq:gas-minor-def}
\mathcal M(z)=\Bigl[\int_{\mathbb R} e^{-2}(\mu)\,\frac{\rd\mu}{2\pi}+\partial_\epsilon\Bigr]\det\bigl(I+V_z+\epsilon P_z\bigr)\Big|_{\epsilon=0},\quad
\int_{\mathbb R} e^{-2}\,\frac{\rd\mu}{2\pi}=\frac{\re^{2\ri\lambda_0^2\hat t-\ri\pi/4}}{2\sqrt{2\pi\hat t}}.
\end{equation}

\begin{proposition}\label{prop:gas-rep}
The function $\mathcal M$ is holomorphic on $\mathbb C\setminus\{0\}$. Moreover,
\begin{equation}\label{eq:gas-rep}
G^+(x,t)=\sqrt T\,\frac{\re^{2\ri\hat t(\beta-h-\ln(2\cosh h))}}{2\pi\ri}\oint_{|z|=1}f_\gamma(z)\,\mathcal M(z)\,\frac{\rd z}{z}.
\end{equation}
The integrand is holomorphic on $\mathbb C\setminus\{0,\gamma,\gamma^{-1}\}$.
\end{proposition}

\begin{proof}
The dependence of these kernels on $z$ occurs only through $z-1$, $(z-1)(1-z^{-1})$, and $z(1-z^{-1})^j$ for $j\le 2$. Hence every term in the Fredholm series for $\det(I+V_z+\epsilon P_z)$ is a polynomial in $z$, $z^{-1}$, and $\epsilon$. By \cref{lem:gas-C}, the difference quotients of $C_-$ and $e^{-2}$ are bounded by $C_{\hat t}(1+|\lambda|+|\mu|)$. Accordingly, for $z$ in a compact subset of $\mathbb C\setminus\{0\}$ and $|\epsilon|\le 1$, we have
\begin{equation*}
|V_z(\lambda,\mu)+\epsilon P_z(\lambda,\mu)|\le C(1+|\lambda|)\,\vartheta(\mu)(1+|\mu|).
\end{equation*}
Hadamard's inequality together with the Gaussian decay of $\vartheta$ yields locally uniform convergence of the Fredholm series. This proves the holomorphy of $\mathcal M$. When $z=\re^{\ri\eta}$,
\begin{equation*}
1-\cos\eta=-\frac{(z-1)^2}{2z},\quad
\sin\eta=\frac{z^2-1}{2\ri z}.
\end{equation*}
By \cref{lem:gas-C},
\begin{equation*}
\mathsf E=2\ri C_-+\ri e^{-2}.
\end{equation*}
It follows that
\begin{equation*}
e_-=\sqrt{\vartheta/\pi}\,e,\quad
e_+=-\frac{\ri}{2}(z-1)\sqrt{\vartheta/\pi}\,Q_z.
\end{equation*}
Hence
\begin{equation*}
\widehat V=\vartheta^{1/2}V_z\vartheta^{-1/2},\quad
\det(I+\widehat V)=\det(I+V_z).
\end{equation*}
First assume $\det(I+V_z)\ne0$. Then,
\begin{equation*}
B_{++}
=-\frac{(z-1)^2}{4\pi}\int_{\mathbb R}\vartheta Q_z(I+V_z)^{-1}Q_z\,\rd\lambda
=-(1-\cos\eta)\operatorname{tr}\bigl((I+V_z)^{-1}P_z\bigr),
\end{equation*}
and
\begin{equation*}
\partial_\epsilon\det(I+V_z+\epsilon P_z)\Big|_{\epsilon=0}
=\det(I+V_z)\operatorname{tr}\bigl((I+V_z)^{-1}P_z\bigr).
\end{equation*}
Thus, for $\eta\neq 0$,
\begin{equation*}
\mathcal M(\re^{\ri\eta})
=-\frac{b_{++}\det(I+\widehat V)}{1-\cos\eta}.
\end{equation*}
As $V_1=0$, the holomorphic determinant is not identically zero. At its isolated zeros we interpret the product involving the
resolvent by the Fredholm minor in \eqref{eq:gas-minor-def}. The identity then extends by continuity. The change of variable $\rd\eta=\rd z/(\ri z)$ then transforms \eqref{eq:GIK} into \eqref{eq:gas-rep}. The function $f_\gamma$ is rational and has simple poles at $\gamma^{\pm1}$.

\end{proof}

\subsection{The Fredholm minor and its hypotheses for every \texorpdfstring{$\beta$}{beta}}
For $z\in\mathbb C\setminus\{0\}$, we take the data
\begin{equation}\label{eq:gas-data}
u(\lambda)=\lambda-\frac{\lambda^2}{2\lambda_0},\quad g=0,\quad \re^{2\pi\ri\nu}=z,
\end{equation}
and $\vartheta$ as in \cref{sec:intro}. Then,
\begin{equation*}
\hat x u/2=-\hat t(\lambda^2-2\lambda_0\lambda).
\end{equation*}
It follows that $e=\re^{-\ri\hat x u/2}$ coincides with the function in \eqref{eq:gas-resc}. In addition,
\begin{equation*}
\sin^2(\pi\nu)=-\frac{(z-1)^2}{4z},\quad\frac1{\re^{-2\pi\ri\nu}-1}=-\frac z{z-1},\quad
\sin^2(\pi\nu)\,E=\frac{z-1}{4}\,Q_z,
\end{equation*}
where $E$ is defined in \eqref{eq:GKM-e}. Accordingly, the kernel \eqref{eq:GKM-kernel} constructed from
\eqref{eq:gas-data}, with $\hat x$ replacing $x$, equals $V_z$. We also have
\begin{equation*}
P_z(\lambda,\mu)=\frac2\pi\vartheta(\mu)\sin^2(\pi\nu)E(\lambda)E(\mu).
\end{equation*}

For this choice of data, we have $\varphi_\ell=\varphi_+$ and $\varphi_r=\varphi_-$. Thus the quantities from \cref{subsec:notation} reduce to the functions $L(\lambda;z)$, $\tau_0(z)$, and $\kappa(z)$ introduced in \cref{sec:intro}. The double integral in \eqref{eq:A} becomes $E_2(z)$. Since
\begin{equation*}
\hat x u'(\lambda)=4\hat t(\lambda_0-\lambda),
\end{equation*}
the exponent in \eqref{eq:GKM-thm} satisfies
\begin{equation}\label{eq:gas-S}
-\ri\hat x\int_{\mathbb R} L(\lambda;z)\,u'(\lambda)\,\rd\lambda=\hat t\,S(z),
\end{equation}
where $S$ is taken from \eqref{eq:gas-S-intro}.

\begin{lemma}\label{lem:gas-data}
Let $\beta\in\mathbb R$ and $\lambda_0>0$, and let $K\subset\Omega_z$ be compact. Then there exist $w,\delta_0>0$ such that for every $z\in K$, the data \eqref{eq:gas-data} satisfy \ref{A1}-\ref{A5} and \eqref{eq:qual-decay} with the local choices of $\nu$ specified below. All upper bounds and lower margins in \eqref{eq:data-norms} can be chosen uniformly on $K$.

\end{lemma}

\begin{proof}
Since $\min\{1,d\}(1+d)\le 2d$, condition \eqref{eq:A1} holds with $c_u=1/(2\lambda_0)$ and $\eta=1$. Furthermore, as $u'$ vanishes only at $\lambda_0$,
\begin{equation*}
u''=-1/\lambda_0,\quad k=1,
\end{equation*}
so \ref{A1} is satisfied for every $w\le 1$. For \ref{A2}, cover $K$ by finitely many disks whose closures are contained in $\Omega_z$, and choose a logarithm on a neighbourhood of each closure. Then
\begin{equation*}
\nu=\frac{\log z}{2\pi\ri}
\end{equation*}
is bounded on each disk and constant in $\lambda$. On overlaps, integer shifts change both generators by the same sign, while the kernel, jump, and minor remain unchanged.

The poles of $\vartheta$ satisfy $\lambda^2=\beta+(2j+1)\pi\ri$ for $j\in\mathbb Z$. Their minimum distance to $\mathbb R$ is
\begin{equation*}
d_\beta=\operatorname{Im}\sqrt{\beta+\ri\pi}>0.
\end{equation*}
If $w<d_\beta$, then $\vartheta$ is holomorphic near $\Omw$ and decays like a Gaussian there. This yields \ref{A3} and \eqref{eq:qual-decay}.

For \ref{A4} and \ref{A5}, we first consider the real axis. On this set,
\begin{equation*}
\varphi_+(\lambda;z)=\bigl(1-\vartheta(\lambda)\bigr)+\vartheta(\lambda)z,\quad
\varphi_-(\lambda;z)=\bigl(1-\vartheta(\lambda)\bigr)+\vartheta(\lambda)z^{-1},\quad 0<\vartheta<1.
\end{equation*}
When $z\notin(-\infty,0]$, both values lie on the segments $[1,z^{\pm1}]$ and hence avoid $(-\infty,0]$. Suppose that $z=-r$ belongs to the interval
\begin{equation*}
\re^{\beta-\lambda_0^2}<r<\re^{-\beta}.
\end{equation*}
Then
\begin{equation*}
\varphi_+(\lambda;z)\ge 1-\vartheta(0)(1+r)>0\quad (\lambda\in\mathbb R),
\end{equation*}
and
\begin{equation*}
\varphi_-(\lambda;z)\ge 1-\vartheta(\lambda_0)(1+r^{-1})>0\quad (\lambda\ge\lambda_0),
\end{equation*}
because
\begin{equation*}
\vartheta(0)^{-1}-1=\re^{-\beta},\quad \vartheta(\lambda_0)^{-1}-1=\re^{\lambda_0^2-\beta}.
\end{equation*}
It follows that the closures of $\varphi_+(\mathbb R;z)$ and $\varphi_-([\lambda_0,\infty);z)$ in $\mathbb C\setminus(-\infty,0]$ are compact. These closures depend continuously on $z\in K$, and both functions tend uniformly to $1$ at infinity in the strip. After reducing $w$ and choosing $\delta_0$ sufficiently small, $\varphi_+(\Omw;z)$ remains separated from $(-\infty,0]$, and $\varphi_-$ also stays away from $(-\infty,0]$ on
\begin{equation*}
\Omw\cap\{\operatorname{Re}\lambda\ge\lambda_0-\delta_0\}.
\end{equation*}
This holds uniformly in $z\in K$. The function
\begin{equation*}
1-\vartheta=\re^{\lambda^2-\beta}\vartheta
\end{equation*}
has no zeros at all. This verifies \ref{A4} in its first form.

The logarithms appearing in \eqref{eq:Llr} may now be taken as principal branches. Thus
\begin{equation*}
\operatorname{Re}\tau(\lambda;z)=-\frac1{2\pi}\Bigl(\arg\varphi_+(\lambda;z)+\arg\varphi_-(\lambda;z)\Bigr),\quad\lambda\ge\lambda_0.
\end{equation*}
If $z\notin(-\infty,0]$, then these two arguments have opposite signs, and their moduli are bounded by $|\arg z|$. Hence
\begin{equation*}
|\operatorname{Re}\tau|<\tfrac12.
\end{equation*}
Inside the gap, both $\varphi_\pm$ are positive, so
\begin{equation*}
\operatorname{Re}\tau=0.
\end{equation*}
The quantity $\operatorname{Re}\tau$ is continuous on $[\lambda_0,\infty)\times K$, and it tends to $0$ as $\lambda\to\infty$, uniformly in $z$. Therefore its maximum modulus is strictly less than $\tfrac12$, which yields \ref{A5}. The uniform tail bounds and compactness on the remaining interval give common margins. For $\nu$ take the maximum over the finite cover above.

\end{proof}

\begin{lemma}\label{lem:gas-minor-chi}
Suppose $\det(I+V_z)\neq 0$. Let $\widetilde\chi$ be as in \cref{lem:chit-dyn}. As $\lambda\to\infty$ along the set $|\operatorname{Im}\lambda|\ge w/2$,
\begin{equation*}
\mathcal M(z)=\ri\,\det(I+V_z)\lim_{\lambda\to\infty}\lambda\,\widetilde\chi_{12}(\lambda).
\end{equation*}
\end{lemma}

\begin{proof}
From definition \eqref{eq:gas-minor-def}, we obtain
\begin{equation*}
\mathcal M(z)=\det(I+V_z)\bigl[\int_{\mathbb R} e^{-2}\,\rd\mu/2\pi+\operatorname{tr}\big((I+V_z)^{-1}P_z\big)\bigr].
\end{equation*}
Set
\begin{equation*}
F_L=(I+V_z)^{-1}E_L, \quad F_R=(I+V_z^{\mathsf T})^{-1}E_R.
\end{equation*}
Because $\nu$ is constant,
\begin{equation*}
(F_L)_2=\sin(\pi\nu)(I+V_z)^{-1}E, \quad (E_R)_1=4\vartheta\sin(\pi\nu)E/(2\pi\ri).
\end{equation*}
It follows that
\begin{equation*}
\operatorname{tr}\bigl((I+V_z)^{-1}P_z\bigr)=\frac2\pi\sin^2(\pi\nu)\int_{\mathbb R}\vartheta E\,(I+V_z)^{-1}E\,\rd\lambda
=\ri\int_{\mathbb R}(E_R)_1(F_L)_2\,\rd\lambda.
\end{equation*}
From the representation
\begin{equation*}
\chi=I-\int F_R E_L^{\mathsf T}(\mu-\lambda)^{-1}\rd\mu.
\end{equation*}
we obtain
\begin{equation*}
\lambda(\chi-I)\to\int F_R E_L^{\mathsf T}, \quad \int(F_R)_1(E_L)_2=\int(E_R)_1(F_L)_2.
\end{equation*}
Finally,
\begin{equation*}
\widetilde\chi_{12}=\chi_{12}-\chi_{11}\mathcal C, \quad \lambda\,\mathcal C(\lambda)\to -(2\pi\ri)^{-1}\int_{\mathbb R} e^{-2}\,\rd\mu.
\end{equation*}
\end{proof}

\begin{proposition}\label{prop:gas-minor}
Let $\beta\in\mathbb R$ and $\lambda_0>0$, and let $K\subset\Omega_z$ be compact. As $\hat t\to\infty$, the following expansion holds uniformly for $z\in K$
\begin{equation}\label{eq:gas-minor}
\mathcal M(z)=\re^{2\ri\lambda_0^2\hat t}\,(4\hat t)^{-(1-\tau_0(z))^2/2}\,\mathcal K(z)\,\re^{\hat t S(z)}\Bigl(1+\mathcal O\Bigl(\frac{\ln^2\hat t}{\hat t}\Bigr)\Bigr),
\end{equation}
where $\mathcal K(z)$ is defined in \eqref{eq:gas-K}.

\end{proposition}

\begin{proof}
According to \cref{lem:gas-data}, \cref{thm:constant} applies for each $z\in K$, with constants depending only on $\mathfrak D$. By \eqref{eq:gas-S}, the exponent is
\begin{equation*}
a(\hat x)=\hat t S(z).
\end{equation*}
Hence
\begin{gather}
\det(I+V_z)=A(\lambda_0;z)\,\hat x^{-\tau_0^2/2}\,\re^{\hat t S(z)}
\Bigl(1+\mathcal O\Bigl(\frac{\ln^2\hat t}{\hat t}\Bigr)\Bigr),\label{eq:gas-det}\\
A(\lambda_0;z)=\frac{G(1+\tau_0)}{(2\pi)^{\tau_0/2}}
\Bigl(-\frac\ri{\lambda_0}\Bigr)^{-\tau_0^2/2}\kappa^{\tau_0}\,\re^{E_1+E_2},\notag
\end{gather}
uniformly in $z\in K$.

For large $|\lambda|$ away from the lenses,
\begin{equation*}
\widetilde\chi=\Xi\alpha^{-\sigma_3}=\Pi\alpha^{-\sigma_3},
\quad \alpha\to1,
\end{equation*}
so that
\begin{equation*}
\lim\lambda\widetilde\chi_{12}
=\lim\lambda\Pi_{12}
=\hat{c}\lim\lambda\widehat\Pi_{12},
\end{equation*}
with
\begin{equation*}
\hat{c}=\re^{\ri\hat x u_0}\hat x^{\tau_0(z)},
\quad
u_0=u(\lambda_0)=\lambda_0/2.
\end{equation*}
By \cref{prop:Pi} and \eqref{eq:Pi-inf}, $\widehat\Pi_2$ and $\widehat\Pi_4$ are diagonal,
\begin{equation*}
\widehat\Pi_3=\mathcal O(\hat x^{-3/2}\ln^2\hat x),
\end{equation*}
and
\begin{equation*}
\lim_{\lambda\to\infty}\lambda\widehat\Pi_{12}(\lambda)
=\frac{p_{12}(\tau_0,m_0(\lambda_0))}{\sqrt{\hat x}\,\hat\omega(\lambda_0)}
\Bigl(1+\mathcal O\Bigl(\frac{\ln^2\hat t}{\hat t}\Bigr)\Bigr),
\end{equation*}
since $r(\lambda_0)=1$ and $p_{12}$ does not vanish on $K$. Here
\begin{equation*}
\hat\omega(\lambda_0)=(2\lambda_0)^{-1/2},
\end{equation*}
so
\begin{equation*}
\sqrt{\hat x}\,\hat\omega(\lambda_0)=\sqrt{2\hat t},
\end{equation*}
and
\begin{equation*}
m_0(\lambda_0)=(1-\vartheta(\lambda_0))\kappa^{-2}(2\lambda_0)^{-\tau_0}.
\end{equation*}
Using the relations
\begin{equation*}
mn=\re^{-2\pi\ri\tau_0}-1,
\quad
-4\vartheta\sin^2(\pi\nu)=\vartheta(z-1)^2/z,
\end{equation*}
we obtain
\begin{equation*}
p_{12}\bigl(\tau_0,m_0(\lambda_0)\bigr)
=\frac{\sqrt\pi\,2^{\tau_0}\re^{3\pi\ri/4}\re^{-\pi\ri\tau_0/2}}
{n_0\,\Gamma(\tau_0)},\quad
n_0=\frac{\vartheta(\lambda_0)(z-1)^2}{z}\,\kappa^2(2\lambda_0)^{\tau_0}.
\end{equation*}

Since
\begin{equation*}
\hat x^{\tau_0}(2\lambda_0)^{-\tau_0}=(2\hat t)^{\tau_0},\quad
\re^{\ri\hat x u_0}=\re^{2\ri\lambda_0^2\hat t},\quad
\ri\,\re^{3\pi\ri/4}\sqrt{2\pi}=-\sqrt{2\pi}\,\re^{\ri\pi/4},
\end{equation*}
it follows from \cref{lem:gas-minor-chi} that
\begin{equation*}
\mathcal M(z)=-\sqrt{2\pi}\,\re^{\ri\pi/4}\,\frac{z\,\re^{2\ri\lambda_0^2\hat t}\re^{-\pi\ri\tau_0/2}}{\vartheta(\lambda_0)(z-1)^2\kappa^2\,\Gamma(\tau_0)}\,(4\hat t)^{\tau_0-1/2}\det(I+V_z)\Bigl(1+\mathcal O\Bigl(\frac{\ln^2\hat t}{\hat t}\Bigr)\Bigr).
\end{equation*}
Substitute \eqref{eq:gas-det} to obtain \eqref{eq:gas-minor}. Both sides are continuous at $z=1$. Moreover, the singularity of $\mathcal K$ is removable because $G(\tau_0)/(z-1)^2$ has a finite limit there.

\end{proof}

\subsection{The descent contour of the spin integral}
For $b\in\mathbb R$, define
\begin{equation*}
\ell_b(\lambda)=\ln\bigl(1+\re^{b-\lambda^2}\bigr),\quad
\vartheta_b(\lambda)=\partial_b\ell_b(\lambda)=\frac1{1+\re^{\lambda^2-b}},\quad
\partial_b\vartheta_b=\vartheta_b(1-\vartheta_b),
\end{equation*}
so that $\vartheta=\vartheta_\beta$. For real $u$,
\begin{equation*}
\varphi_\pm(\lambda;\re^{u})=\frac{1+\re^{\beta\pm u-\lambda^2}}{1+\re^{\beta-\lambda^2}},
\end{equation*}
which implies that $\widetilde S(u)=S(\re^u)$ is real, and
\begin{gather}
\widetilde S'(u)=\frac2\pi\Bigl[\int_{-\infty}^{\lambda_0}(\lambda_0-\lambda)\,\vartheta_{\beta+u}\,\rd\lambda
-\int_{\lambda_0}^\infty(\lambda-\lambda_0)\,\vartheta_{\beta-u}\,\rd\lambda\Bigr],\label{eq:gas-Sprime}\\
\widetilde S''(u)=\frac2\pi\Bigl[\int_{-\infty}^{\lambda_0}(\lambda_0-\lambda)\,\vartheta_{\beta+u}(1-\vartheta_{\beta+u})\,\rd\lambda
+\int_{\lambda_0}^\infty(\lambda-\lambda_0)\,\vartheta_{\beta-u}(1-\vartheta_{\beta-u})\,\rd\lambda\Bigr].\notag
\end{gather}
Hence $\widetilde S''>0$. As $u\to+\infty$,
\begin{equation*}
\vartheta_{\beta+u}\to 1,\quad \vartheta_{\beta-u}\to 0,
\end{equation*}
and the convergence is locally uniform, so
\begin{equation*}
\widetilde S'(u)\to+\infty.
\end{equation*}
Similarly, $\widetilde S'(u)\to-\infty$ as $u\to-\infty$, and therefore $\widetilde S$ has a unique critical point $\us$. Since $\vartheta$ is even,
\begin{equation*}
\widetilde S'(0)=\frac{2\lambda_0}{\pi}\int_{\mathbb R}\vartheta\,\rd\lambda>0,
\end{equation*}
which gives $\us<0$ and $\zs=\re^{\us}\in(0,1)$. From the relation
\begin{equation*}
\widetilde S'(u)=\re^u S'(\re^u),
\end{equation*}
we also obtain
\begin{equation*}
S'(\zs)=0,\quad \zs^2 S''(\zs)=\widetilde S''(\us)>0.
\end{equation*}

For $z\in\C\setminus(-\infty,0]$, write
\begin{equation*}
z=\re^{a+\ri\alpha},\quad |\alpha|<\pi.
\end{equation*}
Define
\begin{equation*}
w_1=\re^{\beta+a-\lambda^2},\quad w_2=\re^{\beta-a-\lambda^2},\quad
D_j=1+2w_j\cos\alpha+w_j^2.
\end{equation*}
Then
\begin{equation*}
|1+w_1\re^{\ri\alpha}|^2=D_1,\quad
|1+w_2\re^{-\ri\alpha}|^2=D_2,
\end{equation*}
and
\begin{equation}\label{eq:gas-ReS}
\operatorname{Re}S(\re^{a+\ri\alpha})
=\frac{2}{\pi}\biggl[\int_{-\infty}^{\lambda_0}(\lambda_0-\lambda)\biggl(\frac12\ln D_1-\ell_\beta\biggr)\rd\lambda
+\int_{\lambda_0}^\infty(\lambda-\lambda_0)\biggl(\frac12\ln D_2-\ell_\beta\biggr)\rd\lambda\biggr].
\end{equation}

\begin{lemma}\label{lem:ustar}
If $\Delta>0$, then $\us<-\beta$.
\end{lemma}

\begin{proof}
Since $\widetilde S'$ is increasing, it suffices to verify that $\widetilde S'(-\beta)>0$. At $u=-\beta$, the left weight in \eqref{eq:gas-Sprime} becomes
\begin{equation*}
\vartheta_0(\lambda)=(1+\re^{\lambda^2})^{-1},
\end{equation*}
and the integrand is positive. Restricting to $\lambda\le 0$, we obtain
\begin{equation*}
\int_{-\infty}^{\lambda_0}(\lambda_0-\lambda)\vartheta_0\,\rd\lambda
>\lambda_0\int_0^\infty\vartheta_0\,\rd\lambda
+\int_0^\infty\frac{\lambda\,\rd\lambda}{1+\re^{\lambda^2}}
>\frac12\ln 2.
\end{equation*}
For the integral on the right, make the substitution $\lambda=\lambda_0+s$. Then
\begin{equation*}
\lambda^2-2\beta=s^2+2\lambda_0 s+\Delta>s^2,\quad s>0,
\end{equation*}
which yields
\begin{equation*}
\int_{\lambda_0}^\infty(\lambda-\lambda_0)\vartheta_{2\beta}\,\rd\lambda
<\int_0^\infty\frac{s\,\rd s}{1+\re^{s^2}}
=\frac12\ln 2.
\qedhere
\end{equation*}
\end{proof}

\begin{proposition}\label{prop:gas-contour}
For every $\Delta>0$, choose
\begin{equation}\label{eq:gas-Iset}
 \max\{\us,\beta-\lambda_0^2\}<\rho<-\beta.
\end{equation}
For $-\pi\le\alpha\le\pi$, put
\begin{equation*}
 v=\max\{0,3|\alpha|/\pi-2\},\quad
 a_\rho(\alpha)=\us+(\rho-\us)v^2(3-2v),\quad
 z(\alpha)=\re^{a_\rho(\alpha)+\ri\alpha}.
\end{equation*}
Then $\Gamma_\rho=z([-\pi,\pi])$ is a positively oriented $C^1$ star-shaped Jordan curve in $\Omega_z$. It agrees with the circle of radius $\zs$ for $|\alpha|\le2\pi/3$. On this curve
\begin{equation*}
 \operatorname{Re}S(z(\alpha))<S_*\quad(0<|\alpha|\le\pi),\quad
 S(z(\alpha))=S_*-\tfrac12\widetilde S''(\us)\alpha^2+O(|\alpha|^3)
 \quad(\alpha\to0).
\end{equation*}
\end{proposition}

\begin{proof}
By \cref{lem:ustar} and $\Delta>0$, the interval in \eqref{eq:gas-Iset} is nonempty.

On the circular part, when $\alpha\ne0$, the two moduli in \eqref{eq:gas-ReS} are strictly smaller than their values on the positive axis; the expansion follows from $\widetilde S'(\us)=0$. On the remaining arcs, we have $\cos\alpha\le-1/2$ and $\us\le a_\rho\le\rho$. On the left of $\lambda_0$, we have $0<w_1\le\re^{\beta+\rho-\lambda^2}<1$, hence
\begin{equation*}
 |1+w_1\re^{\ri\alpha}|^2\le 1-w_1+w_1^2<1<
 (1+\re^{\beta+\us-\lambda^2})^2.
\end{equation*}
On the right, we have
\begin{equation*}
 |1+w_2\re^{-\ri\alpha}|<1+w_2\le1+\re^{\beta-\us-\lambda^2}.
\end{equation*}
By continuity, both inequalities persist at the negative-axis intersection. Inserting them into \eqref{eq:gas-ReS} proves the strict inequality. Finally, by compactness, the real part has a strictly positive loss outside any fixed neighbourhood of $\zs$.

\end{proof}

\begin{lemma}\label{lem:deform-gas}
If $\zp\notin\Gamma_\rho$, then
\begin{equation*}
G^+(x,t)=\sqrt T\,\re^{2\ri\hat t(\beta-h-\ln(2\cosh h))}\biggl[\frac1{2\pi\ri}\oint_{\Gamma_\rho}f_\gamma(z)\,\mathcal M(z)\,\frac{\rd z}{z}
+\mathbf 1_{\zp>\zs}\,\mathcal M(\zp)\biggr].
\end{equation*}
\end{lemma}

\begin{proof}
The unit circle and $\Gamma_\rho$ are both star-shaped with respect to the origin and intersect the positive real axis at $1$ and $\zs$, respectively. By \cref{prop:gas-rep}, the integrand is holomorphic away from $\{0,\gamma,\zp\}$. The point $\gamma$ lies outside both curves as $\gamma>1$, while $\zp\in(0,1)$ lies between the two curves if and only if $\zp>\zs$. By Cauchy's theorem, the two integrals differ by $2\pi\ri$ times the residue at $\zp$. Using
\begin{equation*}
f_\gamma(z)=1+\frac{z}{\gamma-z}+\gamma^{-1}(z-\zp)^{-1},
\end{equation*}
we find that the residue of $f_\gamma\mathcal M/z$ at $\zp$ equals $\mathcal M(\zp)$.

\end{proof}

Define
\begin{equation*}
p(z)=-\frac{(1-\tau_0(z))^2}{2},\quad
\mathcal A(z)=\frac{\mathcal M(z)}{z}\,\re^{-2\ri\lambda_0^2\hat t-\hat t S(z)},\quad
\mathcal A^0(z)=\frac{(4\hat t)^{p(z)}\mathcal K(z)}{z}.
\end{equation*}
By \cref{prop:gas-minor}, $\mathcal A=\mathcal A^0(1+\varepsilon)$ with
\begin{equation*}
\sup_K|\varepsilon|=\mathcal O(\hat t^{-1}\ln^2\hat t)
\end{equation*}
on every compact $K\subset\Omega_z$. The factor $\mathcal K$ has no zeros in $\Omega_z$. That is to say, $\varepsilon$ is holomorphic, and its derivatives satisfy the same bound on smaller compact subsets.

For $z\in(0,1)$, $\tau_0(z)$ is purely imaginary, and
\begin{equation}\label{eq:gas-Rep}
\operatorname{Re}p(z)=\frac{|\tau_0(z)|^2-1}{2},\quad
|\tau_0(z)|=\frac{1}{2\pi}\ln\Bigl(1+\vartheta(\lambda_0)\bigl(1-\vartheta(\lambda_0)\bigr)\Bigl(z+\frac1z-2\Bigr)\Bigr),
\end{equation}
so $\operatorname{Re}p$ is strictly decreasing on $(0,1)$ for all $\beta$. Near $\zs$, introduce the coordinate $s=s(z)$ satisfying
\begin{equation*}
S(z)-S_*=-s(z)^2,\quad
s'(\zs)=-\ri\Bigl(\frac{\widetilde S''(\us)}{2}\Bigr)^{1/2}/\zs.
\end{equation*}
This gives a biholomorphism from a disc $U$ centered at $\zs$ onto a neighbourhood of $0$. It sends real $z$ to the imaginary axis, and we set
\begin{equation*}
\zeta=\sqrt{\hat t}\,s(\zp).
\end{equation*}
Let $W$ be the Faddeeva function \cite{DLMF}.

\begin{lemma}\label{lem:gas-uniform}
Let the hypotheses of \cref{thm:gas} hold, and choose $\delta>0$ sufficiently small such that the disc of radius $2\delta$ centered at $\zs$ is contained in $U$. Set
\begin{equation*}
c_p=\frac{\mathcal A(\zp)}{\gamma}.
\end{equation*}
Then for $0<|\zp-\zs|\le\delta$, the following identity holds uniformly
\begin{equation}
\begin{aligned}\label{eq:gas-uniform}
\frac1{2\pi\ri}\oint_{\Gamma_\rho}f_\gamma\,\mathcal M\,\frac{\rd z}{z}
+\mathbf 1_{\zp>\zs}\,\mathcal M(\zp)
=&\re^{2\ri\lambda_0^2\hat t+\hat t S_*}
\biggl\{c_p\biggl[\frac{W(\zeta)}{2}-\frac{\ri}{2\sqrt\pi\,\zeta}\biggr]
+\frac{f_\gamma(\zs)\,\zs\mathcal A(\zs)}{\sqrt{2\pi\hat t\,\widetilde S''(\us)}}\biggr\}
\\
&+\mathcal O\Bigl(\hat t^{-3/2}\ln^3\hat t\;\re^{\hat t S_*}\bigl(\hat t^{\operatorname{Re}p(\zs)}+\hat t^{\operatorname{Re}p(\zp)}\bigr)\Bigr).
\end{aligned}
\end{equation}

\end{lemma}

\begin{proof}
Choose $s_0>0$ sufficiently small and fix it, and set
\begin{equation*}
U'=s^{-1}(\{|s|<s_0\}).
\end{equation*}
On $\Gamma_\rho\setminus U'$, we have
\begin{equation*}
\operatorname{Re}S\le S_*-c,
\end{equation*}
so this part contributes
\begin{equation*}
\mathcal O\bigl(\re^{\hat t(S_*-c)}\hat t^{C}\bigr)
\end{equation*}
to the integral. The image of $\Gamma_\rho\cap U'$ intersects the imaginary axis only at $s=0$, while the pole lies at
\begin{equation*}
s_p=\frac{\zeta}{\sqrt{\hat t}}\in\ri\mathbb R.
\end{equation*}
Since $\frac{\rd}{\rd\alpha}s(\zs\re^{\ri\alpha})|_{\alpha=0}=\sqrt{\widetilde S''(\us)/2}>0$, the two half-arcs can be straightened to $[-s_0,0]$ and $[0,s_0]$ in the respective half-planes $\operatorname{Re}s<0$ and $\operatorname{Re}s>0$, fixing $0$. Decrease $\delta$ so that $|s_p|<s_0/2$. No pole is crossed for $s_p\ne0$, and the short connecting arcs on $|s|=s_0$ have $\operatorname{Re}(s^2)\ge s_0^2/2$, giving an exponentially small error.
Define
\begin{equation*}
\mathcal G(s)=\mathcal A(z(s))z'(s),
\end{equation*}
and write
\begin{equation*}
f_\gamma(z(s))\,\mathcal G(s)=\mathcal R(s)+\frac{c_p}{s-s_p},
\end{equation*}
where $\mathcal R$ is holomorphic for $|s|<s_0$. This decomposition follows from
\begin{equation*}
f_\gamma(z)=1+\frac{z}{\gamma-z}+\gamma^{-1}(z-\zp)^{-1}
\end{equation*}
together with
\begin{equation*}
\frac{\mathcal G(s_p)}{\gamma z'(s_p)}=c_p.
\end{equation*}
Setting $\sigma=\sqrt{\hat t}\,s$ and extending the interval to $\mathbb R$ with exponentially small error, we evaluate the pole term using
\begin{equation*}
\frac1{2\pi\ri}\int_\mathbb R\frac{\re^{-\sigma^2}}{\sigma-\zeta}\,\rd\sigma
=\frac{W(\zeta)}{2}-\mathbf 1_{\operatorname{Im}\zeta<0}\,\re^{-\zeta^2},
\end{equation*}
and $\operatorname{Im}\zeta<0$ is precisely equivalent to $\zp>\zs$; in that case,
$-c_p\re^{-\zeta^2}$ cancels
\begin{equation*}
\mathcal M(\zp)\re^{-2\ri\lambda_0^2\hat t-\hat t S_*}.
\end{equation*}
For the regular part, let
\begin{equation*}
s_1=\hat t^{-1/2}\ln\hat t.
\end{equation*}
Since $|\mathcal R|\le C\hat t^{C}$ and
\begin{equation*}
\re^{-\hat t s^2}\le\re^{-\ln^2\hat t}
\end{equation*}
whenever $|s|\ge s_1$, Taylor's formula at $s=0$ gives
\begin{equation*}
\frac1{2\pi\ri}\int_{-s_0}^{s_0}\mathcal R(s)\re^{-\hat t s^2}\rd s
=\frac{\mathcal R(0)}{2\ri\sqrt{\pi\hat t}}
+\mathcal O\Bigl(\hat t^{-3/2}\sup_{|s|\le s_1}|\mathcal R''|\Bigr),
\end{equation*}
and $\mathcal R(0)/(2\ri\sqrt{\pi\hat t})$ is precisely the second term inside the braces minus
\begin{equation*}
\frac{\ri c_p}{2\sqrt\pi\,\zeta}.
\end{equation*}
It remains only to estimate $\mathcal R''$, and this is where the pole weight enters. Write
\begin{equation*}
z(s)-\zp=(s-s_p)k(s),
\end{equation*}
where $k$ is nowhere vanishing, and set
\begin{equation*}
g=\frac{\mathcal G}{k}.
\end{equation*}
The singular part of $\mathcal R$ is
\begin{equation*}
\gamma^{-1}\frac{g(s)-g(s_p)}{s-s_p},
\end{equation*}
and
\begin{equation*}
\frac{\rd^2}{\rd s^2}\,\frac{g(s)-g(s_p)}{s-s_p}
=\int_0^1\theta^2 g'''\bigl(s_p+\theta(s-s_p)\bigr)\,\rd\theta.
\end{equation*}
For $|s|\le s_1$, the argument always lies in the $s_1$-neighbourhood $\Sigma_1$ of the segment $[0,s_p]$. Hence $\sup_{|s|\le s_1}|\mathcal R''|$ is bounded by a constant multiple of the supremum of $|\mathcal G^{(k)}|$, $k\le 3$, over $\Sigma_1$. By Cauchy's estimates and the identity
\begin{equation*}
\partial_z(4\hat t)^{p(z)}=p'(z)\ln(4\hat t)(4\hat t)^{p(z)},
\end{equation*}
we obtain
\begin{equation*}
|\mathcal G^{(k)}(\sigma)|\le C\ln^k\hat t\;\hat t^{\operatorname{Re}p(z(\sigma))},\quad \sigma\in\Sigma_1.
\end{equation*}
The segment $[0,s_p]$ maps to the real interval between $\zs$ and $\zp$. On $\Sigma_1$, this exponent differs from its value at a closest point of $[0,s_p]$ by at most $Cs_1$, and $\hat t^{Cs_1}\to 1$. Since $\operatorname{Re}p$ is monotone on this interval by \eqref{eq:gas-Rep}, its maximum is attained at either $\zs$ or $\zp$, and therefore
\begin{equation*}
\sup_{|s|\le s_1}|\mathcal R''|\le C\ln^3\hat t\,\bigl(\hat t^{\operatorname{Re}p(\zs)}+\hat t^{\operatorname{Re}p(\zp)}\bigr).
\qedhere
\end{equation*}
\end{proof}

\begin{remark}
The weight $\hat t^{\operatorname{Re}p(\zp)}$ in \eqref{eq:gas-uniform} cannot be omitted. For fixed $\zp<\zs$, we have
\begin{equation*}
\zeta\in\ri\mathbb R_+,\quad |\zeta|\asymp\sqrt{\hat t},
\end{equation*}
and
\begin{equation*}
\frac{W(\zeta)}{2}-\frac{\ri}{2\sqrt\pi\,\zeta}
=\frac{\ri}{4\sqrt\pi\,\zeta^3}\bigl(1+\mathcal O(\zeta^{-2})\bigr).
\end{equation*}
Hence the first term inside the braces is precisely of order
\begin{equation*}
\hat t^{\operatorname{Re}p(\zp)-3/2}.
\end{equation*}
By \eqref{eq:gas-Rep}, this dominates
\begin{equation*}
\hat t^{\operatorname{Re}p(\zs)-3/2}\ln^3\hat t,
\end{equation*}
so a remainder carrying only the saddle weight would fail to absorb it.

\end{remark}

Finally, inside the braces of \eqref{eq:gas-uniform}, we replace
\begin{equation*}
\mathcal A=\mathcal A^0(1+\varepsilon)
\end{equation*}
by $\mathcal A^0$. Let
\begin{equation*}
c_p^0=\frac{\mathcal A^0(\zp)}{\gamma}.
\end{equation*}
The first term is
\begin{equation*}
c_p^0\,\varepsilon(\zp)\,\frac{W(\zeta)}{2}
=\mathcal O\bigl(\hat t^{-1}\ln^2\hat t\;\hat t^{\operatorname{Re}p(\zp)}|W(\zeta)|\bigr).
\end{equation*}
The second term collects the contributions singular near $\zp=\zs$:
\begin{equation*}
\frac{f_\gamma(\zs)\,\mathcal B(\zs)}{\sqrt{2\pi\hat t\,\widetilde S''(\us)}}
-\frac{\ri\,\mathcal B(\zp)}{2\sqrt\pi\,\zeta},\quad
\mathcal B(z)=z\mathcal A^0(z)\varepsilon(z),
\end{equation*}
where, since $\gamma\zp=1$,
\begin{equation*}
c_p^0\varepsilon(\zp)=\mathcal B(\zp).
\end{equation*}
Only the singular parts of these two terms combine into a difference quotient. Define
\begin{equation*}
\delta=\zs-\zp,\quad b_*=\bigl(2\pi\hat t\,\widetilde S''(\us)\bigr)^{-1/2}.
\end{equation*}
From
\begin{equation*}
f_\gamma(z)=1+\frac{z}{\gamma-z}+\gamma^{-1}(z-\zp)^{-1}
\end{equation*}
we obtain
\begin{equation*}
f_\gamma(\zs)=\frac{\zp}{\delta}+\mathcal O(1).
\end{equation*}
Set $\phi(z)=\ri s(z)$ near $\zs$, so that $\phi^2=S-S_*$ and
\begin{equation*}
\phi'(\zs)=\frac{\sqrt{\widetilde S''(\us)/2}}{\zs},\quad
\zeta=-\ri\sqrt{\hat t}\,\phi(\zp).
\end{equation*}
Therefore
\begin{equation*}
\frac{\ri}{2\sqrt\pi\,\zeta}
=-\frac{1}{2\sqrt{\pi\hat t}\,\phi(\zp)}
=\frac{\zs b_*}{\delta}+\mathcal O(\hat t^{-1/2}),
\end{equation*}
so the two terms together become
\begin{equation*}
b_*\,\frac{\zp\mathcal B(\zs)-\zs\mathcal B(\zp)}{\delta}
+\mathcal O\bigl(b_*\bigl(|\mathcal B(\zs)|+|\mathcal B(\zp)|\bigr)\bigr)
=b_*\zp\,\frac{\mathcal B(\zs)-\mathcal B(\zp)}{\delta}
+\mathcal O\bigl(b_*\bigl(|\mathcal B(\zs)|+|\mathcal B(\zp)|\bigr)\bigr).
\end{equation*}
By Cauchy's estimates, using
\begin{equation*}
\varepsilon=\mathcal O(\hat t^{-1}\ln^2\hat t)
\end{equation*}
and
\begin{equation*}
|\partial_z(4\hat t)^{p(z)}|\le C\ln\hat t\,|(4\hat t)^{p(z)}|,
\end{equation*}
we find that the difference quotient is bounded by the supremum of $|\mathcal B'|$ over $[\zp,\zs]$. Arguing as in the proof of \cref{lem:gas-uniform}, the whole expression is
\begin{equation*}
\mathcal O\bigl(\hat t^{-3/2}\ln^3\hat t\bigl(\hat t^{\operatorname{Re}p(\zs)}+\hat t^{\operatorname{Re}p(\zp)}\bigr)\bigr).
\end{equation*}
No separate bound for the sum of the two leading terms is required here. For $\zp<\zs$, the inequality
\begin{equation*}
|W(\ri y)|>\frac{2}{\sqrt\pi\,(y+\sqrt{y^2+2})}
\end{equation*}
\cite[(7.8.2)]{DLMF} gives
\begin{equation*}
\hat t^{-3/2}\hat t^{\operatorname{Re}p(\zp)}
\le C\hat t^{-1}\hat t^{\operatorname{Re}p(\zp)}|W(\zeta)|.
\end{equation*}
This yields the uniform formula \eqref{eq:gas-unif} of \cref{thm:gas}(iii), with remainder
\begin{equation*}
\mathcal O\Bigl(\hat t^{-1}\ln^3\hat t\;\re^{\hat t S_*}\bigl(\hat t^{\operatorname{Re}p(\zp)}|W(\zeta)|+\hat t^{\operatorname{Re}p(\zs)-1/2}\bigr)\Bigr),
\end{equation*}
which retains the weight at the pole.

\subsection{Proof of \texorpdfstring{\cref{thm:gas}}{Theorem 1.4}}
Choose $\rho$ according to \eqref{eq:gas-Iset}. By \cref{prop:gas-contour}, $\Gamma_\rho$ is a compact subset of $\Omega_z$, and the real part of the phase attains its unique maximum on this compact set. By \cref{lem:deform-gas}, when $\zp\ne\zs$, the unit circle in \eqref{eq:gas-rep} may be deformed to $\Gamma_\rho$. Along this deformation, the extra term $\mathcal M(\zp)$ is added only if $\zp>\zs$.

(i), (ii). For $h$ in a compact subset of $(h_c,\infty)$, the pole remains at a positive distance to the left of $\zs$ and is never crossed. Laplace's method at $\zs$, combined with \cref{prop:gas-minor} for the minor and the identity
\begin{equation*}
2\ri\lambda_0^2\hat t+2\ri\hat t\bigl(\beta-h-\ln(2\cosh h)\bigr)=\ri\Theta,
\end{equation*}
yields \eqref{eq:gas-saddle}. For $h$ in a compact subset of $(-\infty,h_c)$, the residue $\mathcal M(\zp)$ appears; by the strict convexity of $\widetilde S$, we have $S(\zp)-S_*\ge c>0$, and the contour integral is $\mathcal O(\re^{\hat t S_*}\hat t^{C})$. Evaluating \cref{prop:gas-minor} at $z=\zp$ gives \eqref{eq:gas-pole}.

(iii) follows from \cref{lem:gas-uniform} together with the replacement of $\mathcal A$ by $\mathcal A^0$ just established. Both sides of \eqref{eq:gas-unif} are continuous in $h$, so the formula extends to the case $\zp=\zs$.

(iv) At $h=h_c$, we have $\zeta=0$ and
\begin{equation*}
W(\zeta)=1+\frac{2\ri\zeta}{\sqrt\pi}+\mathcal O(\zeta^2).
\end{equation*}
In this case, the expression inside the braces in \eqref{eq:gas-unif} reduces to
\begin{equation*}
\frac12(4\hat t)^{p(\zs)}\mathcal K(\zs)
+\mathcal O\bigl(\hat t^{\operatorname{Re}p(\zs)-1/2}\ln\hat t\bigr).
\end{equation*}
Since
\begin{equation*}
\frac{\rd\zp}{\rd h}=-\frac{2\re^{2h}}{(1+\re^{2h})^2}\neq 0,
\end{equation*}
$|\zeta|$ is of order $\sqrt{\hat t}\,|h-h_c|$, which determines the width of the transition layer. In both cases (i) and (ii), as well as at $h=h_c$, the amplitudes are nonzero: $\mathcal K$ has no zeros in $\Omega_z$, and $f_\gamma(\zs)>0$ whenever $\zp<\zs<1$, which yields the stated decay rate. The decay rate is $C^1$ because $S'(\zs)=0$, and
\begin{equation*}
\frac{\rd^2}{\rd h^2}S(\zp)\Big|_{h=h_c}
=S''(\zs)\Bigl(\frac{\rd\zp}{\rd h}\Bigr)^2\Big|_{h=h_c}>0
\end{equation*}
accounts for the jump in the second derivative.

To obtain \eqref{eq:gas-profile}, set
\begin{equation*}
d=\ln(\zp/\zs),\quad A(z)=(4\hat t)^{p(z)}\mathcal K(z).
\end{equation*}
Then
\begin{equation*}
d=-2(1-\zs)\xi/\sqrt{\hat t}+O(\hat t^{-1}),
\end{equation*}
and
\begin{equation*}
 \zeta=-\ri\sqrt{\hat t\,\widetilde S''(\us)/2}\,d(1+O(d))
      =\ri b\xi+O(\hat t^{-1/2}).
\end{equation*}
Since, in this layer,
\begin{equation*}
f_\gamma(\zs)=-1/d+O(1),
\quad
A(\zp)/A_*=1+O(|d|\ln\hat t),
\end{equation*}
dividing the two singular terms in \eqref{eq:gas-unif} by $A_*$ and summing them gives
\begin{equation*}
 \frac{A(\zp)/A_*-1}{d\sqrt{2\pi\hat t\,\widetilde S''(\us)}}+O(\hat t^{-1/2}).
\end{equation*}
This quotient extends across $d=0$ and is $O(\hat t^{-1/2}\ln\hat t)$. The remaining term together with the error in \eqref{eq:gas-unif} yields \eqref{eq:gas-profile}.

\paragraph{A field sweep at fixed chemical potential.}
If instead we hold $\mu,T,k_0$ fixed, then
\begin{equation*}
\beta(h)=\mu/T+\ln(2\cosh h),
\end{equation*}
and a crossing satisfies
\begin{equation*}
h=h_c(\beta(h),\lambda_0).
\end{equation*}
Set
\begin{equation*}
d(h)=\ln\zp(h)-\us(\beta(h),\lambda_0).
\end{equation*}
Denote the two positive integrals in \eqref{eq:gas-Sprime} by $L(\beta+u)$ and $R(\beta-u)$, respectively, omitting their common multiplier. Both derivatives are strictly positive. Implicit differentiation of $L=R$ gives
\begin{equation*}
 \partial_\beta\us=\frac{R'-L'}{L'+R'}\in(-1,1),\quad
 d'(h)=-1-(1+\partial_\beta\us)\tanh h.
\end{equation*}
In particular, $d'\le-1$ at a nonnegative crossing inside the gap. At the current parameters,
\begin{equation*}
S(\zp)-S_*=\tfrac12\widetilde S''(\us)d(h)^2+O(|d(h)|^3).
\end{equation*}
Therefore, at that point, the pointwise decay rate per $\hat t$ has a second-derivative jump of magnitude
\begin{equation*}
\widetilde S''(\us)d'(h)^2.
\end{equation*}

\subsection{The phase, the saddle point and the critical field at low temperature}
The low-temperature regime corresponds to $\lambda_0=k_0/\sqrt T\to\infty$, with $\beta$ allowed to have either sign. Define
\begin{equation*}
F(b)=\int_\mathbb R\ln\bigl(1+\re^{b-\lambda^2}\bigr)\rd\lambda
=-\sqrt\pi\,\mathrm{Li}_{3/2}\bigl(-\re^b\bigr),\quad
I_2(\lambda_0)=\int_{\lambda_0}^\infty(\lambda-\lambda_0)\re^{-\lambda^2}\rd\lambda,
\end{equation*}
where $\mathrm{Li}_{3/2}$ denotes the polylogarithm \cite[Sect.~25.12]{DLMF}, and set
\begin{equation*}
J=\sqrt\pi\lambda_0+I_2,\quad
\tilde z=\Bigl(\frac{I_2}{J}\Bigr)^{1/2},\quad
\epsilon_\Delta=(1+\lambda_0)^{3/2}\re^{-\Delta/2}.
\end{equation*}
Equivalently, $\tilde z=z_c(1+z_c^2)^{-1/2}$, where $z_c^2=I_2/(\sqrt\pi\lambda_0)$.

\begin{lemma}\label{lem:I2}
For $\lambda_0>0$,
\begin{equation*}
\frac{\re^{-\lambda_0^2}}{16(1+\lambda_0)^2}\le I_2\le\frac{\re^{-\lambda_0^2}}{4\lambda_0^2},\quad
\sqrt\pi\lambda_0\le J\le 2(1+\lambda_0),\quad
I_2=\frac{\re^{-\lambda_0^2}}{4\lambda_0^2}\bigl(1+\mathcal O(\lambda_0^{-2})\bigr).
\end{equation*}
\end{lemma}

\begin{proof}
Substituting $\lambda=\lambda_0+s$, we obtain
\begin{equation*}
I_2=\re^{-\lambda_0^2}\int_0^\infty s\,\re^{-2\lambda_0s-s^2}\,\rd s.
\end{equation*}
The inequality
\begin{equation*}
1-s^2\le\re^{-s^2}\le 1
\end{equation*}
gives the asymptotic expansion, since
\begin{equation*}
\int_0^\infty s^3\re^{-2\lambda_0s}\rd s=\tfrac38\lambda_0^{-4}.
\end{equation*}
On the interval $[0,(1+\lambda_0)^{-1}]$, we have $2\lambda_0s+s^2\le 2$, so the integral is at least
\begin{equation*}
\frac{\re^{-2}}{2(1+\lambda_0)^2},
\end{equation*}
which is larger than $1/\bigl(16(1+\lambda_0)^2\bigr)$. Finally,
\begin{equation*}
I_2\le\re^{-\lambda_0^2}\int_0^\infty s\re^{-s^2}\rd s\le\tfrac12,
\end{equation*}
which implies the stated bound for $J$.

\end{proof}

\begin{lemma}\label{lem:gas-phase}
For all $\beta,u\in\mathbb R$ and $\lambda_0>0$,
\begin{equation}\label{eq:gas-phase}
\Bigl|\widetilde S(u)-\frac2\pi\Bigl\{\lambda_0\bigl[F(\beta+u)-F(\beta)\bigr]
+\re^\beta I_2(\lambda_0)\bigl(\re^u+\re^{-u}-2\bigr)\Bigr\}\Bigr|
\le\frac{\re^{2\beta+2|u|-2\lambda_0^2}}{4\pi\lambda_0^2}.
\end{equation}
\end{lemma}

\begin{proof}
Let $\ell_b=\ln(1+\re^{b-\lambda^2})$. By \eqref{eq:gas-S},
\begin{equation*}
\widetilde S(u)=\frac2\pi\Bigl[\int_{-\infty}^{\lambda_0}(\lambda_0-\lambda)\bigl(\ell_{\beta+u}-\ell_\beta\bigr)\rd\lambda
+\int_{\lambda_0}^\infty(\lambda-\lambda_0)\bigl(\ell_{\beta-u}-\ell_\beta\bigr)\rd\lambda\Bigr].
\end{equation*}
Extending the first integral to the whole real axis gives
\begin{equation*}
\widetilde S(u)=\frac2\pi\Bigl[\lambda_0\bigl(F(\beta+u)-F(\beta)\bigr)
+\int_{\lambda_0}^\infty(\lambda-\lambda_0)\bigl(\ell_{\beta+u}+\ell_{\beta-u}-2\ell_\beta\bigr)\rd\lambda\Bigr].
\end{equation*}
Since $0\le v-\ln(1+v)\le v^2/2$ for all $v\ge 0$, we may write
\begin{equation*}
\ell_b=\re^{b-\lambda^2}-r_b,\quad 0\le r_b\le\tfrac12\re^{2b-2\lambda^2}.
\end{equation*}
The exponential terms produce the contribution involving $I_2$, while the total contribution of the remainder terms is at most
\begin{equation*}
\frac12\bigl(\re^{2\beta+2u}+\re^{2\beta-2u}+2\re^{2\beta}\bigr)\int_{\lambda_0}^\infty(\lambda-\lambda_0)\re^{-2\lambda^2}\rd\lambda
\le 2\re^{2\beta+2|u|}\,\frac{\re^{-2\lambda_0^2}}{16\lambda_0^2}.
\end{equation*}
Multiplying by $2/\pi$ then yields the right-hand side of \eqref{eq:gas-phase}.

\end{proof}

\begin{lemma}\label{lem:gas-saddle}
Let $\beta\in\mathbb R$, $\lambda_0\ge 1$ and $\epsilon_\Delta\le \tfrac1{32}$. Then,
\begin{equation*}
\frac{\tilde z}{2}<\zs<2\tilde z,\quad \Bigl|\frac{\zs}{\tilde z}-1\Bigr|\le 12\,\epsilon_\Delta.
\end{equation*}
\end{lemma}

\begin{proof}
Write $\vartheta_b=\re^{b-\lambda^2}(1-\theta_b)$, where $0\le\theta_b\le\re^{b-\lambda^2}$. We can find
\begin{equation*}
\int_{-\infty}^{\lambda_0}(\lambda_0-\lambda)\re^{-\lambda^2}\rd\lambda=J,\quad
\int_{\lambda_0}^\infty(\lambda-\lambda_0)\re^{-\lambda^2}\rd\lambda=I_2,
\end{equation*}
it follows from \eqref{eq:gas-Sprime} that
\begin{equation}\label{eq:gas-Sprime-lowT}
\frac\pi2\,\widetilde S'(u)=\re^{\beta+u}J\bigl(1-\epsilon_1(u)\bigr)-\re^{\beta-u}I_2\bigl(1-\epsilon_2(u)\bigr),
\end{equation}
where for every $\beta\in\mathbb R$,
\begin{equation*}
0\le\epsilon_1\le\re^{\beta+u},\quad
0\le\epsilon_2\le\re^{\beta-u-\lambda_0^2}.
\end{equation*}
Next, we derive two-sided bounds for $\tilde z$. By \cref{lem:I2},
\begin{equation*}
\frac{\re^{-\lambda_0^2/2}}{\sqrt{32}\,(1+\lambda_0)^{3/2}}\le\tilde z\le\frac{\re^{-\lambda_0^2/2}}{2\pi^{1/4}\lambda_0^{3/2}}.
\end{equation*}
Set $u_\pm=\ln(2^{\pm1}\tilde z)$ and note that $\beta-\lambda_0^2/2=-\Delta/2$. Then
\begin{equation*}
\epsilon_2(u_-)\le\frac{2\re^{\beta-\lambda_0^2}}{\tilde z}\le 2\sqrt{32}\,\epsilon_\Delta<\tfrac12,\quad
\epsilon_1(u_+)\le 2\re^\beta\tilde z\le\frac{\re^{-\Delta/2}}{\pi^{1/4}\lambda_0^{3/2}}\le\epsilon_\Delta<\tfrac12.
\end{equation*}
Since $\re^{2u_\pm}J/I_2=4^{\pm1}$, \eqref{eq:gas-Sprime-lowT} gives
\begin{equation*}
\frac\pi2\,\widetilde S'(u_-)\le\re^{\beta-u_-}I_2\Bigl(\tfrac14-\tfrac12\Bigr)<0,\quad
\frac\pi2\,\widetilde S'(u_+)\ge\re^{\beta-u_+}I_2\bigl(4\cdot\tfrac12-1\bigr)>0,
\end{equation*}
so $u_-<\us<u_+$. In particular,
\begin{equation*}
\epsilon_1(\us)\le\epsilon_\Delta,\quad
\epsilon_2(\us)\le 2\sqrt{32}\,\epsilon_\Delta.
\end{equation*}
At the critical point $\us$, the right-hand side of \eqref{eq:gas-Sprime-lowT} vanishes, i.e.,
\begin{equation*}
\frac{\zs^2}{\tilde z^2}=\frac{1-\epsilon_2(\us)}{1-\epsilon_1(\us)}.
\end{equation*}
Combining $2\sqrt{32}<11.4$ with the assumption $\epsilon_\Delta\le\tfrac1{32}$ yields the stated estimate.

\end{proof}

\subsection{Proof of \texorpdfstring{\cref{prop:gas-lowT}}{Proposition 1.5}}
(i) By the definition of $h_c$ and \cref{lem:gas-saddle}, we obtain
\begin{equation*}
h_c=\frac12\ln\Bigl(\frac1{\zs}-1\Bigr)
=\frac12\ln\frac1{z_c}+\frac14\ln\bigl(1+z_c^2\bigr)+\mathcal O(\tilde z+\epsilon_\Delta).
\end{equation*}
From \cref{lem:I2},
\begin{equation*}
z_c=\re^{-\lambda_0^2/2}(2\pi^{1/4}\lambda_0^{3/2})^{-1}\bigl(1+\mathcal O(\lambda_0^{-2})\bigr),
\end{equation*}
and hence
\begin{equation*}
h_c=\frac{\lambda_0^2}{4}+\frac12\ln\bigl(2\pi^{1/4}\lambda_0^{3/2}\bigr)
+\mathcal O\bigl(\lambda_0^{-2}+\epsilon_\Delta\bigr).
\end{equation*}
Multiplying this by $T$ and using $\lambda_0^2=k_0^2/T$, we get
\begin{equation*}
Th_c=\frac{k_0^2}{4}+\frac T2\ln\bigl(2\pi^{1/4}k_0^{3/2}T^{-3/4}\bigr)
+\mathcal O\bigl(T^2k_0^{-2}+T\epsilon_\Delta\bigr).
\end{equation*}
The field $B$ enters the expression for $h_c$ through $\beta$. On any compact subset of $\{2\mu+2|B|<k_0^2\}$, for sufficiently small $T$,
\begin{equation*}
T\Delta\ge k_0^2-2\mu-2|B|-2T\ln 2\ge c>0.
\end{equation*}
Therefore
\begin{equation*}
\epsilon_\Delta=\mathcal O\bigl(T^{-3/4}\re^{-c/(2T)}\bigr),
\end{equation*}
and thus \eqref{eq:Bc} holds. Since $Th_c\to k_0^2/4$, at $B=Th_c$ the condition $2\mu+2|B|<k_0^2$ reduces to $\mu<k_0^2/4$ as $T\to 0^+$.

(ii) Now suppose $h<h_c$. Using $\hat t/x=T/(4k_0)$ and $\zp=1/\gamma\in(0,1)$, we obtain
\begin{equation*}
\lim_{t\to\infty}\frac1x\ln|G^+(x,t)|
=\frac T{4k_0}\,\widetilde S(-\ln\gamma).
\end{equation*}
We apply \cref{lem:gas-phase} with $u=-\ln\gamma$. The arguments of $F$ are
\begin{equation*}
\beta=\frac{\mu+T\ln(2\cosh h)}{T},\quad
\beta-\ln\gamma=\frac\mu T+\ln\frac{2\cosh h}{1+\re^{2h}}
=\frac{\mu-B}{T}.
\end{equation*}
Moreover, $F(b)=T^{-1/2}\Phi_T(Tb)$, so $\lambda_0F(b)=k_0T^{-1}\Phi_T(Tb)$. Consequently,
\begin{equation*}
\frac T{4k_0}\,\widetilde S(-\ln\gamma)
=-\frac1{2\pi}\Bigl[\Phi_T\bigl(\mu+T\ln(2\cosh h)\bigr)-\Phi_T(\mu-B)\Bigr]+\varepsilon_T,
\end{equation*}
where $\varepsilon_T$ collects the contribution from $I_2$ and the remainder term in \eqref{eq:gas-phase}. The inequality $h<h_c$ implies $\zp>\zs$, and \cref{lem:gas-saddle} gives
\begin{equation*}
\gamma<\frac2{\tilde z}\le 2\sqrt{32}\,(1+\lambda_0)^{3/2}\re^{\lambda_0^2/2}.
\end{equation*}
Together with $\gamma+\gamma^{-1}-2\le\gamma$ and $I_2\le\re^{-\lambda_0^2}/(4\lambda_0^2)$, this yields
\begin{equation*}
\re^\beta I_2\bigl(\gamma+\gamma^{-1}-2\bigr)\le\frac{2\sqrt2\,\epsilon_\Delta}{\lambda_0^2},\quad
\frac{\gamma^2\re^{2\beta-2\lambda_0^2}}{8\lambda_0^2}\le\frac{16\,\epsilon_\Delta^2}{\lambda_0^2}.
\end{equation*}
Since $T/\lambda_0^2=T^2/k_0^2$, we obtain
\begin{equation}\label{eq:gas-rate-err}
|\varepsilon_T|\le\frac{T^2}{k_0^3}\,\epsilon_\Delta
=\frac{T^2}{k_0^3}\,(1+\lambda_0)^{3/2}\re^{-\Delta/2},
\end{equation}
provided $\lambda_0\ge 1$ and $\epsilon_\Delta\le 1/32$. This establishes \eqref{eq:rate-gas}.

Finally, fix $\mu>0$ and $h$. By the Sommerfeld expansion,
\begin{equation*}
\Phi_T'(\epsilon)=\frac1T\int_\mathbb R\frac{\rd k}{1+\re^{(k^2-\epsilon)/T}}
=\frac1T\bigl(2\sqrt\epsilon+\mathcal O(T^2)\bigr),
\end{equation*}
where this expansion holds locally uniformly for $\epsilon>0$. The interval $[\mu-Th,\mu+T\ln(2\cosh h)]$ has length $T\ln\gamma$, and
\begin{equation*}
\ln^2(2\cosh h)-h^2=\ln\gamma\,\ln(1+\re^{-2h}).
\end{equation*}
Integrating this gives
\begin{equation}\label{eq:gas-Sommerfeld}
\frac1{2\pi}\Bigl[\Phi_T\bigl(\mu+T\ln(2\cosh h)\bigr)-\Phi_T(\mu-B)\Bigr]
=n\ln\gamma+\frac{T\ln\gamma\,\ln(1+\re^{-2h})}{4\pi\sqrt\mu}+\mathcal O(T^2),
\quad n=\frac{\sqrt\mu}{\pi}.
\end{equation}

\subsection{The amplitude at low temperature and the constant \texorpdfstring{$\hat{E}_\gamma$}{E(gamma)}}
Fix $\gamma>1$. As $T\to0$, the pole $\zp=1/\gamma$ remains fixed, while $\zs$ becomes exponentially small and the amplitude $\mathcal K(\zp)$ simplifies considerably. Inside the Fermi sea, $\vartheta\approx1$ and $\varphi_+\approx1/\gamma$. Outside the Fermi sea, $\varphi_+\approx1$. Hence $L$ is approximately a step function of height $\ln\gamma/(2\pi\ri)$ on $(-\sqrt\beta,\sqrt\beta)$. Its edges are smoothed over a width of order $\beta^{-1/2}$, and the remaining effect of this smoothing can be captured by a single constant. Define
\begin{equation}\label{eq:gas-gw}
g_\gamma(s)=\frac1{\ln\gamma}\ln\frac{1+\re^s}{\re^s+\gamma^{-1}},\quad
\mathsf w_\gamma(s)=-g_\gamma'(s)=\frac{\gamma-1}{\ln\gamma}\,\frac{\re^s}{(1+\re^s)(1+\gamma\re^s)}.
\end{equation}
Then $g_\gamma$ decreases from $1$ to $0$, $\mathsf w_\gamma>0$, and $\int_\mathbb R\mathsf w_\gamma(s)\,\rd s=1$. Let
\begin{equation}\label{eq:frakE}
\hat{E}_\gamma=\iint_{\mathbb R^2}\mathsf w_\gamma(s)\,\mathsf w_\gamma(s')\,\ln|s-s'|\,\rd s\,\rd s'.
\end{equation}
With the substitution $s=\lambda^2-\beta$, we have $\varphi_+(\lambda;1/\gamma)=(\re^s+\gamma^{-1})/(1+\re^s)$, so that
\begin{equation}\label{eq:gas-Lgamma}
L_\ell(\lambda;1/\gamma)=c_\gamma\,g_\gamma(\lambda^2-\beta),\quad c_\gamma=\frac{\ln\gamma}{2\pi\ri},
\end{equation}
holds exactly.

\begin{lemma}\label{lem:gas-amp}
Let $\Gamma\subset(1,\infty)$ be compact. As $\beta\to+\infty$, the following asymptotic formula holds uniformly for $\gamma\in\Gamma$ and $\lambda_0\ge\sqrt{2\beta}$
\begin{equation}\label{eq:gas-amp}
\mathcal K(1/\gamma)
=\frac{\re^{-\ri\pi/4}}{\sqrt{2\pi}}
\Bigl(\frac{\lambda_0-\sqrt\beta}{\lambda_0+\sqrt\beta}\Bigr)^{\ri\ln\gamma/\pi}
(4\beta)^{(\ln\gamma)^2/(2\pi^2)}
\,\re^{-(\ln\gamma)^2\hat{E}_\gamma/(2\pi^2)}
\bigl(1+\mathcal O(\beta^{-1})\bigr).
\end{equation}
Meanwhile,
\begin{equation*}
|\tau_0(1/\gamma)|\le C\re^{-\beta-\Delta}.
\end{equation*}

\end{lemma}

\begin{proof}
All constants $C$ depend only on $\Gamma$. Let
\begin{equation*}
\mathcal G(\lambda)=g_\gamma(\lambda^2-\beta),
\end{equation*}
and write
\begin{equation*}
\varrho=L(\cdot\,;1/\gamma)-c_\gamma\mathcal G.
\end{equation*}
By \eqref{eq:gas-Lgamma}, we have $\varrho=0$ on $(-\infty,\lambda_0)$. For $\lambda>\lambda_0$, we have $\lambda^2-\beta\ge\beta$, and for $s\ge0$,
\begin{equation*}
|g_\gamma|+|g_\gamma'|\le C\re^{-s},
\end{equation*}
while
\begin{equation*}
|L_r|+|L_r'|\le C(1+\lambda)\vartheta.
\end{equation*}
Consequently,
\begin{equation}\label{eq:gas-rho}
|\varrho(\lambda)|+|\varrho'(\lambda)|\le C(1+\lambda)\,\re^{\beta-\lambda^2},\quad \lambda>\lambda_0.
\end{equation}

We begin with $\tau_0$. Set
\begin{equation*}
\vartheta_0=\vartheta(\lambda_0)\le\re^{\beta-\lambda_0^2}=\re^{-\beta-\Delta}.
\end{equation*}
Since
\begin{equation*}
\varphi_+\varphi_-=1+\vartheta(1-\vartheta)(z+z^{-1}-2),
\end{equation*}
we obtain
\begin{equation*}
\tau_0=-\frac1{2\pi\ri}\ln\bigl(\varphi_+\varphi_-\bigr)(\lambda_0)
=\frac\ri{2\pi}\,\frac{\vartheta_0(z-1)^2}{z}\bigl(1+\mathcal O(\vartheta_0)\bigr).
\end{equation*}
Using
\begin{equation*}
G(\tau)=\tau\,G(1+\tau)/\Gamma(1+\tau)=\tau\bigl(1+\mathcal O(\tau)\bigr),
\end{equation*}
we have
\begin{equation*}
-\sqrt{2\pi}\,\re^{\ri\pi/4}\,\frac{zG(\tau_0)}{\vartheta_0(z-1)^2}
=-\sqrt{2\pi}\,\re^{\ri\pi/4}\,\frac\ri{2\pi}\bigl(1+\mathcal O(\vartheta_0)\bigr)
=\frac{\re^{-\ri\pi/4}}{\sqrt{2\pi}}\bigl(1+\mathcal O(\vartheta_0)\bigr).
\end{equation*}
The remaining factors
\begin{equation*}
\re^{-\ri\pi\tau_0/2+\ri\pi\tau_0^2/4}(2\pi)^{-\tau_0/2}\kappa^{\tau_0}
\end{equation*}
are $1+\mathcal O(\vartheta_0)$, provided that $\ln\kappa=\mathcal O(1)$, which we verify next.

On $(-\infty,\lambda_0)$, we have
\begin{equation*}
L'=-2c_\gamma\lambda\,\mathsf w_\gamma(\lambda^2-\beta).
\end{equation*}
Let $r(s)=\sqrt{\beta+s}$, and substitute $\lambda=\pm r(s)$ on the two half-lines. Then
\begin{equation*}
-\int_{-\infty}^{\lambda_0}L'\ln|\lambda-\lambda_0|\,\rd\lambda
=c_\gamma\int_{-\beta}^{\lambda_0^2-\beta}\mathsf w_\gamma(s)\ln\bigl(\lambda_0-r(s)\bigr)\rd s
-c_\gamma\int_{-\beta}^\infty\mathsf w_\gamma(s)\ln\bigl(\lambda_0+r(s)\bigr)\rd s.
\end{equation*}
The portion of the second integral with $s>\lambda_0^2-\beta\ge\beta$ is $\mathcal O(\re^{-\beta/2})$. From \eqref{eq:gas-rho}, the contribution of $(\lambda_0,\infty)$ to $\ln\kappa$ is likewise $\mathcal O(\re^{-\beta/2})$. For $|s|\le\beta/2$, we have
\begin{equation*}
r^2\le\tfrac32\beta\le\tfrac34\lambda_0^2,\quad |r-\sqrt\beta|\le|s|/\sqrt\beta,
\end{equation*}
and thus
\begin{equation*}
\Bigl|\ln\frac{\lambda_0-r}{\lambda_0+r}-\ln\frac{\lambda_0-\sqrt\beta}{\lambda_0+\sqrt\beta}\Bigr|
\le\frac{8}{\lambda_0}\,\frac{|s|}{\sqrt\beta}\le\frac{6|s|}{\beta}.
\end{equation*}
For $|s|>\beta/2$, we use $\mathsf w_\gamma(s)\le C\re^{-|s|}$ and the integrability of the logarithm near $r=\lambda_0$. Since $\int|s|\mathsf w_\gamma<\infty$, we obtain
\begin{equation*}
\ln\kappa(1/\gamma)=c_\gamma\ln\frac{\lambda_0-\sqrt\beta}{\lambda_0+\sqrt\beta}+\mathcal O(\beta^{-1}),
\end{equation*}
and therefore
\begin{equation*}
\kappa^{-2}=\Bigl(\frac{\lambda_0-\sqrt\beta}{\lambda_0+\sqrt\beta}\Bigr)^{\ri\ln\gamma/\pi}\bigl(1+\mathcal O(\beta^{-1})\bigr).
\end{equation*}

The term $E_1$ is negligible. Indeed, $\partial\ln\vartheta=-2\lambda(1-\vartheta)$ is odd and $\mathcal G$ is even, so the integral over $(-\lambda_0,\lambda_0)$ vanishes. On $|\lambda|\ge\lambda_0$, both $|\mathcal G|$ and $|L|$ are bounded by $C\re^{\beta-\lambda^2}$. Hence
\begin{equation*}
E_1=\mathcal O\bigl((1+\lambda_0)\re^{\beta-\lambda_0^2}\bigr).
\end{equation*}

We now compute
\begin{equation*}
E_2=\mathcal E[c_\gamma\mathcal G+\varrho].
\]
The cross terms and $\mathcal E[\varrho]$ can be estimated by means of the majorants used in the proof of \cref{lem:A-limit}. By \eqref{eq:gas-rho}, the jump of $\varrho$ at $\lambda_0$ is at most
\begin{equation*}
C(1+\lambda_0)\re^{\beta-\lambda_0^2}.
\]
Moreover, $|\mathcal G|\le 1$, and since $\mathcal G$ is even and monotone on $[0,\infty)$,
\begin{equation*}
\int_\mathbb R|\mathcal G'|\,\rd\lambda=2g_\gamma(-\beta)\le 2.
\end{equation*}
This yields
\begin{equation*}
E_2=c_\gamma^2\,\mathcal E[\mathcal G]+\mathcal O(\re^{-\beta/2}).
\end{equation*}

For a Schwartz function $f$, integrating by parts in the first half of \eqref{eq:E-functional} and changing variables in the second half gives
\begin{equation}\label{eq:E-log}
\mathcal E[f]=\iint_{\mathbb R^2}f'(\lambda)f'(\mu)\ln|\lambda-\mu|\,\rd\lambda\,\rd\mu.
\end{equation}
Here some decay of $f'$ is required. Mere continuity together with $f(\pm\infty)=0$ is not sufficient. Indeed, take $0\neq\psi\in C_c^\infty((-\tfrac14,\tfrac14))$ and set
\begin{equation*}
f(\lambda)=\sum_{n\ge 1}n^{-1/2}\psi(\lambda-3n).
\end{equation*}
Then $f$ is smooth and vanishes at $\pm\infty$, but the diagonal blocks with $\lambda,\mu\in 3n+\operatorname{supp}\psi$ contribute
\begin{equation*}
C\sum_n n^{-1}=\infty
\end{equation*}
to the absolute integral on the right-hand side of \eqref{eq:E-log}. On the other hand, $\mathcal G$ is a Schwartz function: $g_\gamma$ is smooth, tends to $1$ at $-\infty$, and for every $j$,
\begin{equation*}
g_\gamma^{(j)}(s)=\mathcal O(\re^{-s})
\end{equation*}
as $s\to+\infty$. Therefore \eqref{eq:E-log} applies to $\mathcal G$.

For a bounded continuous function $F$,
\begin{equation*}
 \int_\R F(\lambda)\mathcal G'(\lambda)\,\rd\lambda
 =\int_{-\beta}^\infty
    \bigl(F(-r(s))-F(r(s))\bigr)\mathsf w_\gamma(s)\,\rd s.
\end{equation*}
The same substitution applies to the absolutely integrable logarithmic kernel in \eqref{eq:E-log}.

The two logarithmic factors are related by
\begin{equation*}
\ln|r-r'|=\ln|s-s'|-\ln(r+r'),\quad r=r(s),\ r'=r(s').
\end{equation*}
Summing over the four sign combinations, we obtain
\begin{equation*}
\mathcal E[\mathcal G]
=2\iint_{(-\beta,\infty)^2}\mathsf w_\gamma(s)\mathsf w_\gamma(s')
\bigl[\ln|s-s'|-2\ln(r+r')\bigr]\rd s\,\rd s'.
\end{equation*}
On the region $|s|,|s'|\le\beta/2$,
\begin{equation*}
\ln(r+r')=\ln(2\sqrt\beta)+\mathcal O\bigl((|s|+|s'|)/\beta\bigr).
\end{equation*}
Outside this square, at least one of the two weights is $\mathcal O(\re^{-\beta/2})$. Since also
\begin{equation*}
\int_{-\beta}^\infty\mathsf w_\gamma=1+\mathcal O(\re^{-\beta}),
\end{equation*}
we have
\begin{equation*}
\mathcal E[\mathcal G]=2\hat{E}_\gamma-2\ln(4\beta)+\mathcal O(\beta^{-1}),
\end{equation*}
and hence
\begin{equation*}
E_2=\frac{(\ln\gamma)^2}{2\pi^2}\bigl(\ln(4\beta)-\hat{E}_\gamma\bigr)+\mathcal O(\beta^{-1}),
\end{equation*}
because $c_\gamma^2=-(\ln\gamma)^2/(4\pi^2)$. Multiplying all factors together recovers \eqref{eq:gas-amp}.

\end{proof}

\begin{corollary}\label{cor:gas-lowT}
Fix $\mu>0$, $h\in\mathbb R$, and $k_0>\sqrt{2\mu}$, and set
\begin{equation*}
\gamma=1+\re^{2h},\quad n=\frac{\sqrt\mu}{\pi}.
\end{equation*}
Then there exists $T_0>0$ such that for $0<T<T_0$, the assumptions of \cref{thm:gas} hold, $h<h_c$, and
\begin{equation}\label{eq:G-lowT-precise}
G^+(x,t)=\re^{\ri(\mu-B)t}\,G_0(x,t)\,\re^{-x\hat{r}_T}\,(2Tt)^{\tau_T-\tau_T^2/2}\,\mathcal Q_T\Bigl(1+\mathcal O\Bigl(\frac{\ln^2 t}{t}\Bigr)\Bigr),\quad t\to\infty,
\end{equation}
where
\begin{gather*}
G_0(x,t)=\frac{\re^{-\ri\pi/4}}{2\sqrt{\pi t}}\,\re^{\ri x^2/(4t)},\quad
\hat{r}_T=-\frac{T}{4k_0}\,S(1/\gamma),\\
\tau_T=\tau_0(1/\gamma),\quad \mathcal Q_T=\sqrt{2\pi}\,\re^{\ri\pi/4}\mathcal K(1/\gamma).
\end{gather*}
As $T\to0^+$, we have
\begin{gather}
\hat{r}_T=n\ln\gamma+\frac{T\ln\gamma\,\ln(1+\re^{-2h})}{4\pi\sqrt\mu}+\mathcal O(T^2),\quad
\tau_T\in\ri\mathbb R,\quad|\tau_T|\le\re^{-c/T},\label{eq:gas-rT}\\
\mathcal Q_T=\Bigl(\frac{k_0-\sqrt\mu}{k_0+\sqrt\mu}\Bigr)^{\ri\ln\gamma/\pi}\Bigl(\frac{4\mu}{T}\Bigr)^{(\ln\gamma)^2/(2\pi^2)}\re^{-(\ln\gamma)^2\hat{E}_\gamma/(2\pi^2)}\bigl(1+\mathcal O(T)\bigr).\label{eq:gas-QT}
\end{gather}

\end{corollary}

\begin{proof}
We have
\begin{equation*}
\lambda_0=\frac{k_0}{\sqrt T}\to\infty
\end{equation*}
and
\begin{equation*}
T\Delta=k_0^2-2\mu-2T\ln(2\cosh h)\to k_0^2-2\mu>0.
\end{equation*}
Hence \eqref{eq:gap} holds for small $T$. Taking into account $Th\to0$ and $Th_c\to k_0^2/4$, we also have $h<h_c$. By \cref{thm:gas}(ii),
\begin{equation*}
G^+=\sqrt T\,\re^{\ri\Theta+\hat tS(\zp)}\,(4\hat t)^{-(1-\tau_T)^2/2}\,\mathcal K(\zp)
\Bigl(1+\mathcal O\Bigl(\frac{\ln^2\hat t}{\hat t}\Bigr)\Bigr),
\end{equation*}
where
\begin{equation*}
\Theta=2\hat t\bigl(\beta-h-\ln(2\cosh h)+\lambda_0^2\bigr).
\end{equation*}
By \eqref{eq:gas-resc},
\begin{equation*}
\Theta=(\mu-B)t+\frac{x^2}{4t},\quad 4\hat t=2Tt,
\end{equation*}
and
\begin{equation*}
\sqrt T\,(2Tt)^{-1/2}\,\re^{\ri x^2/(4t)}\,\mathcal K(\zp)=G_0(x,t)\,\mathcal Q_T.
\end{equation*}
Together with
\begin{equation*}
\hat tS(\zp)=-x\hat{r}_T,
\end{equation*}
this yields \eqref{eq:G-lowT-precise}.

The expansion of $\hat{r}_T$ follows from \eqref{eq:gas-rate-err} together with \eqref{eq:gas-Sommerfeld}; the error in \eqref{eq:gas-rate-err} is exponentially small in $1/T$. For $\zp\in(0,1)$, the quantity $\tau_0(\zp)$ is purely imaginary, and $\beta\ge\mu/T$ converts the estimate from \cref{lem:gas-amp} into the bound in \eqref{eq:gas-rT}. Finally, \cref{lem:gas-amp} applies as $\beta\to\infty$ with
\begin{equation*}
\lambda_0^2-2\beta=\Delta>0.
\end{equation*}
Since
\begin{equation*}
T\beta=\mu+T\ln(2\cosh h),
\end{equation*}
we have
\begin{equation*}
\frac{\lambda_0-\sqrt\beta}{\lambda_0+\sqrt\beta}
=\frac{k_0-\sqrt{T\beta}}{k_0+\sqrt{T\beta}}
=\frac{k_0-\sqrt\mu}{k_0+\sqrt\mu}\bigl(1+\mathcal O(T)\bigr),
\end{equation*}
and
\begin{equation*}
4\beta=\frac{4\mu}{T}\bigl(1+\mathcal O(T)\bigr),
\end{equation*}
which gives \eqref{eq:gas-QT}.

\end{proof}

\subsection{Comparison with the zero-temperature result of Cheianov and Zvonarev}\label{subsec:CZ}
Cheianov and Zvonarev \cite{CZ04b} first take $T\to0$ with $B=0$, and then send $x,t\to\infty$. In units with $\mu=1$, their result in the spacelike region $x>2t$ reads
\begin{equation}\label{eq:CZ}
G^+(x,t)=-\overline{G^-(x,t)}+\re^{\ri t}\,G_0(x,t)\,\re^{-x\ln2/\pi}\,\re^{C_{\rm CZ}}\,
\bigl(x^2-4t^2\bigr)^{(\ln2)^2/4\pi^2}\Bigl(\frac{x-2t}{x+2t}\Bigr)^{\ri\ln2/\pi}\bigl(1+o(1)\bigr),
\end{equation}
where $G^-$ denotes the hole propagator, i.e., a sum of two Fermi-edge terms sharing the same exponential order, and $C_{\rm CZ}$ is an explicit constant given by an integral involving logarithms of $\Gamma$-functions. For comparison, take $\mu=1$, $h=0$ and $k_0>\sqrt{2}$ in \cref{cor:gas-lowT}, so that $\gamma=2$. Since $k_0=x/(2t)$,
\begin{equation*}
\frac{k_0-1}{k_0+1}=\frac{x-2t}{x+2t},\quad \lim_{T\to0}\hat{r}_T=\frac{\ln2}{\pi}.
\end{equation*}
In these units the free term has the same oscillating power, and the limiting exponential rate agrees. To compare the factors multiplying this term, we need the normalisation of \eqref{eq:frakE}. For $\gamma>1$, set $a=\ln\gamma$, $y=a/(2\pi)$, and $\mathcal B(y)=G(1+\ri y)G(1-\ri y)$. We claim that
\begin{equation}\label{eq:barnes-energy}
 \hat E_\gamma=\ln(2\pi)-y^{-2}\ln\mathcal B(y).
\end{equation}
Indeed, for $F(s)=\re^s/(1+\re^s)$, the density in \eqref{eq:gas-gw} is $[F(s+a)-F(s)]/a$. With Fourier convention $\widehat f(v)=\int_\mathbb R \re^{\ri vs}f(s)\,\rd s$, the beta integral gives $\widehat{F'}(v)=\Gamma(1+\ri v)\Gamma(1-\ri v)=\pi v/\sinh(\pi v)$. Averaging translates yields
\begin{equation*}
 |\widehat{\mathsf w_\gamma}(v)|^2=
 \left(\frac{\pi v}{\sinh\pi v}\right)^2
 \left(\frac{\sin(av/2)}{av/2}\right)^2,\quad
 \hat E_\gamma=\int_0^\infty\frac{\re^{-v}-|\widehat{\mathsf w_\gamma}(v)|^2}{v}\,\rd v.
\end{equation*}
To prove the second identity, first insert $\re^{-\epsilon v}$ on the cosine term in the Frullani representation of the logarithm. This gives the kernel $\tfrac12\ln(\epsilon^2+(s-s')^2)$. The bounded densities with exponential tails control the logarithmic singularity and the tails. On the Fourier side, for $0<\epsilon<1$, the numerator is uniformly $O(v)$ near zero and decays exponentially at infinity.

Let $E_0$ denote the energy of $F'$. Inserting the factor $v^q$ with $q>0$ and using the expansion
\begin{equation*}
\frac{1}{\sinh^2(\pi v)}=4\sum_{n\ge1} n\re^{-2\pi nv},
\end{equation*}
we obtain
\begin{equation*}
 E_0=\lim_{q\downarrow0}\{\Gamma(q)-(2\pi)^{-q}\Gamma(q+2)\zeta_{\rm R}(q+1)\}
 =\ln(2\pi)-1-\gamma_{\rm E},
\end{equation*}
where $\zeta_{\rm R}$ is the Riemann zeta function and $\gamma_{\rm E}$ is Euler's constant. In $\hat E_\gamma-E_0$, the expanded integrand is nonnegative because $|\sin v|\le|v|$. Termwise integration using
\begin{equation*}
\int_0^\infty\re^{-cv}(1-\cos av)\,\frac{\rd v}{v}
 =\tfrac12\ln(1+a^2/c^2)
\end{equation*}
gives
\begin{equation*}
 \hat E_\gamma-E_0=\sum_{n=1}^\infty
 \left[\frac1n-\frac n{y^2}\ln(1+y^2/n^2)\right].
\end{equation*}
On the other hand, the Barnes product \cite[Eq.~(5.17.3)]{DLMF} gives
\begin{equation*}
\ln\mathcal B(y)=(1+\gamma_{\rm E})y^2+
\sum_{n\ge1}\left[n\ln(1+y^2/n^2)-y^2/n\right],
\end{equation*}
which proves \eqref{eq:barnes-energy}.

Now take $\gamma=2$. In the notation of \cite[(4.17), (4.19), (6.24)]{CZ04b}, we have
\begin{equation*}
C_{\rm CZ}=C(\ri\ln2)=2\ln\mathcal B(y)+2y^2\ln2.
\end{equation*}
Indeed, setting $s=\eta/(2\pi)$, the derivative with respect to $s$ of
\begin{equation*}
2\ln[G(1+s)G(1-s)]-2s^2\ln2
\end{equation*}
is
\begin{equation*}
2s[\psi(1+s)+\psi(1-s)-2-2\ln2],
\end{equation*}
while the constant term at $s=0$ vanishes. Consequently,
\begin{equation}\label{eq:thermal-length}
 (4/T)^{2y^2}\re^{-2y^2\hat E_2}
 =\re^{C_{\rm CZ}}(\pi T)^{-2y^2},\quad
 y=\frac{\ln2}{2\pi}.
\end{equation}
For this factor in \eqref{eq:CZ}, the exact length substitution is
\begin{equation*}
\sqrt{x^2-4t^2}\mapsto\frac{1}{\pi T}.
\end{equation*}
The comparison is between coefficients. In \cref{cor:gas-lowT}, we first take the large-time limit at fixed $T$, and then expand the coefficients at fixed $h$ as $T\downarrow0$, so that $B=Th\to0$.

The Fermi-edge term $-\overline{G^-}$ in \eqref{eq:CZ} does not appear in the leading pole contribution in \eqref{eq:G-lowT-precise}.

% ====================================================================
\section{The field correlation of the impenetrable Bose gas}\label{sec:bose}
In this section, we derive the Bose amplitude in two equivalent forms.

\subsection{The Fredholm series and its exact convergence condition}\label{subsec:bo-series}
Fix $x\in\mathbb R$ and $t>0$. In the notation of \cite{GKMW26}, set
\begin{equation*}
 e(q)=\re^{\ri(tq^2-xq)/2},\quad
 F(q)=\operatorname{erf}\bigl(\re^{-\ri\pi/4}\sqrt t\,(q-s)\bigr),\quad
 E(q)=\tfrac12 e(q)^{-1}F(q),
\end{equation*}
and
\begin{equation}
 V(k,q)=\frac{2\vartheta(q)}{\pi\ri}\,
 \frac{E(k)e(q)-E(q)e(k)}{k-q},\quad
 P(k,q)=\frac{2}{\pi}\vartheta(q) E(k)E(q).
 \label{eq:bo-kernel}
\end{equation}
Before multiplying by the filling function, extend the divided difference to $k=q$. For
\begin{equation*}
K_b=V+bP,
\end{equation*}
the normalisation is
\begin{equation}\label{eq:bo-rep}
\begin{aligned}
 D_\vartheta(b)&=1+\sum_{n\ge1}\frac{1}{n!}\int_{\mathbb R^n}
  \det[K_b(q_j,q_k)]_{j,k=1}^n\prod_{j=1}^n\rd q_j,\\
 g_\vartheta(x,t)&=G_0(x,t)D_\vartheta(0)+D_\vartheta'(0),
\end{aligned}
\end{equation}
where
\begin{equation*}
 G_0(x,t)=\int_{\mathbb R} e(q)^{-2}\frac{\rd q}{2\pi}
 =\frac{\re^{\ri ts^2-\ri\pi/4}}{2\sqrt{\pi t}}.
\end{equation*}
The prime on $D_\vartheta$ denotes differentiation with respect to $b$. Since $P$ has rank-one form, each integrand is affine in $b$. Absolute convergence means that the integrals of the absolute values, including $1/n!$, are summable. For the combined series, $G_0+\partial_b$ is applied at $b=0$.

\begin{proof}[Proof of \cref{thm:bose}\textup{(i)}]
By the Fresnel integral,
\begin{equation*}
 F'(q)=2\re^{-\ri\pi/4}\sqrt{t/\pi}\,\re^{\ri t(q-s)^2},\quad
 F(q)=\sgn(q-s)+O_t(|q-s|^{-1})\quad (|q|\to\infty).
\end{equation*}
Hence $e,E$ are bounded on $\mathbb R$, and
\begin{equation*}
|e'|+|E'|\le C_{x,t}(1+|q|).
\end{equation*}
When $|k-q|\le1$, estimate the numerator in \eqref{eq:bo-kernel} by the derivative; otherwise use boundedness. For $|b|\le B$,
\begin{equation}\label{eq:bo-column}
 |K_b(k,q)|\le C_{x,t,B}(1+|q|)\vartheta(q),\quad
 \frac{1}{n!}\int_{\mathbb R^n}|\det[K_b(q_j,q_k)]|\,\rd^nq
 \le\frac{n^{n/2}}{n!}(C_{x,t,B}M_1)^n.
\end{equation}
The second inequality follows by applying Hadamard's inequality to the columns of the matrix. Stirling's formula shows that this bound is summable. Applying the Cauchy integral formula on a larger $b$-disk, the series for all derivatives is also summable.

Conversely, since
\begin{equation*}
e'/e=\ri t(q-s),
\end{equation*}
we have
\begin{equation}\label{eq:bo-diag}
 V(q,q)=\frac{\vartheta(q)}{\pi\ri}\bigl(F'(q)-2\ri t(q-s)F(q)\bigr)
 =-\frac{2t}{\pi}|q-s|\vartheta(q)+O_{x,t}(\vartheta(q)).
\end{equation}
Because $|P(q,q)|\le C_{x,t}\vartheta(q)$ and $G_0\ne0$, on both tails $|V(q,q)+bP(q,q)|$ and $|G_0V(q,q)+P(q,q)|$ are bounded below by positive multiples of $|q|\vartheta(q)$. Therefore the $n=1$ integral forces \eqref{eq:bo-moment} to be finite.
\end{proof}

In particular, the decay $O(|q|^{-2-\delta})$ suffices for any $\delta>0$, while an $o$ condition exactly at exponent two is not enough. For $0<a<1/2$ and $\rho>0$,
\begin{equation}\label{eq:bo-border}
 \vartheta_\rho(q)=\frac{a}{(1+q^2)\{\ln(\re+q^2)\}^{\rho}}
\end{equation}
is $o(|q|^{-2})$, and its first moment is finite if and only if $\rho>1$.

If $0\le\vartheta_j\le\vartheta$, $\vartheta_j\to\vartheta$ almost everywhere, and $M_1(\vartheta)<\infty$, then the columnwise estimates provide an integrable majorant for each determinant and a summable majorant for the series. Hence
\begin{equation}\label{eq:bo-cont}
 D_{\vartheta_j}(b)\longrightarrow D_\vartheta(b)\quad\text{locally uniformly in }b,
 \quad g_{\vartheta_j}(x,t)\longrightarrow g_\vartheta(x,t).
\end{equation}
Here $x,t$ are fixed.

\subsection{A regularised thermodynamic limit}\label{subsec:bo-volume}
We start from the finite-volume form factors in \cite[Appendix~A]{GKMW26}. In this subsection, $L$ denotes the length of the system. Let $k_1,\ldots,k_N$ be distinct occupied momenta in
\begin{equation*}
B_{N,L}=\{k:\re^{-\ri kL}(-1)^N=-1\},
\end{equation*}
and set
\begin{equation*}
 \mu_L=\frac{2\pi}{L}\sum_{j=1}^N\delta_{k_j},\quad
 m(q)=1+|q|.
\end{equation*}

\begin{proposition}\label{prop:bo-volume}
Let $M_1(\vartheta)<\infty$. Suppose that, as finite measures, $m\mu_L$ converges weakly to
\begin{equation*}
m(q)\vartheta(q)\,\rd q
\end{equation*}
when tested against bounded continuous functions, and that
\begin{equation*}
\max_j|k_j|\le C\sqrt L
\end{equation*}
for some fixed $C$. Then, for every fixed $d>0$, the impenetrable finite-volume correlation function at time
\begin{equation*}
t-\ri d/L
\end{equation*}
tends to \eqref{eq:bo-rep} as $L\to\infty$ for every $x\in\mathbb R$ and $t>0$. This limit also agrees with the one obtained by first taking the volume limit with bounded occupied momenta and a fixed positive time regulator, then removing the regulator, and finally sending the momentum cutoff to infinity.
\end{proposition}

\begin{proof}
Let $\delta=d/L$, and expand the determinant in \cite[Eqs.~(A.12), (A.19)-(A.23)]{GKMW26} against $\mu_L$. On $v\in\R\pm\ri a$, $0<a<d/t^2$, replacing $(1-(-1)^N\re^{-\ri Lv})^{-1}$ by $0$ and $1$, respectively, in the contour integrals incurs an error, even after one momentum derivative, of
\begin{equation*}
 O\left(\re^{-aL}\int_\R\re^{-\delta r^2+2ta|r|}\,\rd r\right)
 =O\left(\sqrt L\,\re^{-(a-t^2a^2/d)L}\right).
\end{equation*}
Gaussian integration as in \cref{lem:gas-C} gives the functions of \cref{subsec:bo-series} at $t-\ri\delta$. Write $e_u,F_u=\operatorname{erf}(z_u)$ for $e,F$ at $t-\ri u$. For $|q|\le C\sqrt L$ and $0\le u\le\delta$, we have
\begin{equation*}
|\re^{-z_u^2}|\le|e_u|^2=\re^{uq^2}\le\re^{dC^2},
\quad
\partial_u z_u=O(m(q)).
\end{equation*}
Thus
\begin{equation*}
F_\delta=F+O(\delta m(q)),
\quad
F_\delta'=O(1).
\end{equation*}
As in \eqref{eq:bo-column}, the kernels are bounded by $C_Bm(q)$ and converge locally uniformly, including on the diagonal.

Weak convergence and tightness of $m\mu_L$ give termwise convergence. The Hadamard bound \eqref{eq:bo-column} permits summation and differentiation at $b=0$, yielding \eqref{eq:bo-rep}. The same argument at fixed cutoff and regulator, followed by compact convergence and \eqref{eq:bo-cont}, gives the iterated limit.
\end{proof}

\subsection{From a real moment to the strip estimates}\label{subsec:bo-strip}
\begin{lemma}\label{lem:bo-strip}
Assume that $\vartheta$ is bounded and holomorphic in $|\operatorname{Im}q|<w_*$, that $\vartheta\ge0$ on $\R$, and that $M_1(\vartheta)<\infty$. Then for every $0<w<w_*/2$,
\begin{equation}\label{eq:bo-strip}
 \sup_{|y|\le w}\int_\R|\vartheta(q+\ri y)|\ln(2+|q|)\,\rd q<\infty,\quad
 \lim_{|q|\to\infty}\sup_{|y|\le w}|\vartheta(q+\ri y)|=0.
\end{equation}
\end{lemma}
\begin{proof}
Fix $2w<h<w_*$, let $I_R=\{q:R\le|q|\le2R\}$ with $R\ge2$, and take any measurable function $f$ on $I_R$ with $|f|\le1$. Apply the three-lines theorem to
\begin{equation*}
 H(z)=\re^{-z^2}\int_{I_R}f(q)\vartheta(q+z)\,\rd q.
\end{equation*}
On the real axis, $|H(a)|\le C/R$. Indeed, if $|a|\le R/2$, then $|q+a|\ge R/2$; if $|a|>R/2$, use $\re^{-a^2}\|\vartheta\|_1$. At heights $\pm h$, boundedness gives $|H|\le CR$. Interpolating separately above and below $\R$ and taking the supremum over $f$ yields
\begin{equation*}
 \int_{I_R}|\vartheta(q+\ri y)|\,\rd q\le C R^{-1+2|y|/h},
 \quad |y|\le h.
\end{equation*}
For $w<w'<h/2$, the dyadic sum with logarithmic weight converges uniformly up to height $w'$. Applying the submean inequality on disks of radius $w'-w$ then gives uniform decay in the smaller strip.
\end{proof}

In the remainder of the proof, assume that the hypotheses of \cref{thm:bose}(ii) hold. Take $X=2t$ as the large parameter in \eqref{eq:GKM-e} and set
\begin{equation}\label{eq:bo-phase}
 u_s(q)=sq-q^2/2,\quad \lambda_0=s,\quad g=0,\quad \nu=1/2.
\end{equation}
Then $u_s''=-1$ and
\begin{equation*}
\operatorname{Im}u_s(q\pm\ri y)=\pm y(s-q),
\end{equation*}
so that \ref{A1} holds with $\eta=1$. Condition \ref{A2} is immediate. The second integral in \eqref{eq:A3} is bounded by $(1+|s|+\sigma_0)M_1$, and \cref{lem:bo-strip} gives the rest of \ref{A3}. Continuity and decay imply $\sup_\R\vartheta<1/2$. By Cauchy's estimate, the strip may be shrunk so that $1-2\vartheta$ and $1-\vartheta$ have uniformly positive real parts. Since $\varphi_\ell=\varphi_r=1-2\vartheta$, this proves \ref{A4}. On $\R$ the logarithm is real-valued, and $\tau(q)=-\ri\omega_\vartheta(q)$, which verifies \ref{A5}. The bounds and margins in \eqref{eq:data-norms} are uniform for $s$ in any fixed compact subset of $\mathbb R$.

\subsection{The first minor and its complex amplitude}\label{subsec:bo-minor}
For $q\ne s$, set
\begin{equation}\label{eq:bo-L}
 L_s(q)=-\frac{\ri}{2}\sgn(s-q)\omega_\vartheta(q),\quad
 \ell_s=-\int_\R L_s'(q)\ln|q-s|\,\rd q,\quad \kappa_s=\re^{\ell_s}.
\end{equation}
In what follows, the derivatives of $L_s$ are defined separately on the two half-lines. Define
\begin{equation}\label{eq:bo-E}
 \mathcal E_{1,s}=\int_\R L_s(q)\frac{\vartheta'(q)}{\vartheta(q)}\,\rd q,
 \quad
 \mathcal E_{2,s}=\frac12\iint_{\R^2}
 \frac{L_s'(q)L_s(r)-L_s(q)L_s'(r)}{q-r}\,\rd q\,\rd r.
\end{equation}
At a zero, the first integral uses the continuous quotient $\ln(1-2v)/v\to-2$ on each side. The estimates in \cref{lem:M,lem:A-eps} imply absolute convergence. The amplitude in \eqref{eq:bo-main} is
\begin{equation}\label{eq:bo-K}
\begin{aligned}
 \mathcal K_\vartheta(s)
 &=\frac{\sqrt{2\pi}\,\re^{\ri\pi/4}}{4}\,
 \frac{G(\tau_s)}{\vartheta(s)}(2\pi)^{-\tau_s/2}\\
 &\quad{}\times\exp\Bigl\{-\frac{\ri\pi\tau_s}{2}
 +\frac{\ri\pi\tau_s^2}{4}+(\tau_s-2)\ell_s+
 \mathcal E_{1,s}+\mathcal E_{2,s}\Bigr\}.
\end{aligned}
\end{equation}
When $\vartheta(s)=0$, the quotient $G(\tau_s)/\vartheta(s)$ is assigned the value $-2\ri/\pi$. In particular, the identically zero filling gives $g_0=G_0$, with the free phase and normalisation in \eqref{eq:bo-rep}.

\begin{proof}[Proof of \cref{thm:bose}\textup{(ii)}]
By \eqref{eq:bo-phase},
\begin{equation*}
e=\re^{-\ri Xu_s/2},\quad
E=-e C_--e^{-1}/2.
\end{equation*}
Using the calculation in \cref{lem:gas-C} with $\hat t=t/2$ and $\lambda_0=s$, and using the oddness of the error function, we obtain
\begin{equation*}
C_-=-e^{-2}(1+F)/2.
\end{equation*}
Hence
\begin{equation*}
E=e^{-1}F/2,
\end{equation*}
which agrees with \eqref{eq:bo-kernel}. Substituting $\sin(\pi\nu)=1$ into \eqref{eq:GKM-kernel} recovers $V$. The corresponding rank-one term is
\begin{equation*}
P(k,q)=2E(k)\vartheta(q)E(q)/\pi.
\end{equation*}

\smallskip\noindent\textit{The determinant.}
For $\varepsilon>0$, set
\begin{equation*}
\vartheta_\varepsilon(q)=\vartheta(q)\re^{-\varepsilon q^2},
\end{equation*}
and attach the subscript $\varepsilon$ to the associated quantities. In what follows, this subscript is suppressed on the right-hand sides. For every $\varepsilon>0$, the filling satisfies \eqref{eq:qual-decay}. By \cref{lem:reg}, the bounds in \eqref{eq:data-norms} are uniform for all sufficiently small $\varepsilon$. Since $L=L_s$ and $u_s'=s-q$, we have
\begin{equation*}
 -\ri X\int_\R L_s(q)u_s'(q)\,\rd q=-t\alpha_\vartheta(s).
\end{equation*}
Using $\ln(-\ri)=-\ri\pi/2$, \cref{thm:constant} gives
\begin{equation}\label{eq:bo-det}
\begin{aligned}
 D_{\vartheta_\varepsilon}(0)
 &=(2t)^{-\tau_s^2/2}\re^{-t\alpha_\vartheta(s)}
 \frac{G(1+\tau_s)}{(2\pi)^{\tau_s/2}}\,
 \re^{\ri\pi\tau_s^2/4+\tau_s\ell_s+\mathcal E_{1,s}+\mathcal E_{2,s}}
 (1+O(r_t)),\\
 &\hspace{40mm} r_t=t^{-1}\ln^2t.
\end{aligned}
\end{equation}
In particular, the determinant is nonzero above a common time threshold.

\smallskip\noindent\textit{The coefficient at infinity.}
For the regularised weight, the weighted operators in \cref{sec:dynamic} are trace class. With the same $\rho$ as there, the conjugated rank-one factors $\rho E$ and $\vartheta_\varepsilon E/\rho$ both belong to $L^2$. Differentiation of the determinant yields
\begin{equation}\label{eq:bo-trace}
 \frac{g_{\vartheta_\varepsilon}(2st,t)}{D_{\vartheta_\varepsilon}(0)}
 =G_0+\frac2\pi\int_\R\vartheta_\varepsilon(q)E(q)
           [(I+V_\varepsilon)^{-1}E](q)\,\rd q
 =\ri\lim_{\lambda\to\infty}\lambda\widetilde\chi_{12}(\lambda).
\end{equation}
Here the inverse is understood after conjugation. To verify the last equality, by \eqref{eq:GKM-e} and the Cauchy representation in \cref{lem:gas-minor-chi}, the integral with its coefficient equals $\ri\lim_{\lambda\to\infty}\lambda\chi_{12}(\lambda)$. The difference
\begin{equation*}
\widetilde\chi_{12}=\chi_{12}-\chi_{11}\mathcal C
\end{equation*}
contributes $G_0$, because $\chi_{11}\to1$ and
\begin{equation*}
\lim_{\lambda\to\infty}\lambda\mathcal C=\ri G_0.
\end{equation*}
These limits may be taken along the positive imaginary axis.

Outside the lenses,
\begin{equation*}
\widetilde\chi=\Pi\alpha^{-\sigma_3},
\quad \alpha\to1.
\end{equation*}
The conjugation in \cref{sec:dynamic} multiplies the $(1,2)$ entry of $\widehat\Pi$ by $\re^{\ri ts^2}(2t)^{\tau_s}$. At the saddle,
\begin{equation*}
\hat\omega(s)=1/\sqrt2.
\end{equation*}
Therefore, the first coefficient in \eqref{eq:Pi-exp} contributes $p_{12}/\sqrt t$. By the parity in \eqref{eq:P-full} and the recursion \eqref{eq:Pin}, the second and fourth orders are diagonal. By \eqref{eq:cnk}, the third-order residue is $O(t^{-3/2}\ln^2t)$, and by \eqref{eq:Pi-inf}, the remaining coefficient is $O(t^{-9/4})$.
Thus
\begin{equation}\label{eq:bo-coeff}
 \lim_{\lambda\to\infty}\lambda\widetilde\chi_{12}(\lambda)
 =\frac{\re^{\ri ts^2}(2t)^{\tau_s}}{\sqrt t}
 \bigl(p_{12}(\tau_s,m_0)+O(r_t)\bigr).
\end{equation}
The additive error here depends only on the common bounds in \cref{prop:Pi}.

By \eqref{eq:mn}, after removing the factor $\re^{\ri ts^2}(2t)^{\tau_s}$, we have
\begin{equation*}
 m_0=(1-\vartheta(s))\re^{-2\ell_s}2^{-\tau_s},\quad
 n_0=-4\vartheta(s)\re^{2\ell_s}2^{\tau_s}.
\end{equation*}
Substituting this into the expression following \eqref{eq:P-exp} gives
\begin{equation}\label{eq:bo-p12}
 p_{12}=-\frac{\sqrt\pi}{4}
 \re^{3\pi\ri/4-\ri\pi\tau_s/2-2\ell_s}
 \frac{\tau_s}{\vartheta(s)\Gamma(1+\tau_s)}.
\end{equation}
To pass to a relative error, note that $\ell_s$ is purely imaginary and that at zero filling
\begin{equation*}
\frac{\tau_s}{\vartheta(s)}\to-\frac{2\ri}{\pi}.
\end{equation*}
The modulus of the right-hand side is a positive continuous function of $\vartheta_\varepsilon(s)\in[0,\sup_\R\vartheta]$, and this interval is a compact subinterval of $[0,1/2)$. This provides a common positive lower bound, including at zeros.

\smallskip\noindent\textit{Removal of the Gaussian.}
Multiplying \eqref{eq:bo-det} and \eqref{eq:bo-coeff}, and then multiplying by the factor $\ri$ in \eqref{eq:bo-trace}, yields \eqref{eq:bo-main} for $\vartheta_\varepsilon$. The recursion together with $G(1)=1$ gives the continuation stated in \eqref{eq:bo-K}. Since $G$ has no other zeros on the imaginary axis, this amplitude never vanishes.

Restore the subscripts and denote the leading term of \eqref{eq:bo-main} by $B_\vartheta(s,t)$. For a fixed compact set $J$ of rays, the above computation gives
\begin{equation*}
 |g_{\vartheta_\varepsilon}(2st,t)-B_{\vartheta_\varepsilon}(s,t)|
 \le C_J r_t |B_{\vartheta_\varepsilon}(s,t)|,
 \quad s\in J,\quad t\ge t_J,\quad 0<\varepsilon\le\varepsilon_1.
\end{equation*}
For each such $s,t$, the corresponding minor converges by \eqref{eq:bo-cont}. Using the bound $\omega_{\vartheta_\varepsilon}\le C\vartheta$ together with \eqref{eq:bo-moment} yields convergence of the rate. The majorants in the proof of \cref{lem:A-eps} give convergence of $\ell_s,\mathcal E_{1,s},\mathcal E_{2,s}$, while all remaining factors are continuous. Letting $\varepsilon\downarrow0$ in this inequality, the constants $C_J,t_J$ can still be kept fixed for every $s\in J$.
\end{proof}
\subsection{Comparison of the two normalisations}\label{subsec:bo-match}
We verify directly that the amplitude reduces to the form in \cite{GKMW26}. Set
\begin{equation*}
\omega=\omega_\vartheta,\quad S_s(q)=\sgn(s-q),
\end{equation*}
and
\begin{equation*}
 \phi_s(q)=\int_\R S_s(r)\omega'(r)\ln|r-q|\,\rd r,\quad
 y=\vartheta(s),\quad z=\tau_s.
\end{equation*}
Then,
\begin{equation*}
\ell_s=\frac{\ri\phi_s(s)}{2}.
\end{equation*}
Since
\begin{equation*}
\partial_q\operatorname{Li}_2(2\vartheta)
=-\ln(1-2\vartheta)\frac{\vartheta'}{\vartheta},
\end{equation*}
integration over the two half-lines gives
\begin{equation}\label{eq:bo-eval}
 \mathcal E_{1,s}=-\frac{\ri}{\pi}\operatorname{Li}_2(2y),\quad
 \mathcal E_{2,s}=z\ell_s-\frac14\int_\R S_s(q)\omega'(q)\phi_s(q)\,\rd q.
\end{equation}
To prove the second identity, replace $1/(q-r)$ in \eqref{eq:bo-E} by $H_\delta'(q-r)$, where
\begin{equation*}
H_\delta(v)=\frac12\ln(v^2+\delta^2).
\end{equation*}
By antisymmetry, the resulting expression is
\begin{equation*}
\int L_s'(q)\int L_s(r)H_\delta'(q-r)\,\rd r\,\rd q.
\end{equation*}
Integrating by parts separately on the two sides of $s$, the inner integral becomes
\begin{equation*}
 \int_\R L_s'(r)H_\delta(q-r)\,\rd r-zH_\delta(q-s).
\end{equation*}
Here the boundary term uses
\begin{equation*}
L_s(s-)-L_s(s+)=z.
\end{equation*}
To handle the integral at infinity, one may first insert a cutoff on $[-R,R]$ supported in $[-2R,2R]$ with derivative $O(R^{-1})$. By \cref{lem:M} and \eqref{eq:L-derivs}, the contribution of its derivative is $o(1)$. The original regularised integrand is controlled by the absolute integrand in \eqref{eq:bo-E}. After integration by parts, the local integrability of $|\ln|v||$ and the logarithmic moment of $|L_s'|$ allow one to let $\delta\downarrow0$, which proves \eqref{eq:bo-eval}.

For the factor depending only on $y$, set
\begin{equation*}
h(z)=1-\re^{-\ri\pi z}=2y.
\end{equation*}
Along $z\in-\ri[0,\infty)$, we have
\begin{align}
 T(z)&:=\frac{2^{-(1-z)^2/2}\sqrt{2\pi}\,\re^{\ri\pi/4}G(z)}
 {2h(z)(2\pi)^{z/2}}
 \exp\Bigl\{-\frac{\ri\pi z}{2}+\frac{\ri\pi z^2}{4}
             -\frac{\ri}{\pi}\operatorname{Li}_2(h(z))\Bigr\}\nonumber\\
 &=\frac{\re^{-\ri\pi/4}G((1+z)/2)^2G(1-z/2)G(2-z/2)}
 {2G(1/2)G(3/2)}.\label{eq:bo-barnes}
\end{align}
Differentiation of \cite[Eq.~(5.17.4)]{DLMF} gives
\begin{equation*}
\frac{G'(v)}{G(v)}=(v-1)\psi(v)+\tfrac12\ln(2\pi)-v+\tfrac12,
\end{equation*}
where $\psi=\Gamma'/\Gamma$. Since $\ln(1-h(z))=-\ri\pi z$ and
\begin{equation*}
\frac{h'}h=\frac{\pi}{2}\cot\frac{\pi z}{2}-\frac{\ri\pi}{2},
\end{equation*}
the logarithmic derivative of the first line of \eqref{eq:bo-barnes} is
\begin{equation*}
 \tfrac12-z+(z-1)\Bigl(\psi(z)-\ln2+\frac\pi2\cot\frac{\pi z}{2}\Bigr)
 =\tfrac12-z+\frac{z-1}{2}
 \Bigl(\psi\Bigl(\frac{1+z}{2}\Bigr)+\psi\Bigl(1-\frac z2\Bigr)\Bigr).
\end{equation*}
The equality uses duplication and reflection. By the recurrence relations for $\psi$, the last expression is the logarithmic derivative of the second line. Both sides tend to $\re^{-\ri\pi/4}/(2\sqrt\pi)$ at zero, which proves \eqref{eq:bo-barnes}.

Consequently,
\begin{equation}\label{eq:bo-match}
 2^{\gamma_s}\mathcal K_\vartheta(s)
 =\re^{-\ri\phi_s(s)} T(\tau_s)
 \exp\Bigl\{\omega(s)\phi_s(s)
 -\frac14\int_\R S_s(q)\omega'(q)\phi_s(q)\,\rd q\Bigr\}.
\end{equation}
Combining the first factor with $\re^{\ri ts^2}$ gives the phase in Eq.~(36) from \cite{GKMW26}.

\subsection{Algebraic tails and the dependence of the rate on the ray}\label{subsec:bo-ex}
For the family
\begin{equation}\label{eq:bo-example}
 \vartheta(q)=a(1+q^2/Q^2)^{-p/2},\quad 0<a<1/2,\quad Q>0,\quad p>0,
\end{equation}
the branch that is positive on $\R$ is holomorphic in $|\operatorname{Im}q|<Q$ and uniformly bounded on every narrower strip. Thus $p=2$ is the exact threshold for the absolute series. For $p<8$, the product $\vartheta^{1/4}|u_s'|^2$ grows like $a^{1/4}Q^{p/4}|q|^{2-p/4}$. For $p\le4$, even $\vartheta^{1/4}$ fails to be integrable. The borderline family \eqref{eq:bo-border} with $\rho>1$ also satisfies \cref{thm:bose}(ii). On a sufficiently narrow strip,
\begin{equation*}
\operatorname{Re}(\re+q^2)>1,
\end{equation*}
so the principal logarithm has positive real part, and the indicated power is holomorphic there.

For $p>2$, differentiating \eqref{eq:bo-data} gives
\begin{equation*}
\alpha_\vartheta''(s)=2\omega_\vartheta(s).
\end{equation*}
Hence the rate, viewed as a function of the ray, determines the filling through
\begin{equation*}
\vartheta(s)=\frac{1-\exp\{-\pi\alpha_\vartheta''(s)/2\}}{2}.
\end{equation*}
By evenness, for $s>0$,
\begin{equation}\label{eq:bo-rate-tail}
 \alpha_\vartheta(s)-s\int_\R\omega_\vartheta(q)\,\rd q
 =2\int_s^\infty(q-s)\omega_\vartheta(q)\,\rd q
 \sim\frac{4aQ^p}{\pi(p-1)(p-2)}s^{2-p}\quad (s\to+\infty).
\end{equation}
Indeed,
\begin{equation*}
\omega_\vartheta(q)\sim2aQ^p q^{-p}/\pi.
\end{equation*}

% ====================================================================
\section{Discussion}\label{sec:conclusion}
% ====================================================================

\subsection{Real zeros of \texorpdfstring{$\varphi_\ell$ and $\varphi_r$}{phi(l) and phi(r)}}
The real-pole configurations treated in \cite[Theorem~2]{GKM26} require additional analysis. Real poles of $L'$ affect the lens factorisation, and real zeros of the static symbol lead to Fisher-Hartwig singularities \cite{DIK11} outside \cref{thm:static}. A translation may also bring a saddle and a zero together. A uniform comparison through such a collision remains open here.

\subsection{The electron gas outside the gap region}
As $\Delta\downarrow0$, the available interval of logarithmic radii at the negative axis shrinks and the compact-set estimates for the minor need not be uniform. For $\Delta\le0$ the two slits of $\Omega_z$ touch or overlap. Any closed contour winding once about zero meets the excluded negative axis, so \cref{prop:gas-minor} alone no longer suffices. At low temperature and fixed $h$, this includes $k_0<\sqrt{2\mu}$ for $\mu>0$, in particular the time-like region considered at zero temperature in \cite{CZ04b}.

\subsection{On the hypotheses of the main theorem}
It would be useful to determine minimal real-axis assumptions that still permit the approximation and absolute Fredholm series estimates in \cref{sec:decay}.

\appendix
% ====================================================================
\section{The model problem at the saddle point}\label{app:model}
% ====================================================================

\begin{figure}[htbp]
\centering
\includegraphics[width=0.85\textwidth]{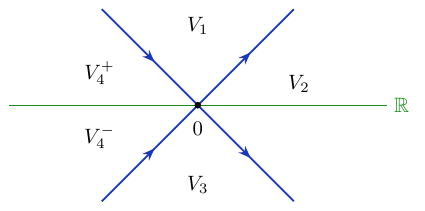}
\caption{The contour $\gamma_P$.}\label{fig:gammap}
\end{figure}

We solve the model Riemann-Hilbert problem needed to construct the local parametrix in \cref{sec:dynamic}. The powers $\zeta^c$ are taken with principal branches, with the cut along $(-\infty,0]$. Define the contour $\gamma_P$ as shown in Figure \ref{fig:gammap}. Fix $\tau,m\in\mathbb C$ satisfying
\begin{equation*}
|\operatorname{Re}\tau|<\frac12,\quad m\neq0,
\end{equation*}
and set
\begin{equation*}
n=\frac{\re^{-2\pi\ri\tau}-1}m.
\end{equation*}

\begin{rhp}\label{rhp:P}
Find $P(\zeta)\in\C^{2\times2}$ such that
\begin{conds}
\cond{1}{Analyticity:} $P$ is analytic in $\C\setminus\gamma_P$ and has continuous boundary values on $\gamma_P\setminus\{0\}$.
\cond{2}{Jump condition:} $P_-=P_+J$ on $\gamma_P\setminus\{0\}$, where
\begin{equation*}
J=\begin{cases}
I+n\,\re^{\ri\zeta^2}\zeta^{2\tau}\sigma_-,&\zeta\in\re^{\ri\pi/4}\R_+,\\
I+m\,\re^{-\ri\zeta^2}\zeta^{-2\tau}\sigma_+,&\zeta\in\re^{-\ri\pi/4}\R_+,\\
I+m\,\re^{2\pi\ri\tau}\re^{-\ri\zeta^2}\zeta^{-2\tau}\sigma_+,&\zeta\in\re^{3\pi\ri/4}\R_+,\\
I+n\,\re^{2\pi\ri\tau}\re^{\ri\zeta^2}\zeta^{2\tau}\sigma_-,&\zeta\in\re^{-3\pi\ri/4}\R_+.
\end{cases}
\end{equation*}
\cond{3}{Normalization:} $P(\zeta)=I+\mathcal O(\zeta^{-1})$ as $\zeta\to\infty$.
\cond{4}{Local behaviour:} $P(\zeta)=\mathcal O(|\zeta|^{-|\operatorname{Re}\tau|})$ as $\zeta\to0$.
\end{conds}
\end{rhp}

These are the jumps of \cref{lem:local-jumps}. Let $D_\nu$ be the parabolic cylinder
function \cite[Sect.~12.2]{DLMF}, put
\begin{equation*}
a=\sqrt2\,\re^{\ri\pi/4},\quad\tilde a=\sqrt2\,\re^{-\ri\pi/4},\quad a^s=2^{s/2}\re^{\ri\pi s/4},\quad\tilde a^s=2^{s/2}\re^{-\ri\pi s/4},
\end{equation*}
let $p_{12}$, $p_{21}$ be as in \cref{subsec:parametrix-dyn}, and
\begin{equation*}
\Psi(\zeta)=\begin{pmatrix}a^{\tau}D_{-\tau}(a\zeta)&\tilde a^{1-\tau}p_{12}\,D_{\tau-1}(\tilde a\zeta)\\[1mm]
a^{1+\tau}p_{21}\,D_{-\tau-1}(a\zeta)&\tilde a^{-\tau}D_{\tau}(\tilde a\zeta)\end{pmatrix}.
\end{equation*}
With the constant matrices
\begin{gather*}
T_1=I-n\sigma_-,\quad T_2=I,\quad T_3=I+m\sigma_+,\\
T_4^+=(I-n\sigma_-)(I+m\re^{2\pi\ri\tau}\sigma_+),\quad T_4^-=T_4^+\re^{2\pi\ri\tau\sigma_3},
\end{gather*}
we set
\begin{equation}\label{eq:P-model}
P(\zeta)=\Psi(\zeta)\,T_j\,\re^{\ri\zeta^2\sigma_3/2}\zeta^{\tau\sigma_3},\quad\zeta\in V_j\ (j=1,2,3),\ \ \zeta\in V_4^\pm\ (T_j=T_4^\pm).
\end{equation}

\begin{proposition}\label{prop:model}
The function \eqref{eq:P-model} is the unique solution of \cref{rhp:P} and satisfies $\det P\equiv1$. As $\zeta\to\infty$, it has the expansion \eqref{eq:P-exp} uniformly on closed sectors and locally uniformly in $(\tau,m)$. More precisely, for every $N\ge1$,
\begin{equation}\label{eq:P-full}
P(\zeta)=I+\sum_{k=1}^{N}\frac{P_k}{\zeta^k}+\mathcal O(\zeta^{-N-1}),
\end{equation}
where $P_k=P_k(\tau,m)$ is diagonal for even $k$ and off-diagonal for odd $k$, and the remainder is uniform in the same sense; the same conclusion holds for $P^{-1}$. For $c\neq0$,
\begin{equation*}
P(\zeta;\tau,cm)=c^{\sigma_3/2}P(\zeta;\tau,m)\,c^{-\sigma_3/2}.
\end{equation*}
\end{proposition}

\begin{proof}
The matrix-valued function $\Psi$ is entire. Under conjugation by $\re^{\ri\zeta^2\sigma_3/2}\zeta^{\tau\sigma_3}$, the matrices $\sigma_\pm$ are multiplied by
$\re^{\pm\ri\zeta^2}\zeta^{\pm2\tau}$. Thus, on a ray with $V_j$ on its $+$ side and $V_k$ on its $-$ side, the jump condition reduces to a relation between constant matrices. The corresponding pairs of indices $(j,k)$ are
\begin{equation*}
(1,2),\quad (2,3),\quad (1,4^+),\quad (4^-,3),
\end{equation*}
and the relations read
\begin{gather*}
T_2=T_1(I+n\sigma_-),\quad T_3=T_2(I+m\sigma_+),\\
T_4^+=T_1(I+m\re^{2\pi\ri\tau}\sigma_+),\quad T_3=T_4^-(I+n\re^{2\pi\ri\tau}\sigma_-).
\end{gather*}
For the last one, using $1+mn=\re^{-2\pi\ri\tau}$, we obtain
\begin{equation*}
(I+m\re^{2\pi\ri\tau}\sigma_+)\,\re^{2\pi\ri\tau\sigma_3}(I+n\re^{2\pi\ri\tau}\sigma_-)
=\begin{pmatrix}\re^{2\pi\ri\tau}(1+mn)&m\\n&\re^{-2\pi\ri\tau}\end{pmatrix}
=(I+n\sigma_-)(I+m\sigma_+),
\end{equation*}
and hence
\begin{equation*}
T_4^-(I+n\re^{2\pi\ri\tau}\sigma_-)=T_1(I+n\sigma_-)(I+m\sigma_+)=T_3.
\end{equation*}
Across $(-\infty,0)$, the boundary values of $\zeta^{\tau\sigma_3}$ from $V_4^+$ and $V_4^-$ differ by $\re^{2\pi\ri\tau\sigma_3}$, and this difference is absorbed by
$T_4^-=T_4^+\re^{2\pi\ri\tau\sigma_3}$, so there is no jump there.

Near $0$, both $\Psi$ and $T_j$ are bounded, and
\begin{equation*}
|\zeta^{\pm\tau}|\le\re^{\pi|\operatorname{Im}\tau|}|\zeta|^{\pm\operatorname{Re}\tau},
\end{equation*}
which is precisely condition (4). Since $\det J=\det T_j=1$, the function $\det P$ is analytic off $0$ and satisfies
$\mathcal O(|\zeta|^{-2|\operatorname{Re}\tau|})$ with $2|\operatorname{Re}\tau|<1$. Thus $\det P$ is entire. We determine its value from the expansion at infinity below.

To obtain the expansion, we use \cite{DLMF}
\begin{equation*}
D_\nu(w)=w^\nu\re^{-w^2/4}\Bigl(1-\frac{\nu(\nu-1)}{2w^2}+\mathcal O(w^{-4})\Bigr),\quad|\arg w|\le\frac{3\pi}4-\delta',
\end{equation*}
together with the connection formula \cite{DLMF}
\begin{equation}\label{eq:conn}
D_\nu(w)=\re^{\pi\ri\nu}D_\nu(-w)+\frac{\sqrt{2\pi}}{\Gamma(-\nu)}\,\re^{\pi\ri(\nu+1)/2}D_{-\nu-1}(-\ri w).
\end{equation}
In $\overline{V_2}$, we have $\arg(a\zeta)\in[0,\frac\pi2]$ and $\arg(\tilde a\zeta)\in[-\frac\pi2,0]$. For \eqref{eq:P-full}, we use the full asymptotic series \cite{DLMF}
\begin{equation*}
D_\nu(w)\sim w^\nu\re^{-w^2/4}\sum_{s\ge0}\frac{(-1)^s(-\nu)_{2s}}{s!\,(2w^2)^s},\quad|\arg w|\le\frac{3\pi}4-\delta',
\end{equation*}
where truncation at $s=S$ leaves an error $\mathcal O(|w|^{-2S-2})$ relative to the leading term, uniformly for $\nu$ in compact sets. In $P$, the factor $\re^{\ri\zeta^2\sigma_3/2}\zeta^{\tau\sigma_3}$ cancels $w^{\nu}\re^{-w^2/4}$ exactly.

The diagonal entries of $P$ become series in $(a\zeta)^{-2}$ or $(\tilde a\zeta)^{-2}$, that is, in $\zeta^{-2}$, while the off-diagonal entries become $\zeta^{-1}$ times such series. This yields \eqref{eq:P-full} in $\overline{V_2}$ with the stated parity. Since $p_{12}$ and $p_{21}$ are holomorphic there, the remainders are uniform on compact sets of $(\tau,m)$. 

In $\overline{V_1}$, the second column of $\Psi T_1$ is the second column of $\Psi$, so nothing changes. Since $-\ri a=\tilde a$, taking $\nu=-\tau$ and $w=a\zeta$ in \eqref{eq:conn} gives
\begin{equation*}
(\Psi T_1)_{11}=a^\tau\re^{-\pi\ri\tau}D_{-\tau}(-a\zeta)+\Bigl[\frac{\sqrt{2\pi}\,a^\tau\re^{\pi\ri(1-\tau)/2}}{\Gamma(\tau)}-n\,\tilde a^{1-\tau}p_{12}\Bigr]D_{\tau-1}(\tilde a\zeta),
\end{equation*}
and the bracket vanishes, because by the formula for $p_{12}$ both terms equal
\begin{equation*}
\frac{\sqrt\pi\,2^{(1+\tau)/2}\,\re^{\ri\pi/2}\re^{-\ri\pi\tau/4}}{\Gamma(\tau)}.
\end{equation*}
For $\zeta\in\overline{V_1}$, we have $\arg(-a\zeta)\in[-\frac\pi2,0]$ and $\re^{-\pi\ri\tau}(-a\zeta)^{-\tau}=(a\zeta)^{-\tau}$, so $(\Psi T_1)_{11}$ has the same expansion as $\Psi_{11}$ in $V_2$. The entry $(\Psi T_1)_{21}$ is handled with $\nu=-\tau-1$. Here the bracket likewise vanishes, since $2p_{12}p_{21}=\ri\tau$. In $V_3$ and $V_4^\pm$, one applies \eqref{eq:conn} in the same way to the column continued across an anti-Stokes line. The sectorial expansions give $\det P\to1$ at infinity, so Liouville's theorem yields $\det P\equiv1$. The adjugate formula for $P^{-1}$ preserves the parity of the coefficients. For any second solution $\widetilde P$, the quotient $\widetilde P P^{-1}$ has no jump, has a removable singularity at zero since $2|\operatorname{Re}\tau|<1$, and tends to $I$ at infinity. It is therefore identically $I$. Finally, the map $m\mapsto cm$ replaces $(n,p_{12},p_{21})$ by $(n/c,cp_{12},p_{21}/c)$, and
\begin{equation*}
c^{\sigma_3/2}\sigma_\pm c^{-\sigma_3/2}=c^{\pm1}\sigma_\pm.
\end{equation*}

\end{proof}

\section*{Acknowledgments}
\addcontentsline{toc}{section}{Acknowledgments}
This work was supported by the National Natural Science Foundation of China (Grant Nos. 12501336, 12371256).

\phantomsection

\end{document}